\documentclass[11pt]{article}

\usepackage{fullpage}
\usepackage{setspace}
\usepackage{pdflscape}
\usepackage{authblk}

\usepackage{graphicx}
\usepackage{caption}
\usepackage{booktabs}
\usepackage{calc}
\usepackage{placeins}

\usepackage{amsmath}

\usepackage{epigraph}
\usepackage{natbib}
\usepackage[linktocpage=true, colorlinks=true, linkcolor=blue, citecolor=black]{hyperref}

\begin{document}
	
\title{Cloudy With A Chance of Significance: Specification Search and the Illusion of Exogeneity in Remotely Sensed Weather Data\thanks{A pre-analysis plan for this research has been filed with Open Science Framework (OSF): \href{https://osf.io/8hnz5/}{https://osf.io/8hnz5/}. We gratefully acknowledge funding from the World Bank Living Standards Measurement Study (LSMS) and the Knowledge for Change Program (KCP). This paper has been shaped by conversations with seminar participants at the Methods and Measurement Conference 2021, the AAEA annual meetings in Chicago and Atlanta, the $31^{st}$ triennial ICAE conference, and participants in presentations at Arizona State University, the University of Minnesota, the World Bank, and Virginia Tech. We are especially grateful to Reece Branham, Alison Conley, Kieran Douglas, Rodrigo Guerra Su, Emil Kee-Tui, Brian McGreal, and Jacob Taylor for their diligent work as research assistants and to Oscar Barriga Cabanillas and Aleksandr Michuda for early help in developing the Stata \texttt{wxsum} package. Thanks also to Laura Josephson for logistical support. We are solely responsible for any errors or misunderstandings.}}

	\author[1]{Jeffrey D. Michler}
	\author[1]{Anna Josephson}
	\author[2]{Chandrakant Agme}
	\author[3]{Talip Kilic}
	\affil[1]{\small \emph{Department of Agricultural and Applied Economics, University of Arizona}}
	\affil[2]{\small \emph{Charles H. Dyson School of Applied Economics and Management, Cornell University}}
	\affil[3]{\small \emph{Development Data Group, World Bank}}

\date{November 2026}
\maketitle

\thispagestyle{empty}

{\centering\begin{abstract}
		\noindent We study how researcher discretion affects the credibility of rainfall-based instrumental variables (IVs). Using generative AI, we review $4,191$ research papers and show that multiple rainfall measures instrument the same outcome, while individual measures instrument multiple endogenous variables. We then analyze fourteen rainfall metrics from six remote sensing products using panel data from over 23,000 households in six African countries. Adding household fixed effects substantially weakens first-stage relevance, while alternative metrics and products yield different coefficients and significance levels. The findings reveal a tension between instrument relevance and exogeneity, raising concerns about exclusion restriction violations and highlighting opportunities for selective inference.
	\end{abstract}\par}

	{\small \noindent\emph{JEL Classification}: C36, C52, O13, Q12, Q54 }

\newpage
\onehalfspacing


\epigraph{Things were getting out of hand.}{--- \textup{Judi Barrett}, \emph{Cloudy with a Chance of Meatballs}}

\section{Introduction} \label{intro}

Rainfall is widely used as an instrumental variable (IV) in socioeconomic research because weather is determined outside the economic system. But while researchers cannot choose the weather, they can choose how to quantify it and which controls to include in a regression. The availability of multiple remotely sensed weather products and numerous ways to quantify rainfall creates substantial scope for specification search, raising concerns about whether apparently strong instruments provide credible identification \citep{CarsonYu26, JosephsonEtAl26, Proctoretal23}.

In this paper, we examine how researcher discretion in instrument construction and model selection can undermine the credibility of causal identification. Using rain-based instruments as a test case, we show how apparent instrument relevance declines substantially once household heterogeneity is controlled for. This result reveals a tension between satisfying the relevance and exogeneity assumptions on which IV identification depends.
 
We start by documenting the various ways researchers quantify rainfall and what these variables are used to predict. To do this, we follow a method laid out by \cite{MDJ26} for using generative AI to conduct structured reviews of socioeconomic literature. We analyze a set of $4,191$ papers and determine how rainfall IVs are quantified and what they are used to predict. Figure~\ref{fig:sankey} shows the plethora of ways that rainfall metrics appear as IVs in the literature. The same rainfall metric is used to predict many different endogenous variables. For example, total rainfall is used to instrument for agricultural production, income, economic growth, prices, remittances, employment, food security, conflict, and political participation. That so many socioeconomic variables can be predicted using a single rainfall metric raises concerns about potential exclusion restriction violations, in which these different socioeconomic variables provide alternative causal pathways from rainfall to the dependent variable. Additionally, Figure~\ref{fig:sankey} shows that different papers predict the same endogenous variable using many different rainfall metrics. For example, rainfall totals, means, and deviations from normal are all used to predict agricultural production. That so many different quantifications of rainfall are used to predict a single variable raises concerns about selective inference, in which researchers choose the metric that avoids a weak instrument problem after testing many plausible alternatives.

We then explore the magnitude of these concerns by examining rainfall as an instrument for agricultural productivity. Our analysis uses farm production data from over 23,000 households collected through the World Bank supported Living Standards Measurement Study - Integrated Surveys on Agriculture (LSMS-ISA). The harmonized dataset covers six African countries (Ethiopia, Malawi, Niger, Nigeria, Tanzania and Uganda) and spans the years 2008 to 2022. We match this production data to six different remote sensing products favored by economists and, for each product, calculate fourteen rainfall metrics commonly used in the literature. We test the strength of each individual rainfall metric-remote sensing pair to predict agricultural productivity, as one would in a first-stage IV regression.

Our first concern is whether weather satisfies the exclusion restriction. \cite{Deaton10} draws a distinction between a variable that is \emph{external}, whose value is determined outside the system, and a variable that is \emph{exogenous}, orthogonal to the error term. Weather is clearly the former but, depending on the context of the research question, may not be the latter. Intuitively, if rainfall is exogenous, it should be uncorrelated with household unobservables that are themselves correlated with agricultural productivity. Therefore, the estimated relationship between any given rainfall metric and agricultural productivity should remain relatively constant in regressions with and without household fixed effects. If this is not the case, it suggests that rainfall is correlated with household unobservables that, absent the use of fixed effects in a panel data setting, end up in the error term.

Our second concern is whether there is scope to engage in selective inference in order to avoid a weak instrument problem. \cite{BrodeurEtAl20} and \cite{KranzPutz22} show that specification search and selective reporting are particularly problematic in papers that rely on IVs for causal identification. Intuitively, if different measures of rainfall are close substitutes, choosing one over another should have little effect on conclusions about instrument relevance. We look to see if rainfall metrics are consistently significant across remote sensing products and countries, have a consistent sign, and are similar in significance and sign to other metrics, which would suggest a degree of substitutability between them. If metrics are not substantially substitutable, it suggests that there is scope for researchers to conduct selective inference, in which they test many different metrics and select the one that happens to be the strongest predictor of the endogenous variable.

There are three headline findings from our research. First, accounting for household heterogeneity substantially weakens instrument relevance. Rainfall metrics that appear to be strong predictors of agricultural productivity without household fixed effects become considerably weaker when we include these effects. The substantial changes in coefficient magnitude and significance suggest that rainfall is correlated with time-invariant household characteristics, like their past experience with weather shocks or their geographic location, that also predict agricultural productivity. Thus, researchers face a tension between specifications in which rainfall appears relevant but may not be exogenous, and specifications that account for household heterogeneity but leave rainfall potentially too weak to serve as an instrument.

Our second headline finding is that rainfall metrics are not consistently substitutable, creating opportunities for selective inference. Different metrics, even when calculated from the same underlying weather data, can produce different first-stage relationships. Similarly, the same metric calculated using different remote sensing products can produce coefficients that differ in sign, magnitude, and significance. While some measures appear to be reasonable substitutes in particular settings, these relationships do not hold consistently across countries or specifications. Consequently, researchers have substantial discretion in searching for and selecting the instrument that appears strongest.

Our third headline finding brings these two concerns together. In a simple validation exercise, searching across more rainfall measures increases first-stage relevance in training data, regardless of whether we control for household heterogeneity. With only year fixed effects, much of this improvement persists in held-out data, but the potential correlation between rainfall and household unobservables remains. Once household fixed effects are included, however, the gains from searching largely disappear out of sample. Thus, searching among many plausible rainfall instruments and selecting the strongest cannot overcome the tension between instrument relevance and exogeneity.

We contribute to the growing body of empirical research examining instrumental variables, their validity, exogeneity, and potential weakness. Violations of the exclusion restriction and the problem of weak instruments, as well as solutions to these problems, are well documented in the theoretical literature \citep{Angrist1995-pb, Stock2002-qo, Andrews2019-uj, Kiviet2020-zo}. Weather-based instruments provide a particularly compelling empirical illustration of these challenges. Although rainfall is determined outside the economic system, it may still be correlated with omitted determinants of economic outcomes or affect those outcomes through multiple causal pathways \citep{RosenzweigWolpin00, Deaton10, Sarsons15}. Our work is most closely related to \cite{Mellon2023-un} who reviews 289 papers and documents the many alternative pathways through which rainfall might impact socioeconomic outcomes, raising concerns about exclusion restriction violations. We extend this work in two ways. First, we use generative AI to review $4,191$ papers, documenting both the ways rainfall is quantified as an instrument and the socioeconomic outcomes it is used to predict. Second, we examine how accounting for household heterogeneity affects rainfall's relevance as an instrument and whether gains from instrument search survive out-of-sample validation.

Our findings also have implications for the extensive literature that relies on rainfall for causal identification. Seminal work on human capital formation \citep{MacciniYang09, ShahSteinberg17}, labor markets \citep{Jayachandran06, ChenEtAl17, Kaur19, Morten19}, conflict and institutions \citep{BruckerCiccone11, KonigEtAl18}, agricultural production and economic growth \citep{MiguelEtAl04, DescheneGreenstone07, BarriosEtAl10, DellEtAl12}, and intra-household bargaining \citep{CornoEtAl20} all use rainfall for causal identification. Just since 2020, researchers have used different rainfall metrics to instrument for outcomes as varied as health and nutrition \citep{Georgiadis2021-zo, Faradiba2021-nc, Trinh2022-dt}, agricultural productivity \citep{Veljanoska2022-af}, migration \citep{Palacios2021-eu}, welfare \citep{Ngoma_undated-lb}, capital \citep{Kalemli-Ozcan2020-ef}, consumption \citep{Hassan2020-hw}, and democratic change \citep{Munley2023-hz, Lind2020-yt, Rudolph2020-ku}. Our findings suggest that the credibility of rainfall-based instruments depends not only on the assumed exogeneity of weather but also on researchers' choices about instrument construction and model specification. These choices can substantially affect first-stage relevance and create opportunities for selective inference.


\section{How Economists Use Rainfall Instruments} \label{sec:econIV}

Economists frequently use rainfall and other weather events as instruments to identify causal effects \citep{RosenzweigWolpin00, DellEtAl14, DonaldsonStoreygard16}. To understand how the economics literature uses various rainfall metrics, we assemble a corpus of research papers that potentially use rainfall as an IV. We then train a generative AI model to ``read'' these papers and identify the rainfall IV, the endogenous variables, and the outcome of interest. Finally, we characterize patterns in how economists construct and employ rainfall instruments across different economic contexts.

\subsection{Reading the Literature} \label{sec:chargpt}

We construct Figure~\ref{fig:sankey} using a supervised fine-tuned (SFT) version of OpenAI's GPT-4.1 to identify how researchers quantify rainfall as an IV and which endogenous variables these instruments predict. We follow the methodology developed by \citet{MDJ26}, who provide a detailed account of using generative AI to conduct structured reviews of scientific literature. Here, we summarize the construction of our corpus, model implementation, performance validation, and classification of extracted variables.

We begin by querying OpenAlex, an open source database of more than 295 million academic works, for research containing references to weather or rainfall and instrumental variables \citep{Priem2022-pv}. We restrict the search to English-language works classified by OpenAlex under Economics, Econometrics, or Finance, yielding $4,191$ candidate papers. From these, we select $439$ papers ($\sim 10\%$) for human labeling, prioritizing those with the highest OpenAlex relevance scores. Trained research assistants independently identify whether each paper contains empirical analysis, addresses an endogeneity problem, employs an IV, and uses rainfall as an IV. They also record the relevant variable names. Disagreements are resolved through additional review by the principal investigators, producing a common set of reference labels.

We use these labels to fine-tune GPT-4.1 through OpenAI's API. The labeled sample is divided into training (70\%), development (10\%), and held-out evaluation (20\%) sets. The final model reads normalized text from individual papers and responds to ten sequential queries, comprising four binary classifications and six requests for variable names or bibliographic information. The queries follow a hierarchical structure. For example, the model identifies the rainfall instrument only after establishing that the paper uses an IV and that at least one instrument is precipitation-based. Each paper is processed independently, with responses to earlier queries available as context for subsequent questions. Dependency checks ensure that irrelevant questions are skipped and missing information is coded consistently.

Before applying the model to the broader corpus, we evaluate its performance against the held-out, human-labeled sample. The SFT model correctly classifies rainfall-IV use in 85 of 88 papers (97\% accuracy). It also correctly identifies 35 of 36 papers using rainfall as an IV (97\% sensitivity) and correctly excludes 50 of 52 papers that do not (96\% specificity). Performance is less consistent when identifying specific variables: mean semantic similarity to human labels is 0.75 for endogenous variables and 0.67 for rainfall instruments. Appendix~\ref{app:ai_validation} reports the full classification and variable-identification results. Our model's classification performance compares favorably with that reported in recent applications of generative AI to read the political science and economics literature \citep{BriggsEtAl26, GargandFetzer25}.

Finally, we task the model to read the $3,752$ papers that were not used to train and validate the model. Of those, the model identifies 187 papers as employing rainfall as an IV. From these papers, we extract the corresponding rainfall and endogenous variable names. Extracted strings are cleaned, separated where multiple variables are reported, and then combined with the 175 papers that the human labels identify as using a rainfall IV in order to construct the full set of relevant papers. We then group variable names into standardized categories using Qwen3's classifier and reranker models. Rainfall categories distinguish alternative quantifications of precipitation, while endogenous variables are grouped into broader economic concepts informed by the JEL classification system.\footnote{For definitions of each category, see Tables~\ref{tab:rain_tax} and~\ref{tab:jel_tax} in Appendix~\ref{app:ai_validation}.} The resulting category pairs form the Sankey diagram's links, with rainfall instruments on the left and endogenous variables on the right. Band width represents the number of extracted instrument--endogenous-variable relationships, rather than the number of unique papers.


\subsection{Analyzing the Literature} \label{sec:analyselit}

Figure~\ref{fig:sankey} summarizes 400 relationships between rainfall instruments and endogenous variables identified in the 362 papers identified as using rainfall as an IV.\footnote{There are two reasons why the number of IV-endogenous relationships does not match the number of papers using rainfall as an IV. First, a paper can use more than one measure of rainfall as an instrument or can have more than one endogenous variable. In these cases, there are more relationships than papers. Second, the variable name that the SFT model outputs may be corrupted or nonsensical, meaning the classifier is unable to match the variable name to a category. In these cases, there are fewer relationships than papers.} The most common rainfall measures are total rainfall (95 linkages), mean rainfall (62), deviations from normal rainfall (47), and rainfall variability or volatility (45). Total and mean rainfall measure the quantity of rain, while deviations capture departures from historical norms, and variability measures dispersion. Although some measures may be close substitutes, others capture different features of rainfall. Yet researchers use these different measures to instrument for similar socioeconomic variables, raising questions about whether instrument choice affects first-stage relevance.

On the endogenous-variable side, the largest substantive categories are income and income shocks (56 linkages); environment, climate, and natural resources (47); agricultural production, inputs, and land (41); and macroeconomic growth, output, and volatility (38). Rainfall is also used to instrument for prices, trade, conflict, and political behavior. Several of these variables may lie along overlapping causal pathways, as shown in \cite{Mellon2023-un}. Rainfall can affect agricultural production and household income, for example, and both may affect other economic outcomes. Using rainfall to instrument for one variable therefore requires ruling out effects through alternative channels. The figure does not establish that any particular instrument violates the exclusion restriction, but it illustrates why weather's external determination is insufficient to establish exogeneity.

Are alternative rainfall measures reasonable substitutes, or does instrument choice affect a researcher's empirical findings? Looking at specific papers in our sample, \cite{MiguelEtAl04} use current and lagged changes in annual rainfall to instrument for GDP growth, whereas \cite{BruckerCiccone11} use current and lagged log levels of annual rainfall to instrument for GDP per capita.\footnote{The choice between rainfall levels and changes was itself the subject of debate between these author groups. \cite{Ciccone11} argued that \cite{MiguelEtAl04} should use rainfall levels rather than changes, while \cite{MiguelSatyanath11} responded that their results are robust to using rainfall levels. In a separate critique, \cite{BarronEtAl14} find that the democratization results of \cite{BruckerCiccone11} are not robust to several alternative specifications.} This variation is not limited to differences across researchers. In subsequent work, \cite{Bruckner2012-sx} uses annual rainfall to instrument for GDP growth, whereas \cite{Bruckner2014-ss} use year-to-year variation in rainfall for the same purpose. \cite{BrucknerGradstein13} use the standard deviation of rainfall growth to instrument for GDP volatility, while \cite{Brueckner2020-ai} use log annual rainfall to instrument for domestic saving. These papers illustrate that even the same researchers use different rainfall metrics to instrument for the same or closely related economic phenomena. The measures may be reasonable substitutes, but this cannot be assumed; it must be demonstrated empirically.

Beyond the variation in rainfall metrics, there is considerable variation in the economic relationships researchers seek to identify using rainfall instruments. A large and influential body of work uses rainfall to instrument for agricultural productivity to understand wages \citep{Jayachandran06} and household consumption \citep{Amare2018-oi}, poverty to understand mental health \citep{Hanandita2014-uk}, voter turnout to understand electoral outcomes \citep{Hansford2010-to}, and air pollution to understand wages and housing prices \citep{Fontenla2019-xn}. Other studies use rainfall to instrument for armed activity to understand conflict spillovers \citep{KonigEtAl18}, remittances to understand fertilizer adoption \citep{Veljanoska2022-af}, and household income to understand cash transfers \citep{Morten19}. These studies make important contributions to our understanding of a wide range of socioeconomic outcomes. But they also illustrate the many different causal pathways through which rainfall may affect economic behavior. If rainfall affects the outcome of interest through any pathway other than the endogenous variable being instrumented, the exclusion restriction is violated. As \cite{Mellon2023-un} documents, the large number of socioeconomic variables associated with weather creates substantial opportunities for such violations.

Taken together, the literature reveals considerable discretion in how researchers construct and use rainfall instruments. This variation may reflect the complexity of the world and the diversity of socioeconomic research rather than selective inference. The Sankey does not establish that researchers engage in specification search or that any particular instrument violates the exclusion restriction. But it does document the range of plausible instruments and economic relationships available to researchers. In the remaining sections, we examine the consequences of these choices using rainfall to instrument for agricultural productivity as our test case.


\section{Data and Methods}\label{sec:data}

For our test case we combine smallholder production data from the LSMS-ISA with precipitation estimates from six different remote sensing products. For each product, we construct 14 rainfall metrics in order to examine how alternative ways of quantifying rainfall affect its performance as an instrumental variable. In this section we summarize the different sources of data and reserve an extended discussion for Appendix~\ref{app:appRS_sat}.

\subsection{Weather Data}\label{subsec:weatherdata}

In selecting weather data, we want to use datasets that are both available in the public domain and extensively used in the applied social sciences. We pre-specified that the data used must be available at the daily level and have at least three decades of data available so we can calculate shocks or deviations from the long-term average. This allows us to have uniform temporal resolution and duration to cover all the years from our household data.

The six products represent three approaches to estimating precipitation \citep{BenamiEtAl26}. The African Rainfall Climatology version 2 (ARC2), Tropical Applications of Meteorology using SATellite data and ground-based observations (TAMSAT), and Climate Hazards group InfraRed Precipitation with Station data (CHIRPS) combine satellite observations with rain gauge measurements. Although all three rely on infrared satellite imagery, they differ in their calibration procedures, additional data inputs, and spatial resolution \citep{Novella2013-se,Tarnavsky2014-kp,Funk2015-gb}. The European Centre for Medium-Range Weather Forecasts' ERA5 and NASA's Modern-Era Retrospective analysis for Research and Applications, version 2 (MERRA-2) estimate precipitation using atmospheric reanalysis models \citep{ERA5,MERRA2}. Finally, NOAA's Climate Prediction Center (CPC) Unified Gauge-Based Analysis of Daily Precipitation relies primarily on spatial interpolation of rain gauge observations \citep{ChenEtAl17}. Table~\ref{tab:weathersources} summarizes the characteristics of each product. Further technical details on these data sources are available in Appendix~\ref{app:varweather}. See \cite{MichlerEtAl21WB} for greater detail.

We construct 14 metrics that quantify the different features of precipitation that are captured in the categories from Figure~\ref{fig:sankey}. These metrics are defined in Table~\ref{tab:Wvar}. Mean and median daily rainfall and total seasonal rainfall measure the amount of precipitation received, while variance and skewness describe the dispersion and asymmetry of daily rainfall. We also calculate deviations in total rainfall from the long-run mean, both in millimeters and standardized as a $z$-score. To capture the frequency and distribution of rainfall, we count the number of days with at least one millimeter of precipitation (rainy days), the number with less than a millimeter (dry days), and the share of growing-season days classified as rainy. We calculate deviations from historical averages for each of these three measures. Finally, we measure the longest consecutive period without rainfall during the growing season.

\subsection{Household Data}\label{subsec:householddata}

For the household data, we use 27 waves of the World Bank's Living Standards Measurement Study - Integrated Surveys on Agriculture (LSMS-ISA), conducted by national statistical offices in six Sub-Saharan African countries. Table~\ref{tab:lsmscountry} summarizes the survey locations, years, and total number of observations. We use five waves of the Ethiopia Socioeconomic Survey \citetext{CSA, \citeyear{ETH1}, \citeyear{ETH2}, \citeyear{ETH3}, \citeyear{ETH4}, \citeyear{ETH5}}, four waves of the Malawi Integrated Household Panel Survey \citetext{NSO, \citeyear{MWI1}, \citeyear{MWI2}, \citeyear{MWI4}, \citeyear{MWI3}}, two waves from Niger \citetext{NIS, \citeyear{NGR1}, \citeyear{NGR2}}, four waves of the Nigeria General Household Survey \citetext{NBS, \citeyear{NGA1}, \citeyear{NGA2}, \citeyear{NGA3}, \citeyear{NGA4}}, six waves from the Tanzania National Panel Survey \citetext{TNBS, \citeyear{TZA1}, \citeyear{TZA2}, \citeyear{TZA3}, \citeyear{TZA4}, \citeyear{TZA5}, \citeyear{TZA6}}, and six waves from the Uganda National Panel Survey \citetext{UBOS, \citeyear{UGA1}, \citeyear{UGA2}, \citeyear{UGA3}, \citeyear{UGA4}, \citeyear{UGA5}, \citeyear{UGA7}}.

We restrict the sample to agricultural households, excluding households that relocated between survey waves in Malawi and Tanzania. Following these restrictions, the combined panel contains $54,237$ observations: $10,674$ from Ethiopia, $8,897$ from Malawi, $3,913$ from Niger, $9,145$ from Nigeria, $9,916$ from Tanzania, and $11,692$ from Uganda. We measure agricultural productivity using two outcomes: yield of the primary cereal crop (kg/ha) and the total value of seasonal crop production (2015 USD/ha). Additional details on variable construction and data sources are provided in Appendix~\ref{app:HH} and \cite{MichlerEtAl21WB}.


\subsection{Descriptive Statistics}\label{sec:descriptive}

Combining six remote sensing products with fourteen rainfall metrics generates 84 alternative measures of precipitation. Before evaluating these measures as instrumental variables, we examine how they differ across products and countries. For each rainfall metric, we calculate the annual country-level average across households and plot the resulting time series. We focus on two illustrative measures: mean daily rainfall and the share of rainy days.\footnote{The remaining twelve are presented in Appendix~\ref{app:appRS_sat}.} The primary takeaway is that differences across remote sensing products depend not only on the source of the underlying data but also on how rainfall is quantified.

Figure~\ref{fig:all_v01} presents mean daily rainfall during the growing season by country and remote sensing product. Although the products generally capture similar year-to-year movements in rainfall, they frequently disagree about the amount of precipitation received. In Ethiopia, Malawi, and Uganda, CPC generally reports less rainfall than the other products, while ERA5 tends to report more. However, this relationship is reversed in Niger, where ERA5 consistently reports the lowest rainfall. Differences in variability are also evident. In Nigeria, MERRA-2 exhibits substantially greater year-to-year variation than CHIRPS, including several years with unusually high rainfall estimates. By contrast, the products are in relatively close agreement in Tanzania, apart from a few years with large deviations. Thus, differences between products are not consistent across countries, even when measuring the same rainfall metric.

These differences become more pronounced when we change how rainfall is measured. Figure~\ref{fig:all_v12} presents the share of rainy days in the growing season. In most countries, ERA5 and MERRA-2 report substantially more rainy days than ARC2, CHIRPS, and CPC. In Nigeria, for example, ARC2, CHIRPS, and CPC report rainfall on approximately half of growing-season days, while ERA5 and MERRA-2 report rainfall on roughly 90\% or more days. Similar differences appear in Uganda, where the reanalysis products report rainfall on approximately 80\% of days compared to around 40\% for most other products. Yet this relationship is not universal. In Niger, MERRA-2 reports substantially more rainy days than the other products, while ERA5 produces estimates similar to those from the other products. Furthermore, the degree of agreement between products for mean daily rainfall does not necessarily carry over to the share of rainy days. Products that report relatively similar volumes of rainfall can disagree substantially about how frequently it rains.

These figures illustrate two sources of discretion in constructing rainfall-based instruments. First, selecting a different remote sensing product can change the measured level and temporal variation of rainfall, with no single product consistently reporting higher or lower values across countries. Second, transforming the same underlying precipitation data into a different rainfall metric can substantially alter the relationship between products. These differences are not simply a matter of rescaling rainfall or affine transformations. Rather, selecting the data source and rainfall metric can produce empirically distinct instruments for the same economic relationship.


\subsection{Empirical Strategy}\label{sec:analysisplan}

We estimate the following two linear models, where for each model, we consider a single rainfall variable:

\begin{subequations}
\begin{align}
Y_{ht} &= \alpha_{t} + \beta_{} R_{ht} + u_{ht}, \label{eq:linear} \\
Y_{ht} &= \alpha_{t} + \gamma_{h} +  \beta_{} R_{ht} + u_{ht}. \label{eq:linearFE} 
\end{align}
\end{subequations}

\noindent Here $Y_{ht}$ is our outcome variable from the LSMS-ISA-supported household surveys, for household $h$ in year $t$. $R_{ht}$ is one of the 14 rainfall variables. We include year fixed effects $(\alpha_{t})$ in both specifications and control for household fixed effects $(\gamma_{h})$ in the second specification. Lastly, $u_{ht}$ is an idiosyncratic error term. Standard errors are clustered at the household level.

We interpret these equations as first-stage regressions in a 2SLS model in which $Y_{ht}$ is the endogenous variable in some undefined second-stage equation. As such, we estimate the equations separately for each outcome variable (2), each rainfall metric (14), each remote sensing product (6), and each country (6). This gives us a total of 2,016 different regressions.

Our interest is not in identifying a single preferred rainfall measure or remote sensing product. Rather, we examine how researchers' choices about data sources, rainfall metrics, and model specifications affect the estimated relationship between rainfall and agricultural productivity. Given the large number of regressions, we summarize the results using graphical comparisons of coefficient magnitudes, statistical significance, and precision across specifications. We pay particular attention to whether relationships that appear statistically significant under one set of choices remain so under plausible alternatives. These comparisons characterize the sensitivity of potential first-stage relationships to researcher discretion.\footnote{The data sources and specifications were pre-specified in a pre-analysis plan \citep{Michler2019-og}, which was registered with Open Science Framework (OSF). The presentation of results in the current paper differs substantially from the original plan. Only the specification charts were part of the original pre-analysis plan, the additional analysis and graphical summaries are exploratory.}


\section{Results} \label{sec:results}

We report results from $2,016$ first-stage regressions, varying the rainfall metric, remote sensing product, agricultural outcome, country, and specification. We summarize these results graphically, allowing us to examine how researcher choices affect instrument relevance and the consistency of estimated rainfall coefficients. We organize the results into three parts. First, we examine how accounting for household heterogeneity affects instrument relevance, coefficient magnitudes, and precision. Second, we assess the substitutability of rainfall metrics and remote sensing products by comparing the sign, magnitude, and significance of coefficients across specifications and how the inclusion of household fixed effects alters first-stage relationships. Third, we bring these two concerns together by examining whether gains from searching across candidate rainfall measures persist out of sample when household heterogeneity is accounted for.


\subsection{Household Heterogeneity and Instrument Relevance} \label{sec:strength}

Of the assumptions necessary for an instrument to be valid, the only one that is directly testable is relevance. We examine how accounting for household heterogeneity affects instrument relevance, and whether the resulting changes in rainfall coefficients are statistically significant.

Figure~\ref{fig:strength} visualizes instrument relevance using survivor curves. We take the results of all $2,016$ regressions and divide them by country and by specification (year FE only or year and household FE). We then take the 168 country-specification regressions and calculate the absolute cluster-robust $t$-statistic on the coefficient of the weather metric in that regression. We use these $t$-stats to draw survivor curves and note where $|t| = 1.96$ and $|t| = 4.81$. The first threshold corresponds to a statistically significant coefficient on the instrument $(p < 0.05)$ while the second threshold corresponds to $F = 23$, a conservative critical value for the effective-$F$ weak instrument test proposed by \cite{OleaPflueger13}.\footnote{This is a more conservative test than the rule of thumb $F = 10$ proposed by \cite{StaigerStock97}. The \cite{StaigerStock97} value assumes i.i.d. errors, which we do not have because of our panel, while \cite{OleaPflueger13} allows for heteroskedasticity and clustering.}

When our specification controls solely for year FEs, weather is significantly correlated with agricultural productivity in $\approx 80\%$ of regressions, with very little variation across countries. In terms of the very conservative weak instrument test, on average $52\%$ of regressions exceed the threshold, though there is substantial country-to-country variation. In Ethiopia and Malawi, the instrument passes the test in about two-thirds of regressions. But in the other countries, the instrument passes less than half the time. We conclude that there is strong evidence for weather's relevance as an IV across countries, though instruments do not always survive the \cite{OleaPflueger13} weak instrument test.

But, including only rainfall and year FEs as explanatory variables leaves time-invariant household characteristics in the error term. If those characteristics are uncorrelated with rainfall, then rainfall would be exogenous as well as relevant based on the evidence just presented. If, on the other hand, those characteristics are correlated with both rainfall and agricultural productivity, then rainfall may be relevant but not exogenous. Geographic location is an obvious source of such correlation, as it influences both the amount of rainfall a household receives and its agricultural productivity. We therefore add household FEs to account for this unobserved heterogeneity and examine the consequences for instrument relevance. As Figure~\ref{fig:strength} shows, the results change substantially. The share of statistically significant first-stage regressions falls from $\approx 80\%$ to $\approx 42\%$, while the share exceeding the $F = 23$ threshold falls from an average of $52\%$ to just $7.5\%$. The decline occurs in every country, with fewer than $5\%$ of regressions exceeding the more demanding threshold in Ethiopia, Niger, Nigeria, and Tanzania, where no regression meets the threshold. Thus, accounting for household heterogeneity comes at a substantial cost to instrument strength.\footnote{If we were to use the $F = 10$ from \cite{StaigerStock97}, almost $70\%$ of instruments would pass in the year FE regressions. Once household FEs are included, that number falls to barely $20\%$.}

To explain this decrease in relevance, we conjecture that while rainfall is external to household characteristics, it is not exogenous in that rainfall is correlated with time-invariant household characteristics and, if those are left uncontrolled, rainfall is not orthogonal to the error term. This suggests that our specification with only rainfall and year FE, where rainfall metrics appeared to be strong IVs, may be misspecified, with coefficients on rainfall metrics reflecting omitted variable bias. Absent a location fixed effect, rainfall may fail the exclusion restriction. That said, the change in the $t$-statistic could also arise from a loss in identifying variation that inflates the standard errors.

To test what is driving the loss of relevance, coefficient attenuation or loss of precision, we calculate the change in coefficient and the change in the standard error between paired specifications. Specifically, we calculate:

\begin{equation}
    \begin{array}{cc}
        x = \log_2 \left( \frac{|\hat{\beta}_{\mathrm{HHFE}}|}{|\hat{\beta}_{\mathrm{YearFE}}|} \right)
        &
        y = \log_2 \left( \frac{SE(\hat{\beta}_{\mathrm{HHFE}})}{SE(\hat{\beta}_{\mathrm{YearFE}})} \right)
    \end{array}
\end{equation}

\noindent where base-2 logarithms make changes easy to interpret. A value of $+1$ indicates doubling while a value of $-1$ indicates halving. Figure~\ref{fig:precision} presents scatter plots of these changes by country. Points left of zero represent a decrease in the absolute rainfall coefficient size and points above zero represent an increase in standard errors. To the graphs we add 45-degree lines so that points above the line indicate a decline in the absolute $t$-statistic.

The pattern is immediately obvious. In $99\%$ of paired regressions, including household FEs increases the size of the standard errors while in $69\%$ of paired regressions coefficients attenuate. More importantly for our argument, $82\%$ of paired regressions fall above the 45-degree line. There is substantial variation across products within a country. For example, in Malawi, only $59\%$ of CPC specifications weaken while $96\%$ of CHIRPS and $100\%$ of ARC2 specifications weaken. Yet in Uganda, $86\%$ of CPC specifications weaken while only $57\%$ of CHIRPS and $54\%$ of ARC2 specifications weaken.

Four additional exercises in Appendix~\ref{app:change} enrich the evidence presented here. First, while the scatter plots document changes in coefficient magnitude, they do not establish whether these changes are statistically significant. Using household-cluster bootstrapping, we find that the coefficient changes are frequently significant, though there is substantial variation across countries and products (Figure~\ref{fig:boot_heat}). Additionally, coefficients when household FEs are included are almost always attenuated and sometimes the attenuation is so substantial that the coefficient reverses sign. Second, household-clustered standard errors do not account for spatial dependence across households exposed to similar weather conditions. Using spatially adjusted standard errors, we find that the share of significant first-stage relationships falls in every country (Figure~\ref{fig:space}). Third, we disaggregate the instrument-strength curves by remote sensing product and find that adding household FEs reduces instrument relevance across products, rather than just for a particular data source (Figure~\ref{fig:strength_product}). Finally, we disaggregate the bootstrap results by rainfall metric and find that significant coefficient changes are not confined to any particular metric, although their frequency varies across countries (Figure~\ref{fig:boot_metric}).

Taken together, the results show that the decline in instrument relevance is not simply a consequence of less precise estimation. Rather, the substantial changes in coefficient magnitude, including statistically significant differences and sign reversals, suggest that rainfall is correlated with time-invariant household characteristics that also predict agricultural productivity. This raises concerns about the exogeneity of rainfall in specifications without household FEs. Yet controlling for this heterogeneity substantially weakens instrument relevance, with consequences that vary across countries and remote sensing products. Researchers therefore face a trade-off between specifications in which rainfall appears to be a strong instrument but may fail the exclusion restriction, and specifications that account for household heterogeneity but leave rainfall potentially too weak to serve as an instrument.


\subsection{Instrument Substitutability and Selective Inference} \label{sec:coeff}

We next consider whether alternative rainfall metrics and remote sensing products are reasonable substitutes for one another. As Figure~\ref{fig:sankey} shows, researchers use many different measures of rainfall to instrument for the same endogenous variable. If these measures are close substitutes, choosing one over another should have little effect on conclusions about first-stage relevance, justifying why so many rainfall metrics are used to instrument for the same thing. If not, researchers have considerable discretion to select a measure that appears relevant when alternative, equally plausible measures do not.

Figure~\ref{fig:all_pair} presents results from all $2,016$ first-stage regressions in a specification chart.\footnote{Appendix~\ref{app:spec} presents these charts by country so that within-country variation is more visible (Figures~\ref{fig:eth_pair}--\ref{fig:uga_pair}).} The top panel plots year FE coefficients, while the bottom panel adds household FEs. We rank the $1,008$ specifications by the size of the year FE coefficient, from most negative to most positive, and retain that ordering in the household FE panel. The red line separates negative and positive coefficients in the top panel, but not necessarily in the bottom panel. A ``$+$'' denotes a statistically significant coefficient ($p<0.05$), with color distinguishing positive and negative relationships. Triangles denote coefficients that are not statistically significant. The rows beneath identify the remote sensing product, rainfall metric, dependent variable, and country.

The figure is not intended to be read one coefficient at a time. Rather, we look for patterns or clouds of dots. A tight group on one side of the red line indicates a consistent sign; groups on both sides indicate that the sign depends on the product or outcome. We then look at the household FE panel to see whether the sign and statistical significance of these relationships survive.\footnote{Because rainfall metrics are measured in different units, the location of a group relative to other metrics does not, by itself, establish that one is a stronger instrument than another.}

Looking across all six countries, a few patterns emerge. Some rainfall metrics form recognizable groups. Skewness of daily rainfall and standardized total rainfall tend to produce negative coefficients, while total rainfall is concentrated near zero. The percentage of rainy days and its deviation form groups at both positive and negative extremes, suggesting that even closely related metrics can produce very different first-stage relationships. Equally striking is what we do not see. Neither countries nor remote sensing products form distinct clusters. No single country or product consistently produces positive or negative coefficients, suggesting that the variation is not driven by a particular setting or data source. Rather, substantial differences remain within countries and products depending on how rainfall is quantified. Adding household FEs further complicates matters. Many significant coefficients become insignificant, while others reverse sign. Thus, the choice of rainfall metric and remote sensing product is consequential, giving researchers considerable discretion to select an instrument that appears strong after examining and discarding plausible alternatives that were not.

While Figure~\ref{fig:all_pair} is useful for identifying patterns across all possible combinations of the data, it is less useful for summarizing what happens when we change just one dimension at a time. Figure~\ref{fig:metric_comp} provides a compact summary of these comparisons. Panels (A) and (C) show heatmaps that report the percentage of matched instrument comparisons that yield different conclusions about statistical significance ($p < 0.05$) when changing the remote sensing product or rainfall metric. In Panel A, each cell compares two products across 168 combinations of country, agricultural outcome, and rainfall metric, holding everything else constant. In Panel C, each cell compares two rainfall metrics across 72 combinations of country, agricultural outcome, and remote sensing product. The upper triangle of each heatmap reports the percentage of disagreements with year FEs, while the lower triangle reports disagreements after adding household FEs. Darker shading indicates more disagreement.

Panel B provides an illustrative comparison using the fourteen rainfall metrics from ARC2 to predict the value of agricultural production in Uganda. The horizontal axis reports signed $t$-statistics with year FEs, while the vertical axis reports the corresponding statistics after adding household FEs. The 45-degree line represents no change, and arrows show how each metric's $t$-statistic changes when household FEs are included. Blue arrows identify changes in statistical significance, while hollow circles identify sign reversals. Dashed lines mark the conventional $5\%$ significance thresholds ($t = \pm 1.96$). The accompanying table identifies the rainfall metrics and reports their $t$-statistics under both specifications.

Focusing first on the heatmaps, the lower triangles in both panels are darker than their upper triangles, particularly for remote sensing products. Looking across remote sensing products, coefficients differ in statistical significance in $30\%$ of comparisons when specifications include just year FEs. This number rises to $43\%$, a 13 percentage point increase, when household FEs are added. Across rainfall metrics, average disagreement increases from $29\%$ to $32\%$, just a three percentage point increase. Thus, accounting for household heterogeneity makes the choice of remote sensing product substantially more consequential for instrument relevance than the choice of rainfall metric. That the choice of product matters more after adding household FEs is perhaps less surprising when one remembers that some rainfall metrics are closely related. For example, mean and total rainfall are proportional when calculated over the same period, while rainy days and days without rain measure opposite sides of rainfall frequency. Even so, nearly a third of comparisons across rainfall metrics produce different conclusions about instrument relevance.

There is also considerable variation within each heatmap. With year FEs, switching between ARC2 and TAMSAT changes significance in $24\%$ of comparisons. Including household FEs does not change this percentage. By contrast, switching between CPC and ERA5 changes significance in $28\%$ of comparisons with year FEs, rising to $56\%$ with household FEs. Turning to Panel C, mean and total rainfall produce different conclusions about significance in only $11\%$ of comparisons with year FEs and $10\%$ with household FEs. For mean rainfall and rainy days, these figures are $25\%$ and $44\%$, respectively. Although all three metrics should be positively correlated, mean and total rainfall measure volume, while rainy days measures frequency. These distinctions may explain why some rainfall metrics are reasonable substitutes while others produce very different conclusions about instrument relevance, particularly once household heterogeneity is accounted for.

Narrowing our focus even more, Panel (B) looks at how specific coefficients on rainfall metrics change when we fix country, remote sensing product, and dependent variable but allow the specification to vary. Adding household FEs results in a change in significance for exactly half of the 14 metrics. Of these seven, five gain significance while two lose significance. Four of the five that gain significance measure rainfall frequency. But a lack of change in statistical significance does not necessarily mean that the estimated relationship remains unchanged. Both total rainfall and the number of rainy days have negative and significant coefficients with only year FEs, but positive and significant coefficients once household FEs are included. Given that rainfall is generally expected to increase agricultural productivity, these sign reversals suggest that the coefficients may be biased when household heterogeneity is not accounted for. Thus, even when instrument relevance appears robust to the inclusion of household FEs, the direction of the estimated relationship may not be.

In looking at how different rainfall metrics perform in different empirical contexts, our goal is not to conclude that one rainfall metric or remote sensing product is universally preferable. Rather, it is to demonstrate that researchers have considerable discretion in constructing rainfall instruments, and those choices can have substantial consequences for first-stage relevance. The same empirical relationship can appear strong or weak depending on how rainfall is measured, and these differences are often more pronounced when household FEs are included. Some rainfall measures are reasonable substitutes in particular settings, but there is little evidence that this substitutability holds consistently across countries, products, or specifications. Consequently, conclusions about instrument relevance depend in part on choices about how rainfall is measured rather than simply on the underlying economic relationship.


\subsection{Specification Search and Out-of-Sample Validation} \label{sec:search}

In the previous two sections we have documented concerns about rainfall satisfying the exclusion restriction while remaining relevant and about the scope for selective inference given the lack of substitutability among many potential IVs. We now bring these two concerns together by examining whether researcher discretion in choosing a rainfall metric can overcome the tension between instrument relevance and exogeneity.

To do this, we ask what happens to first-stage relevance when researchers search across alternative rainfall instruments. Suppose a researcher wants to use rainfall as an instrument for agricultural productivity. They could justify mean or median daily rainfall, total rainfall, rainy days, deviations, or any of the other measures in our data. They also have the choice of where to get their remote sensing data. If they examine only one rainfall measure from one data source, they get whatever first-stage relationship that measure produces. But if they examine ten plausible measures from two different remote sensing products, they can select whichever produces the strongest relationship and not report that they tested and discarded the other candidates. Given the number of ways to quantify rainfall and the number of precipitation datasets available, a researcher has many opportunities to find a seemingly strong instrument.

There are two competing explanations for why searching might help. One is that some rainfall measures genuinely capture the economically relevant features of precipitation better than others. Searching could identify those measures and improve first-stage relevance. The other is that, even if every candidate instrument is equally poor, the researcher may find one that looks unusually strong because of sampling variation.  The more measures they try, the greater the opportunity to find a large estimated relationship by chance. The selected regression alone cannot tell us which explanation is at work.

To formalize this logic, we simulate a researcher searching for the strongest rainfall instrument in a ``training'' sample, then ask whether the gains from searching persist in ``held-out'' data. If searching identifies measures that genuinely predict agricultural productivity better than others, those gains should also appear in the held-out sample. If the gains instead reflect chance patterns in the training data, they should diminish or disappear when evaluated on observations not used to select the instrument.

We have 14 rainfall metrics and six remote sensing products, which gives us 84 candidate instruments. For each country, we use enumeration areas (EAs) to randomly assign geographically connected households to five folds. Four folds form the training sample and the fifth the held-out sample. We then regress agricultural productivity on each of the 84 candidate instruments individually in the training data, using the year FE or the year and household FE specifications. We measure instrument strength using the partial correlation between rainfall and agricultural productivity after removing the variation explained by the fixed effects. For example, if the residualized rainfall metric and the residualized agricultural outcome have a correlation of $0.20$, its square, $0.04$, is the partial $R^{2}$, meaning rainfall explains $4\%$ of the variation left in agricultural productivity after accounting for the fixed effects.\footnote{Partial correlations place all rainfall metrics on a common scale, allowing us to compare instruments measured in millimeters, days, deviations, or percentages.} 

We simulate instrument search by randomly ordering the 84 candidate instruments and allowing the simulated researcher to consider the first $K$ instruments, where $K = 1, 2, 3, 5, 10, 20, 40, 60, 84$. The researcher selects the strongest candidate instrument among those $K$ based on the training sample. If $K = 1$, the researcher has no choice to make. If $K = 10$, then the researcher chooses the instrument with the largest partial $R^{2}$ among the ten candidates. We then evaluate that same instrument in the held-out sample. We repeat this selection and evaluation for each value of $K$, then repeat the entire exercise using 20 random orderings of the candidate instruments. Next, we rotate which of the five folds is held out, repeating the exercise for each fold. Finally, we randomly reassign geographic groups to folds 20 times and repeat the entire process. This produces 100 training/held-out splits, each with 20 random instrument orderings. Thus, for each country, outcome, and specification, we select $2,000$ instruments for each value of $K$, yielding $36,000$ partial correlations across the training and held-out samples. Across six countries, two outcomes, and two specifications, the exercise produces $864,000$ partial correlations.\footnote{To reduce computational costs, we estimate the 84 candidate regressions once per split, sample, and specification, then reuse the estimates across random orderings and values of $K$. This requires $403,200$ regressions, compared to $72,576,000$ if we reestimated all 84 candidates for every ordering and value of $K$.}

Figure~\ref{fig:front} shows how the strength of the selected instrument changes as the researcher considers more candidates. The horizontal axis reports how many candidate instruments the researcher was allowed to search while the vertical axis reports the partial correlation of the single selected instrument. Each panel distinguishes training and held-out results under the two specifications. Partial correlations from the training sample are reported in absolute value, while correlations from the held-out sample are oriented by the sign of the training correlation, so negative values indicate a reversal in sign. For each value of $K$, we calculate the median partial correlation across the 20 random instrument orderings within each training/held-out split. We then plot the median across the 100 splits, separately for training and held-out samples. The shaded bands show the $10^{th}$ and $90^{th}$ percentiles across splits.

Focusing on the two solid lines, which represent the partial correlations in the training data, it is clear that searching more instruments increases the apparent first-stage relevance. This is true in every country for both agricultural outcomes. Consider Niger's crop quantity results. With only year FEs and $K = 1$, the partial correlation of the instrument is $0.12$. But, given the chance to choose among 84 candidates, the partial correlation rises to $0.28$. Neither the sample nor the specification has changed, the researcher has just been allowed to examine more candidates. This is a mechanical consequence of instrument search: as the number of candidates increases, the strongest observed correlation can only stay the same or increase.

Turning one's attention to the dashed lines representing the partial correlations in the held-out data, much of the improvement survives validation in the year FE specifications. In Niger, the partial correlation when $K = 84$ is $0.27$, nearly the same as in the training data. This suggests that the gains from searching are not simply the result of overfitting to the training sample, at least when only year FEs are included. But, adding household FEs changes the payoff from searching. Again, consider Niger. In the training data, the partial correlation with household FEs and $K = 1$ is $0.04$ which increases to $0.14$ when $K = 84$. By comparison, in the held-out data, the partial correlation when $K = 1$ is $0.04$ and this value remains unchanged when $K = 84$. The same pattern generally holds in every country and for both outcomes. These comparisons suggest that instrument search is less successful at recovering reproducible first-stage relevance once we account for household heterogeneity.

Appendix Figure~\ref{fig:gain} provides another way to examine these results, reporting the change in first-stage partial correlation when a researcher searches all 84 candidate instruments rather than selecting one at random. With year FEs, the gains in training data generally persist in held-out samples. When household FEs are included, however, the held-out gains are considerably smaller and frequently near zero, even when searching produces positive gains in the training data. The results vary across countries and outcomes, but reinforce the finding that the gains from searching are less likely to replicate once we account for household heterogeneity.

While the figures in the previous sections established that accounting for household heterogeneity weakened instrument relevance and that there is a large degree of non-substitutability between instruments, Figure~\ref{fig:front} shows the consequences on instrument relevance of researchers taking advantage of that non-substitutability. Without controlling for household heterogeneity, searching among many plausible candidate instruments yields stronger instruments and those instruments continue to perform well when taken to a new but related sample. But these are also the specifications in which rainfall may be correlated with omitted time-invariant household characteristics that affect agricultural productivity. Once household FEs are included, searching still increases first-stage relevance in training data, but those gains largely disappear out of sample. Thus, the gains from instrument search are greatest and most reproducible in precisely those specifications where we have the strongest concerns about exogeneity.


\section{Conclusion}  \label{ChapterConclusion}
Rainfall remains a popular instrumental variable in the socioeconomic literature because it is determined outside the economic system. But external does not always ensure exogeneity. Additionally, researchers have wide latitude to select the source of their weather data and how they quantify the weather. We explore how this discretion in instrument selection, coupled with potential exclusion restriction violations, can undermine the credibility of causal identification.

To do this, we start by using generative AI to read and document the many ways in which rainfall is quantified and the many things rainfall instruments for. What we find is that many different measures of rainfall are used as IVs for the same endogenous variable. At the same time, the same measure of rainfall is used to instrument for many different endogenous variables. This empirical landscape raises two related concerns regarding the validity of rainfall as an IV. First is selective inference, where researchers have many plausible measures of rainfall to choose from, allowing them to select the one that produces the desired first-stage results. The second concern regards exclusion restriction violations in which rainfall's relation to so many different socioeconomic outcomes produces alternative causal pathways, violating rainfall's claim to exogeneity.

We then explore the practical implication of these concerns using rainfall to predict agricultural productivity, as one would in a first-stage regression. We examine rainfall's performance as an IV across many countries, weather data sources, and rainfall metrics. We show that in regressions that do not control for household heterogeneity, many rainfall metrics appear to be strong instruments across many different settings. However, once household heterogeneity is controlled for, rainfall develops a weak instrument problem. Documenting a change in both the size and precision of the estimated coefficient on rainfall, we infer that rainfall is likely correlated with household characteristics, such as geographic location or past experience with weather shocks. This finding reveals a tension between satisfying the relevance assumption and the exogeneity assumption.

We next examine the consequences of researchers' choice of rainfall metrics and remote sensing products. We find that these alternatives are not consistently substitutable. Different metrics constructed from the same precipitation data can produce different first-stage relationships, while the same metric constructed from different remote sensing products can yield coefficients that differ in sign, magnitude, and statistical significance. This creates considerable scope for researchers to search among plausible instruments and select those with the strongest first stage. Our final exercise demonstrates the consequences of this discretion. Searching among increasingly large sets of candidate instruments improves first-stage relevance, with much of the improvement persisting out of sample when we do not control for household heterogeneity. However, once household FEs are included, the gains from searching largely disappear out of sample. Thus, searching among many plausible rainfall instruments cannot overcome the tension between instrument relevance and exogeneity.

These findings show that differences in how rainfall is measured matter not only for empirical estimates, but also for the opportunities they create for selective instrument choice. Researchers using rainfall instruments should therefore justify their choice of metric and remote sensing product, demonstrate robustness to plausible alternatives and controls for household heterogeneity, and account for spatial dependence in statistical inference. Selecting the instrument with the strongest first stage is not a substitute for establishing a credible identification strategy. The problem extends beyond weather to other instruments whose apparent relevance may depend on persistent differences across units of observation. The weather is beyond the researcher's control; the choice of instrument is not.


\newpage
\singlespacing
\bibliographystyle{chicago}
\bibliography{LSMSref}

@article{ARC2,
	author = {Nicholas S. Novella and Wassila M. Thiaw},
	title = {African Rainfall Climatology Version 2 for Famine Early Warning Systems},
	journal = {Journal of Applied Meteorology and Climatology},
	volume = {52},
	number = {3},
	year = {2013},
	pages = {588-606}}

@article{BarriosEtAl10,
	author = {Salvador Barrios and Luisito Bertinelli and Eric Strobl},
	title = {Trends in Rainfall and Economic Growth in {A}frica: A Neglected Cause of the {A}frican Growth Tragedy},
	journal = {Review of Economics and Statistics},
	volume = {92},
	number = {2},
	year = {2010},
	pages = {350-66}}

@article{BarronEtAl14,
  author  = {Manuel Barron and Edward Miguel and Shanker Satyanath},
  title   = {Economic Shocks and Democratization in Africa},
  journal = {Political Science Research and Methods},
  volume  = {2},
  number  = {1},
  pages   = {33--47},
  year    = {2014}}

@article{BrodeurEtAl20,
    author = {Brodeur, Abel and Cook, Nikolai and Heyes, Anthony},
    title = {Methods Matter: p-Hacking and Publication Bias in Causal Analysis in Economics},
    journal = {American Economic Review},
    volume = {110},
    number = {11},
    year = {2020},
    pages = {3634-60}}

@article{BruckerCiccone11,
	author = {Markus Br\"{u}ckner and Antonio Ciccone},
	title = {Rain and the Democratic Window of Opportunity},
	journal = {Econometrica},
	volume = {79},
	number = {3},
	year = {2011},
	pages = {923-47}}

@article{BrucknerGradstein13,
  author  = {Br{\"u}ckner, Markus and Gradstein, Mark},
  title   = {Exogenous Volatility and the Size of Government in Developing Countries},
  journal = {Journal of Development Economics},
  year    = {2013},
  volume  = {105},
  pages   = {254--266}}

@article{CarsonYu26,
  author  = {Richard T. Carson and Yu, Chu A. (Alex)},
  title   = {Mismeasured and Misunderstood: Unmasking the Temperature Proxy Problem in Climate Impact Estimates},
  journal = {Journal of the Association of Environmental and Resource Economists},
  year    = {2026},
  volume  = {13},
  number  = {6},
  pages   = {1657--1701}}

@article{ChenEtAl17,
	author = {Joyce J. Chen and Valerie Mueller and Yuanyuan Jia and Tseng, Steven Kuo-Hsin},
	title = {Validating Migration Responses to Flooding Using Satellite and Vital Registration Data},
	journal = {American Economic Review},
	volume = {107},
	number = {5},
	year = {2017},
	pages = {441-45}}

@article{Ciccone11,
  author  = {Antonio Ciccone},
  title   = {Economic Shocks and Civil Conflict: A Comment},
  journal = {American Economic Journal: Applied Economics},
  volume  = {3},
  number  = {4},
  pages   = {215--227},
  year    = {2011}}

@article{CornoEtAl20,
	author = {Lucia Corno and Nicole Hildebrandt and Alessandra Voena},
	title = {Age of Marriage, Weather Shocks, and the Direction of Marriage Payments},
	journal = {Econometrica},
	volume = {88},
	number = {3},
	year = {2020},
	pages = {879-915}}

@article{Deaton10,
	author = {Angus Deaton},
	title = {Instruments, Randomization, and Learning about Development},
	journal = {Journal of Economic Literature},
	volume = {48},
	number = {2},
	year = {2010},
	pages = {424-55}}

@article{DellEtAl12,
    author = {Dell, Melissa and Jones, Benjamin F. and Olken, Benjamin A.},
    title = {Temperature Shocks and Economic Growth: Evidence from the Last Half Century},
    journal = {American Economic Journal: Macroeconomics},
    volume = {4},
    number = {3},
    year = {2012},
    pages = {66-95}}

@article{DellEtAl14,
    author = {Dell, Melissa and Jones, Benjamin F. and Olken, Benjamin A.},
    title = {What Do We Learn from the Weather? The New Climate-Economy Literature},
    journal = {Journal of Economic Literature},
    volume = {52},
    number = {3},
    year = {2014},
    pages = {740-98}}

@article{DescheneGreenstone07,
	author = {Olivier Desch{\^e}ne and Michael Greenstone},
	title = {The Economic Impacts of Climate Change: Evidence from Agricultural Output and Random Fluctuations in Weather},
	journal = {American Economic Review},
	volume = {97},
	number = {1},
	year = {2007},
	pages = {354-85}}

@article{DonaldsonStoreygard16,
	author = {Dave Donaldson and Adam Storeygard},
	title = {The View from Above: Applications of Satellite Data in Economics},
	journal = {Journal of Economic Perspectives},
	volume = {30},
	number = {4},
	year = {2016},
	pages = {171-98}}

@article{CHIRPS,
	author = {Chris Funk and Pete Peterson and Martin Landsfeld and Diego Pedreros and James Verdin and Shraddhanand Shukla and Gregory Husak and James Rowland and Laura Harrison and Andrew Hoell and Joel Michaelsen},
	title = {The climate hazards infrared precipitation with stations—a new environmental record for monitoring extremes},
	journal = {Scientific Data},
	volume = {2},
	year = {2015},
	pages = {150066}}

@article{Jayachandran06,
	author = {Seema Jayachandran},
	title = {Selling Labor Low: Wage Responses to Productivity Shocks in Developing Countries},
	journal = {Journal of Political Economy},
	volume = {114},
	number = {3},
	year = {2006},
	pages = {538-75}}

@article{JosephsonEtAl26,
    author  = {Anna Josephson and Jeffrey D. Michler and Talip Kilic and Siobhan Murray},
    title   = {The Mismeasure of Weather: Using Earth Observation Data for Estimation of Socioeconomic Outcomes},
    journal = {Journal of Development Economics},
    year    = {2026},
    volume  = {178},
    pages   = {103553}}

@article{Kaur19,
	author = {Supreet Kaur},
	title = {Nominal Wage Rigidity in Village Labor Markets},
	journal = {American Economic Review},
	volume = {109},
	number = {10},
	year = {2019},
	pages = {3585-616}}

@article{KonigEtAl18,
	author = {Michael D. K\"{o}nig and Dominic Rohner and Mathias Thoenig and Fabrizio Zilibotti},
	title = {Networks in Conflict: Theory and Evidence from the {G}reat {W}ar of {A}frica},
	journal = {Econometrica},
	volume = {85},
	number = {4},
	year = {2017},
	pages = {1093-1132}}

@article{KranzPutz22,
  author  = {Kranz, Sebastian and P{\"u}tz, Peter},
  title   = {Methods Matter: p-Hacking and Publication Bias in Causal Analysis in Economics: Comment},
  journal = {American Economic Review},
  year    = {2022},
  volume  = {112},
  number  = {9},
  pages   = {3124--3136}}

@article{MacciniYang09,
    author = {Maccini, Sharon and Yang, Dean},
    title = {Under the Weather: Health, Schooling, and Economic Consequences of Early-Life Rainfall},
    journal = {American Economic Review},
    volume = {99},
    number = {3},
    year = {2009},
    pages = {1006-26}}

@article{MiguelEtAl04,
    author = {Edward Miguel and Shanker Satyanath and Ernest Sergenti},
    title = {Economic Shocks and Civil Conflict: An Instrumental Variables Approach},
    journal = {Journal of Political Economy},
    volume = {112},
    number = {4},
    year = {2004},
    pages = {725-53}}

@article{MiguelSatyanath11,
  author  = {Edward Miguel and Shanker Satyanath},
  title   = {Re-examining Economic Shocks and Civil Conflict},
  journal = {American Economic Journal: Applied Economics},
  volume  = {3},
  number  = {4},
  pages   = {228--232},
  year    = {2011}}

@article{Morten19,
	author = {Melanie Morten},
	title = {Temporary Migration and Endogenous Risk Sharing in Village {I}ndia},
	journal = {Journal of Political Economy},
	volume = {127},
	number = {1},
	year = {2019},
	pages = {1-46}}

@Article{OleaPflueger13,
    author  = {Olea, Jos{\'e} Luis Montiel and Carolin Pflueger},
    title   = {A Robust Test for Weak Instruments},
    journal = {Journal of Business \& Economic Statistics},
    year    = {2013},
    volume  = {31},
    number  = {3},
    pages   = {358--369}}

@article{Proctoretal23,
	author = {Jonathan Proctor and Tamma Carleton and Sandy Sum},
	title = {Parameter Recovery Using Remotely Sensed Variables},
    journal = {Journal of the Association of Environmental and Resource Economists},
	volume = {},
    year = {2026},
    note = {Accepted},
	pages = {}}

@article{RosenzweigWolpin00,
  author  = {Rosenzweig, Mark R. and Wolpin, Kenneth I.},
  title   = {Natural ``Natural Experiments'' in Economics},
  journal = {Journal of Economic Literature},
  volume  = {38},
  number  = {4},
  year    = {2000},
  pages   = {827--874}
}

@article{Sarsons15,
	author = {Heather Sarsons},
	title = {Rainfall and Conflict: A Cautionary Tale},
	journal = {Journal of Development Economics},
	volume = {115},
	year = {2015},
	pages = {62-72}}

@article{ShahSteinberg17,
	author = {Manisha Shah and Bryce Millett Steinberg},
	title = {Drought of Opportunities: Contemporaneous and Long-Term Impacts of Rainfall Shocks on Human Capital},
	journal = {Journal of Political Economy},
	volume = {125},
	number = {2},
	year = {2017},
	pages = {527-61}}

@article{StaigerStock97,
    author  = {Douglas Staiger and James H. Stock},
    title   = {Instrumental Variables Regression with Weak Instruments},
    journal = {Econometrica},
    year    = {1997},
    volume  = {65},
    number  = {3},
    pages   = {557--586}}

@incollection{BenamiEtAl26,
	author = {Elinor Benami and Jeffrey D. Michler and Anna Josephson and Michael Cecil and Gine Maskell},
	title = {The uses (and misuses) of Earth Observation data for weather and vegetation analysis},
	booktitle = {Geospatial Impact Evaluation in Practice},
	editor = {Ariel Ben-Yishay and Kunwar Singh},
	publisher = {Francis \& Taylor},
    address = {London},
	year = {2026},
	pages = {XX-XX}}

@Misc{MERRA2,
	author = {Michael Bosilovich and Rob Lucchesi and Max Suarez},
	title = {{MERRA}-2: File Specification},
	year = {2016},
	note = {GMAO Office Note No. 9 (Version 1.1). \url{http://gmao.gsfc.nasa.gov/pubs/office_notes}}}

@Misc{ERA5,
	author = {Hersbach, H. and Bell, B. and Berrisford, P. and Biavati, G. and Hor\'{a}nyi, A. and Mu\~{n}oz Sabater, J. and Nicolas, J. and Peubey, C. and Radu, R. and Rozum, I. and Schepers, D.and Simmons, A. and Soci, C. and Dee, D. and Th\'{e}paut, J-N.},
	title = {{ERA}5 hourly data on single levels from 1940 to present},
	year = {2018},
	howpublished = {Copernicus Climate Change Service (C3S) Climate Data Store (CDS)},
	note = {\url{10.24381/cds.adbb2d47}}}

@Misc{MDJ26,
	author = {Jeffrey D. Michler and Kieran Douglas and Anna Josephson},
	title = {Mining Meaning: Measurement Error in AI-Assisted Literature Reviews},
	year = {2026},
	howpublished = {arXiv.org. September 23. \href{https://arxiv.org/abs/2609.27686}{https://arxiv.org/abs/2609.27686}}}

@Misc{MichlerEtAl21WB,
	author = {Jeffrey D. Michler and Anna Josephson and Talip Kilic and Siobhan Murray},
	title = {Estimating the Impact of Weather on Agriculture},
	year = {2021},
	howpublished = {World Bank Policy Research Working Paper, No. 9867}}

@Misc{ETH1,
	author = {{Central Statistics Agency of Ethiopia (CSA)}},
	title = {{E}thiopia {R}ural {S}ocioeconomic {S}urvey 2011-2012},
	year = {2014},
	note = {Public Use Dataset. Ref: ETH\_2011\_ERSS\_v01\_M. Downloaded from \url{https://microdata.worldbank.org/index.php/catalog/2053} on 6 September 2019}}

@Misc{ETH2,
	author = {{Central Statistics Agency of Ethiopia (CSA)}},
	title = {{E}thiopia {S}ocioeconomic {S}urvey 2013-2014},
	year = {2015},
	note = {Public Use Dataset. Ref: ETH\_2013\_ESS\_v02\_M. Downloaded from \url{https://microdata.worldbank.org/index.php/catalog/2053} on 6 September 2019}}

@Misc{ETH3,
	author = {{Central Statistics Agency of Ethiopia (CSA)}},
	title = {{E}thiopia {S}ocioeconomic {S}urvey 2015-2016, {W}ave 3},
	year = {2017},
	note = {Public Use Dataset. Ref: ETH\_2015\_ESS\_v02\_M. Downloaded from \url{https://microdata.worldbank.org/index.php/catalog/2783} on 6 September 2019}}

@Misc{ETH4,
	author = {{Central Statistics Agency of Ethiopia (CSA)}},
	title = {{E}thiopia {S}ocioeconomic {S}urvey 2018-2019},
	year = {2020},
	note = {Public Use Dataset. Ref: ETH\_2018\_ESS\_v03\_M. Downloaded from \url{https://microdata.worldbank.org/index.php/catalog/3823} on 9 February 2024}}

@Misc{ETH5,
	author = {{Central Statistics Agency of Ethiopia (CSA)}},
	title = {{E}thiopia {S}ocio-{E}conomic {P}anel {S}urvey 2021-2022},
	year = {2024},
	note = {Public Use Dataset. Ref: ETH\_2021\_ESPS-W5\_v03\_M. Downloaded from \url{https://microdata.worldbank.org/index.php/catalog/6161} on 15 January 2024}}

@Misc{MWI1,
	author = {{National Statistical Office (NSO)}},
	title = {{M}alawi {T}hird {I}ntegrated {H}ousehold {S}urvey 2010-2011},
	year = {2012},
	note = {Public Use Dataset. Ref: MWI\_2010\_IHS-III\_v01\_M. Downloaded from \url{https://microdata.worldbank.org/index.php/catalog/1003} on 6 September 2019}}

@Misc{MWI2,
	author = {{National Statistical Office (NSO)}},
	title = {{M}alawi {I}ntegrated {H}ousehold {P}anel {S}urvey 2010-2013 (Short-Term Panel, 204 {EA}s)},
	year = {2015},
	note = {Public Use Dataset. Ref: MWI\_2010-2013\_IHPS\_v01\_M. Downloaded from \url{https://microdata.worldbank.org/index.php/catalog/2248} on 6 September 2019}}

@Misc{MWI3,
	author = {{National Statistical Office (NSO)}},
	title = {{M}alawi {I}ntegrated {H}ousehold {P}anel {S}urvey 2010-2013-2016-2019 (Long-Term Panel, 102 {EA}s)},
	year = {2020},
	note = {Public Use Dataset. Ref: MWI\_2010-2019\_IHPS\_v06\_M. Downloaded from \url{https://microdata.worldbank.org/index.php/catalog/3819 } on 21 May 2024}}

@Misc{MWI4,
	author = {{National Statistical Office (NSO)}},
	title = {{M}alawi {F}ourth {I}ntegrated {H}ousehold {S}urvey 2016-2017},
	year = {2017},
	note = {Public Use Dataset. Ref: MWI\_2016\_IHS-IV\_v04\_M. Downloaded from \url{https://microdata.worldbank.org/index.php/catalog/2936} on 6 September 2019}}

@Misc{MWI5,
	author = {{National Statistical Office (NSO)}},
	title = {{M}alawi {F}ifth {I}ntegrated {H}ousehold {S}urvey 2019-2020},
	year = {2020},
	note = {Public Use Dataset. Ref: MWI\_2019\_IHS-V\_v06\_M. Downloaded from \url{https://microdata.worldbank.org/index.php/catalog/3818} on 9 February 2024}}

@Misc{NGR1,
	author = {{Survey and Census Division, National Institute of Statistics, Niger (NIS)}},
	title = {{N}ational {S}urvey on {H}ousehold {L}iving {C}onditions and {A}griculture 2011},
	year = {2014},
	note = {Public Use Dataset. Ref: NER\_2011\_ECVMA\_v01\_M. Downloaded from \url{https://microdata.worldbank.org/index.php/catalog/2050} on 6 September 2019}}

@Misc{NGR2,
	author = {{Survey and Census Division, National Institute of Statistics, Niger (NIS)}},
	title = {{N}ational {S}urvey on {H}ousehold {L}iving {C}onditions and {A}griculture (ECVMA) 2014},
	year = {2016},
	note = {Public Use Dataset. Ref: NER\_2014\_ECVMA\_v02\_M. Downloaded from \url{https://microdata.worldbank.org/index.php/catalog/2676} on 6 September 2019}}

@Misc{NGA1,
	author = {{National Bureau of Statistics (NBS)}},
	title = {{N}igeria {G}eneral {H}ousehold {S}urvey ({GHS}), {P}anel 2010-2011, {W}ave 1},
	year = {2012},
	note = {Public Use Dataset. Ref: NGA\_2010\_GHSP-W1\_v04\_M. Downloaded from \url{https://microdata.worldbank.org/index.php/catalog/1002} on 6 September 2019}}

@Misc{NGA2,
	author = {{National Bureau of Statistics (NBS)}},
	title = {{N}igeria {G}eneral {H}ousehold {S}urvey, {P}anel 2012-2013, {W}ave 2},
	year = {2014},
	note = {Public Use Dataset. Ref: NGA\_2012\_GHSP-W2\_v02\_M. Downloaded from \url{https://microdata.worldbank.org/index.php/catalog/1952} on 6 September 2019}}

@Misc{NGA3,
	author = {{National Bureau of Statistics (NBS)}},
	title = {{N}igeria {G}eneral {H}ousehold {S}urvey, {P}anel 2015-2016, {W}ave 3},
	year = {2016},
	note = {Public Use Dataset. Ref: NGA\_2015\_GHSP-W3\_v02\_M. Downloaded from \url{https://microdata.worldbank.org/index.php/catalog/2734} on 6 September 2019}}

@Misc{NGA4,
	author = {{National Bureau of Statistics (NBS)}},
	title = {{N}igeria {G}eneral {H}ousehold {S}urvey, {P}anel 2018-2019, {W}ave 4},
	year = {2019},
	note = {Public Use Dataset. Ref: NGA\_2018\_GHSP-W4\_v03\_M. Downloaded from \url{https://microdata.worldbank.org/index.php/catalog/3557} on 9 February 2024}}

@Misc{TZA1,
	author = {{Tanzania National Bureau of Statistics (TNBS)}},
	title = {{T}anzania {N}ational {P}anel {S}urvey 2008-2009, {W}ave 1},
	year = {2011},
	note = {Public Use Dataset. Ref: TZA\_2008\_NPS-R1\_v03\_M. Downloaded from \url{https://microdata.worldbank.org/index.php/catalog/76} on 6 September 2019}}

@Misc{TZA2,
	author = {{Tanzania National Bureau of Statistics (TNBS)}},
	title = {{T}anzania {N}ational {P}anel {S}urvey 2010-2011, {W}ave 2},
	year = {2012},
	note = {Public Use Dataset. Ref: TZA\_2010\_NPS-R2\_v03\_M. Downloaded from \url{https://microdata.worldbank.org/index.php/catalog/1050} on 6 September 2019}}

@Misc{TZA3,
	author = {{Tanzania National Bureau of Statistics (TNBS)}},
	title = {{T}anzania {N}ational {P}anel {S}urvey 2012-2013, {W}ave 3},
	year = {2015},
	note = {Public Use Dataset. Ref: TZA\_2012\_NPS-R3\_v01\_M. Downloaded from \url{https://microdata.worldbank.org/index.php/catalog/2252} on 6 September 2019}}

@Misc{TZA4,
	author = {{Tanzania National Bureau of Statistics (TNBS)}},
	title = {{T}anzania {N}ational {P}anel {S}urvey 2014-2015, {W}ave 4},
	year = {2017},
	note = {Public Use Dataset. Ref: TZA\_2014\_NPS-R4\_v03\_M. Downloaded from \url{https://microdata.worldbank.org/index.php/catalog/2862} on 6 September 2019}}

@Misc{TZA5,
	author = {{Tanzania National Bureau of Statistics (TNBS)}},
	title = {{T}anzania {N}ational {P}anel {S}urvey 2019-2020 - {E}xtended {P}anel with {S}ex {D}isaggregated {D}ata},
	year = {2021},
	note = {Public Use Dataset. Ref: TZA\_2019\_NPS-SDD\_v06\_M. Downloaded from \url{https://microdata.worldbank.org/index.php/catalog/3885} on 9 February 2024}}

@Misc{TZA6,
	author = {{Tanzania National Bureau of Statistics (TNBS)}},
	title = {{T}anzania {N}ational {P}anel {S}urvey 2020-2021, {W}ave 5},
	year = {2023},
	note = {Public Use Dataset. Ref: TZA\_2020\_NPS-R5\_v02\_M. Downloaded from \url{https://microdata.worldbank.org/index.php/catalog/5639} on 9 February 2024}}

@Misc{UGA1,
	author = {{Uganda Bureau of Statistics (UBOS)}},
	title = {{U}ganda {N}ational {P}anel {S}urvey 2005-2009},
	year = {2012},
	note = {Public Use Dataset. Ref: UGA\_2005-2009\_UNPS\_v01\_M. Downloaded from \url{https://microdata.worldbank.org/index.php/catalog/1001} on 6 September 2019}}

@Misc{UGA2,
	author = {{Uganda Bureau of Statistics (UBOS)}},
	title = {{U}ganda {N}ational {P}anel {S}urvey 2010-2011},
	year = {2014},
	note = {Public Use Dataset. Ref: UGA\_2010\_UNPS\_v01\_M. Downloaded from \url{https://microdata.worldbank.org/index.php/catalog/2166} on 6 September 2019}}

@Misc{UGA3,
	author = {{Uganda Bureau of Statistics (UBOS)}},
	title = {{U}ganda {N}ational {P}anel {S}urvey 2011-2012, {W}ave {III}},
	year = {2014},
	note = {Public Use Dataset. Ref: UGA\_2011\_UNPS\_v01\_M. Downloaded from \url{https://microdata.worldbank.org/index.php/catalog/2059} on 6 September 2019}}

@Misc{UGA4,
	author = {{Uganda Bureau of Statistics (UBOS)}},
	title = {{U}ganda {N}ational {P}anel {S}urvey 2013-2014},
	year = {2016},
	note = {Public Use Dataset. Ref: UGA\_2013\_UNPS\_v02\_M. Downloaded from \url{https://microdata.worldbank.org/index.php/catalog/2663} on 9 February 2024}}

@Misc{UGA5,
	author = {{Uganda Bureau of Statistics (UBOS)}},
	title = {{U}ganda {N}ational {P}anel {S}urvey 2015-2016},
	year = {2019},
	note = {Public Use Dataset. Ref: UGA\_2015\_UNPS\_v02\_M. Downloaded from \url{https://microdata.worldbank.org/index.php/catalog/3460} on 9 February 2024}}

@Misc{UGA7,
	author = {{Uganda Bureau of Statistics (UBOS)}},
	title = {{U}ganda {N}ational {P}anel {S}urvey 2019-2020},
	year = {2021},
	note = {Public Use Dataset. Ref: UGA\_2019\_UNPS\_v03\_M. Downloaded from \url{https://microdata.worldbank.org/index.php/catalog/3902} on 9 February 2024}}

@Misc{Priem2022-pv,
	author = {Priem, Jason and Piwowar, Heather and Orr, Richard},
	title = {{OpenAlex}: A fully-open index of scholarly works, authors,
                   venues, institutions, and concepts},
	year = {2022},
	howpublished = {arXiv.org. June 17. \href{https://arxiv.org/abs/2205.01833v2}{https://arxiv.org/abs/2205.01833}}}

@ARTICLE{article,
    author = {{Author}, First. and {Author}, Second. and {Author}, Third},
    title = {Random article about some crap},
    journal = {Random Journal},
    year = 2002,
    month = jan, 
    volume = 666,
    pages = {1-20},
}

@MISC{Michler2019-og,
  title    = "Empirically estimating the impact of weather on agriculture.
              {OSF} Registries. {July} 1",
  author   = "Michler, J D and Josephson, A and Kilic, T and Murray, S",
  year     =  2019
}

@ARTICLE{Amare2018-oi,
  title     = "Rainfall shocks and agricultural productivity: Implication for
               rural household consumption",
  author    = "Amare, Mulubrhan and Jensen, Nathaniel D and Shiferaw, Bekele
               and Ciss{\'e}, Jennifer Denno",
  journal   = "Agricultural Systems",
  publisher = "Elsevier",
  volume    =  166,
  pages     = "79--89",
  year      =  2018
}

@ARTICLE{Bruckner2012-sx,
  title     = "Economic growth, size of the agricultural sector, and
               urbanization in {Africa}",
  author    = "Br{\"u}ckner, Markus",
  journal   = "Journal of Urban Economics",
  publisher = "Elsevier",
  volume    =  71,
  number    =  1,
  pages     = "26--36",
  year      =  2012
}

@ARTICLE{Brueckner2020-ai,
  title     = "On the relationship between domestic saving and the current
               account: Evidence and theory for developing countries",
  author    = "Br{\"u}ckner, Markus and Paczos, Wojtek and Pappa, Evi",
  journal   = "Journal of Money Credit \& Banking",
  publisher = "Wiley",
  volume    =  52,
  number    =  5,
  pages     = "1071--1106",
  year      =  2020,
  copyright = "http://onlinelibrary.wiley.com/termsAndConditions\#vor",
  language  = "en"
}

@ARTICLE{Hansford2010-to,
  title     = "Estimating the Electoral Effects of Voter Turnout",
  author    = "Hansford, Thomas G and Gomez, Brad T",
  journal   = "American Political Science Review",
  publisher = "Cambridge University Press",
  volume    =  104,
  number    =  2,
  pages     = "268--288",
  year      =  2010
}

@ARTICLE{Fontenla2019-xn,
  title    = "Pollution and the choice of where to work and live within {Mexico
              City}",
  author   = "Fontenla, Mat{\'\i}as and Ben Goodwin, M and Gonzalez, Fidel",
  journal  = "Latin American Economic Review",
  volume   =  28,
  number   =  1,
  pages    = "11",
  year     =  2019
}

@ARTICLE{Veljanoska2022-af,
  title     = "Do remittances promote fertilizer use? {T}he case of {Ugandan}
               farmers",
  author    = "Veljanoska, Stefanija",
  journal   = "American Journal of Agricultural Economics",
  publisher = "Wiley",
  volume    =  104,
  number    =  1,
  pages     = "273--293",
  year      =  2022,
  copyright = "http://onlinelibrary.wiley.com/termsAndConditions\#vor",
  language  = "en"
}

@ARTICLE{Bruckner2014-ss,
  title    = "Government spending cyclicality: Evidence from transitory and
              persistent shocks in developing countries",
  author   = "Br{\"u}ckner, Markus and Gradstein, Mark",
  journal  = "Journal of Development Economics",
  volume   =  111,
  pages    = "107--116",
  year     =  2014
}

@ARTICLE{Hanandita2014-uk,
  title    = "Does poverty reduce mental health? {An} instrumental variable
              analysis",
  author   = "Hanandita, Wulung and Tampubolon, Gindo",
  journal  = "Social Science \& Medicine",
  volume   =  113,
  pages    = "59--67",
  year     =  2014,
  language = "en"
}

@article{Mellon2023-un,
	author = {Mellon, Jonathan},
	title = {Rain, Rain, Go Away: 194 Potential Exclusion-Restriction Violations for Studies Using Weather as an Instrumental Variable},
	journal = {American Journal of Political Science},
	volume = {69},
    number = {3},
	year = {2025},
	pages = {881-898}}

@ARTICLE{Tarnavsky2014-kp,
  title     = "Extension of the {TAMSAT} {Satellite-Based} Rainfall Monitoring
               over {Africa} and from 1983 to Present",
  author    = "Tarnavsky, Elena and Grimes, David and Maidment, Ross and Black,
               Emily and Allan, Richard P and Stringer, Marc and Chadwick,
               Robin and Kayitakire, Francois",
  journal   = "Journal of Applied Meteorology \& Climatology",
  publisher = "American Meteorological Society",
  volume    =  53,
  number    =  12,
  pages     = "2805--2822",
  year      =  2014,
  language  = "en"
}

@ARTICLE{Munley2023-hz,
  title    = "The impact of voter turnout on referendum outcomes: evidence from
              {Ireland}",
  author   = "Munley, Vincent and Garcia-Rodriguez, Abian and Redmond, Paul",
  journal  = "Public Choice",
  volume   =  194,
  number   =  3,
  pages    = "369--393",
  year     =  2023
}

@ARTICLE{Georgiadis2021-zo,
  title     = "Maternal undernutrition in adolescence and child human capital
               development over the life course: Evidence from an international
               cohort study",
  author    = "Georgiadis, Andreas and Benny, Liza and Dornan, Paul and
               Behrman, Jere",
  journal   = "Economica",
  publisher = "Wiley",
  volume    =  88,
  number    =  352,
  pages     = "942--968",
  year      =  2021,
  copyright = "http://creativecommons.org/licenses/by/4.0/",
  language  = "en"
}

@ARTICLE{Palacios2021-eu,
  title     = "The Effects of Agricultural Income Shocks on Forced Migration:
               Evidence from {Colombia}",
  author    = "Palacios, Paola and P{\'e}rez-Uribe, Miguel A",
  journal   = "Peace Economics, Peace Science and Public Policy",
  publisher = "De Gruyter",
  volume    =  27,
  number    =  3,
  pages     = "311--340",
  year      =  2021,
  language  = "en"
}

@ARTICLE{Trinh2022-dt,
  title     = "Household expenditure and child health in {Vietnam}: analysis of
               longitudinal data",
  author    = "Trinh, Trong-Anh and Srivastava, Preety and Brown, Sarah",
  journal   = "Journal of Demographic Economics",
  publisher = "Cambridge University Press",
  volume    =  88,
  number    =  3,
  pages     = "351--377",
  year      =  2022
}

@ARTICLE{Ngoma_undated-lb,
  title     = "Climate shocks, vulnerability, resilience and livelihoods in
               rural {Zambia}",
  author    = "Ngoma, Hambulo and Finn, Arden and Kabisa, Mulako",
  journal   = "Climate and Development",
  volume    = "16",
  pages     = "1--12",
  year      = "2024"
}

@ARTICLE{Faradiba2021-nc,
  title     = "The effect of rainfall on the spread of malaria in {Indonesia}",
  author    = "Faradiba, Faradiba",
  journal   = "International Journal of Community Medicine and Public Health",
  publisher = "Medip Academy",
  volume    =  8,
  number    =  3,
  pages     = "1146--1150",
  year      =  2021,
  language  = "en"
}

@ARTICLE{Lind2020-yt,
  title     = "Rainy day politics. An instrumental variables approach to the
               effect of parties on political outcomes",
  author    = "Lind, Jo Thori",
  journal   = "European Journal of Political Economy",
  publisher = "Elsevier",
  volume    =  61,
  pages     = "101821",
  year      =  2020
}

@ARTICLE{Rudolph2020-ku,
  title     = "Turning out to turn down the {EU}: the mobilisation of
               occasional voters and {Brexit}",
  author    = "Rudolph, Lukas",
  journal   = "Journal of European Public Policy",
  publisher = "Routledge",
  volume    =  27,
  number    =  12,
  pages     = "1858--1878",
  year      =  2020
}

@ARTICLE{Kalemli-Ozcan2020-ef,
  title    = "Does trade cause capital to flow? Evidence from historical
              rainfall",
  author   = "Kalemli-{\"O}zcan, Sebnem and Nikolsko--Rzhevskyy, Alex and Kwak,
              Jun Hee",
  journal  = "Journal of Development Economics",
  volume   =  147,
  pages    = "102537",
  year     =  2020
}

@Misc{Hassan2020-hw,
	author = {Hassan, Gazi},
	title = {Clean Energy and Household Remittances in {Bangladesh}: Evidence from a Natural Experiment},
	year = {2020},
	howpublished = {CAMA Working Paper No. 33/2020}}

@Misc{Stock2002-qo,
	author = {Stock, James H and Yogo, Motohiro},
	title = {Testing for Weak Instruments in Linear {IV} Regression},
	howpublished = {{NBER} Working Paper 284},
	year = {2002}}

@ARTICLE{Andrews2019-uj,
  title     = "Weak Instruments in Instrumental Variables Regression: Theory
               and Practice",
  author    = "Andrews, Isaiah and Stock, James H and Sun, Liyang",
  journal   = "Annual Review of Economics",
  volume    = "11",
  year      = {2019},
  pages     = "727-753"}

@article{Angrist1995-pb,
	author = {Angrist, Joshua D. and Imbens, Guido W.},
	title = {Identification and Estimation of Local Average Treatment Effects},
	journal = {Econometrica},
	volume = {62},
	number = {2},
	year = {1995},
	pages = {467-475}}

@ARTICLE{Kiviet2020-zo,
  title    = "Testing the impossible: Identifying exclusion restrictions",
  author   = "Kiviet, Jan F",
  journal  = "Journal of Econometrics",
  volume   =  218,
  number   =  2,
  pages    = "294--316",
  year     =  2020
}

@ARTICLE{Novella2013-se,
  title     = "{African Rainfall Climatology Version 2 for Famine Early Warning
               Systems}",
  author    = "Novella, Nicholas S and Thiaw, Wassila M",
  journal   = "Journal of Applied Meteorology \& Climatology",
  publisher = "American Meteorological Society",
  volume    =  52,
  number    =  3,
  pages     = "588--606",
  year      =  2013,
  language  = "en"
}

@ARTICLE{Funk2015-gb,
  title     = "The climate hazards infrared precipitation with stations---a new
               environmental record for monitoring extremes",
  author    = "Funk, Chris and Peterson, Pete and Landsfeld, Martin and
               Pedreros, Diego and Verdin, James and Shukla, Shraddhanand and
               Husak, Gregory and Rowland, James and Harrison, Laura and Hoell,
               Andrew and Michaelsen, Joel",
  journal   = "Scientific Data",
  publisher = "Nature Publishing Group",
  volume    =  2,
  number    =  1,
  pages     = "1--21",
  year      =  2015,
  language  = "en"
}

@misc{GargandFetzer25,
      title={Causal Claims in Economics}, 
      author={Prashant Garg and Thiemo Fetzer},
      year={2025},
      note={arXiv: 2501.06873} 
}

@misc{BriggsEtAl26,
  author       = {Ryan C. Briggs and Jonathan Mellon and Vincent Arel-Bundock},
  title        = {It Must Be Very Hard to Publish Null Results},
  year         = {2026},
  note         = {OSF DOI - 10.31235/osf.io/zr5vf\_v1}
  }


\newpage 
\FloatBarrier


\begin{landscape}
\begin{table}[htbp]	\centering
    \caption{Sources of Precipitation Weather Data}  \label{tab:weathersources}
	\scalebox{0.8}
	{ \setlength{\linewidth}{.1cm}\newcommand{\contents}
		{\begin{tabular}{p{0.5\linewidth} cccccc}
            \\[-1.8ex]\hline 
			\hline \\[-1.8ex]
            Dataset & Length of record & Resolution $(^{\circ})$ & $\approx$Grid size (km) & Time step & Data & Units \\
            \midrule \
            African Rainfall Climatology version 2 (ARC2) & 1983-current & $0.1$ & $11 \times 11$ & daily & total precip & mm \\
            Climate Hazards group InfraRed Precipitation with Station data (CHIRPS) & 1981-current & $0.05$ & $5.5 \times 5.5$ & daily & total precip & mm \\
            CPC Global Unified Gauge-Based Analysis of Daily Precipitation & 1979-current & $0.5$ & $55 \times 55$ & daily & total precip & mm \\
            European Centre for Medium-Range Weather Forecasts (ECMWF) ERA5 & 1979-current & $0.28$ & $31 \times 31$ & hourly & total precip & m \\
            Modern-Era Retrospective analysis for Research and Applications, version 2 (MERRA-2) & 1980-current & $0.625\times0.5$ & $69 \times 55$ & hourly & rain rate & kg m$^{-2}$ s$^{-1}$ \\
            Tropical Applications of Meteorology using SATellite data  and ground-based observations (TAMSAT) & 1983-current & $0.0375$ & $4.1 \times 4.1$ & daily & total precip & mm \\
			\\[-1.8ex]\hline 
			\hline \\[-1.8ex]
    		\multicolumn{7}{l}{\footnotesize \textit{Note}: The table, adapted from \cite{Michler2019-og}, summarizes the remote sensing sources and related details for precipitation data.}
    	\end{tabular}}
	\setbox0=\hbox{\contents}
    \setlength{\linewidth}{\wd0-2\tabcolsep-.25em}
    \contents}
\end{table}
\end{landscape}

\begin{table}[htbp]	\centering
	\caption{Rainfall Variable Transformations} \label{tab:Wvar}
	\scalebox{.8}
	{ \setlength{\linewidth}{.1cm}\newcommand{\contents}
		{\begin{tabular}{ll}
			\\[-1.8ex]\hline 
			\hline \\[-1.8ex]
			\multicolumn{1}{l}{Variable} & \multicolumn{1}{l}{Definition} \\
            \midrule
			\multicolumn{1}{l}{Daily rainfall} & \multicolumn{1}{p{12cm}}{Total rainfall in the day.} \\
			\multicolumn{1}{l}{Mean} & \multicolumn{1}{p{12cm}}{The first moment of the daily rainfall distribution for the growing season.} \\
			\multicolumn{1}{l}{Median} & \multicolumn{1}{p{12cm}}{The median daily rainfall for the growing season.} \\
			\multicolumn{1}{l}{Variance} & \multicolumn{1}{p{12cm}}{The second central moment of the daily rainfall distribution.} \\
			\multicolumn{1}{l}{Skew} & \multicolumn{1}{p{12cm}}{The standardized third central moment of the daily rainfall distribution.} \\
			\multicolumn{1}{l}{Total} & \multicolumn{1}{p{12cm}}{Cumulative daily rainfall for the growing season.} \\
			\multicolumn{1}{l}{Deviations in total rainfall} & \multicolumn{1}{p{12cm}}{Cumulative daily rainfall minus the long-run average.} \\
			\multicolumn{1}{l}{Scaled deviations in total rainfall} & \multicolumn{1}{p{12cm}}{The z-score for cumulative daily rainfall.} \\
			\multicolumn{1}{l}{Rainfall days} & \multicolumn{1}{p{12cm}}{The number of days with at least 1 mm of rain for the growing season.} \\
			\multicolumn{1}{l}{Deviation in rainfall days} & \multicolumn{1}{p{12cm}}{The number of days with rain minus the long-run average.} \\
			\multicolumn{1}{l}{No rain days} & \multicolumn{1}{p{12cm}}{The number of days with less than 1 mm of rain for the growing season.} \\
			\multicolumn{1}{l}{Deviation in no rain days} & \multicolumn{1}{p{12cm}}{The number of days without rain minus the long-run average.} \\
			\multicolumn{1}{l}{Share of rainy days} & \multicolumn{1}{p{12cm}}{The percent of growing season days with rain.} \\
			\multicolumn{1}{l}{Deviation in share of rainy days} & \multicolumn{1}{p{12cm}}{The percent of days with rain minus the long-run average.} \\
			\multicolumn{1}{l}{Intra-season dry spells} & \multicolumn{1}{p{12cm}}{The maximum number of days without rain during the growing season.} \\
            \\[-1.8ex]\hline 
			\hline \\[-1.8ex]
			\multicolumn{2}{p{\linewidth}}{\footnotesize  \textit{Note}: The table presents definitions for included rainfall variable transformations from weather sources defined in \cite{Michler2019-og}. Growing season is determined for each country following \href{http://www.fao.org/agriculture/seed/cropcalendar/welcome.do}{FAO crop calendar}. The unit of measure for rainfall is mm. For variables when ``long run'' is referenced, long run is defined as the entire length of the weather dataset. While each weather source has a different start date, to ensure a uniform time series all datasets were truncated to begin in 1983.} \\
		\end{tabular}}
	\setbox0=\hbox{\contents}
    \setlength{\linewidth}{\wd0-2\tabcolsep-.25em} \contents}
\end{table}

\begin{table}[htbp]	\centering
    \caption{Sources of Household Data}  \label{tab:lsmscountry}
	\scalebox{0.8}
	{ \setlength{\linewidth}{.1cm}\newcommand{\contents}
		{\begin{tabular}{llrrr}
            \\[-1.8ex]\hline 
			\hline \\[-1.8ex]
            Country & Survey Name & Years & Original $n$ & Final $n$  \\
            \midrule
            Ethiopia & Ethiopia Socioeconomic Survey (ESS) & 2011/2012 & 3,969 & 1,689 \\
                        & & 2013/2014 & 5,262 & 2,865 \\
                        & & 2015/2016 & 4,954 & 2,718 \\
                        & & 2018/2019 & 7,527 & 1,996 \\
                        & & 2021/2022 & 4,999 & 1,406 \\
            Malawi & Integrated Household Panel Survey (IHPS)  & 2010/2011 & 3,247 & 2,250 \\
                        & & 2013 & 4,000 & 2,472 \\
                        & & 2016 & 2,508 & 1,845 \\
                        & & 2019 & 3,178 & 2,330 \\
            Niger & Enqu\^{e}te Nationale sur les Conditions de Vie des & 2011 & 3,968 & 2,223 \\
                        & $\:$ M\'{e}nages et l'Agriculture (ECVMA) & 2014 & 3,617 & 1,690 \\
            Nigeria & General Household Survey (GHS) & 2010/2011 & 4,916 & 2,674 \\
                        & & 2012/2013 & 4,716 & 2,768 \\
                        & & 2015/2016 & 4,581 & 2,783 \\
                        & & 2018/2019 & 4,976 & 920 \\
            Tanzania & Tanzania National Panel Survey (TZNPS) & 2008/2009 & 3,280 & 2,001 \\
                        & & 2010/2011 & 3,924 & 2,013 \\
                        & & 2012/2013 & 5,015 & 1,889 \\
                        & & 2014/2015 & 3,352 & 2,127 \\
                        & & 2019/2020 & 1,184 & 312 \\
                        & & 2020/2021 & 4,709 & 1,564 \\
            Uganda & Uganda National Panel Survey (UNPS) & 2009/2010 & 2,975 & 1,883 \\
                        & & 2010/2011 & 2,716 & 1,886 \\
                        & & 2011/2012 & 2,850 & 2,020 \\
                        & & 2013/2014 & 3,119 & 2,190 \\
                        & & 2015/2016 & 3,305 & 1,868 \\
                        & & 2019/2020 & 3,098 & 1,845 \\
            \midrule
            Total & 6 countries & 27 waves & 105,945 & 54,237 \\
			\\[-1.8ex]\hline 
			\hline \\[-1.8ex]
    		\multicolumn{5}{l}{\footnotesize \textit{Note}: The table summarizes the household data details for each country, per LSMS Basic Information Documents.}
    	\end{tabular}}
	\setbox0=\hbox{\contents}
    \setlength{\linewidth}{\wd0-2\tabcolsep-.25em}
    \contents}
\end{table}


\newpage 
\FloatBarrier


\begin{figure}[!htbp] 
	\begin{minipage}{\linewidth}		
		{\centering
        \caption{Relationships Between Rainfall IVs and Endogenous Variables \label{fig:sankey}}
        \includegraphics[width=\linewidth,keepaspectratio]{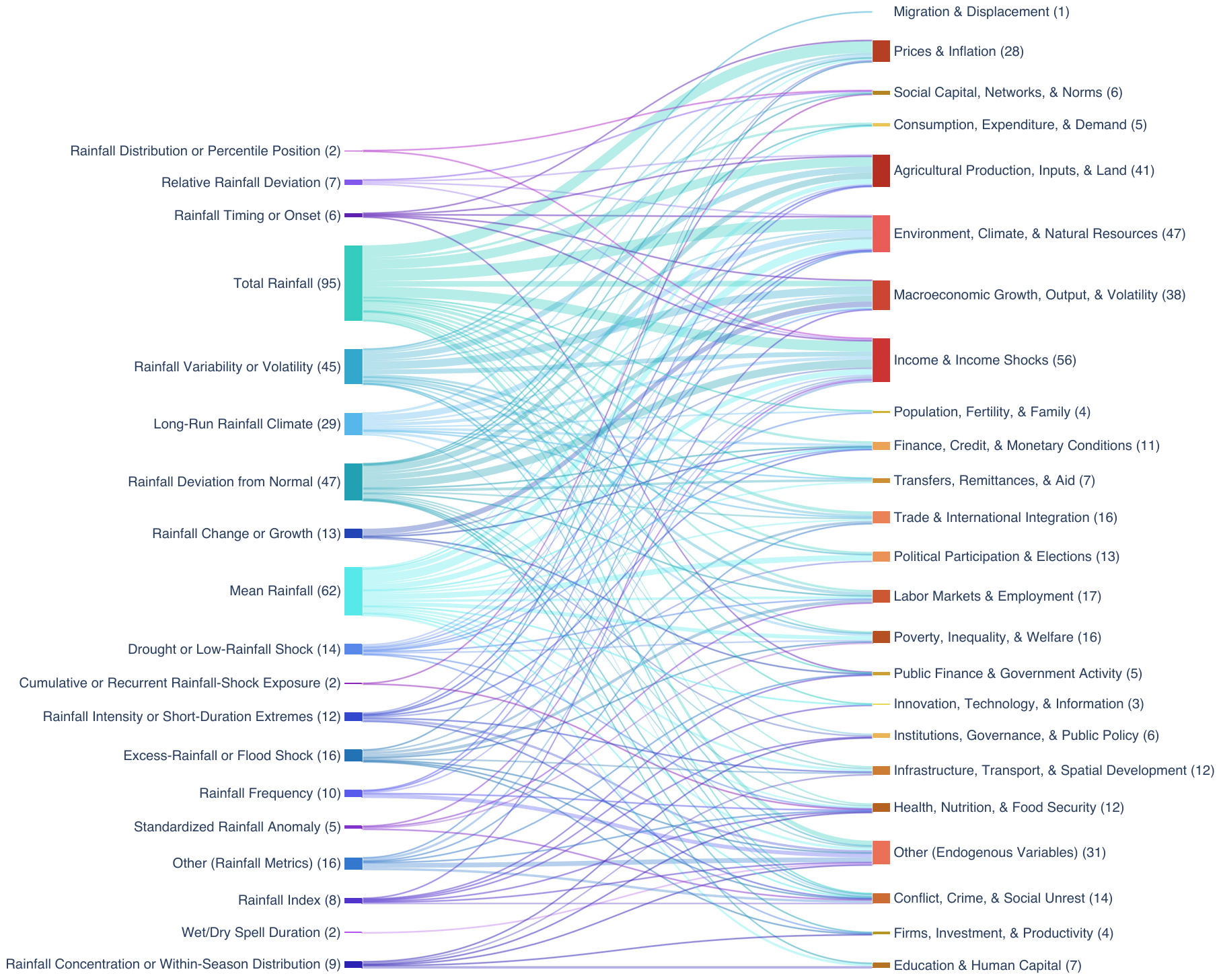}
		\par}
        \footnotesize  \textit{Note}: The Sankey maps harmonized categories of rainfall instruments (left) to endogenous variables (right), using human-labeled and SFT-generated records. Flow width is proportional to the number of extracted instrument--endogenous-variable relationships, with flows colored by rainfall-instrument category. Parenthetical counts refer to extracted linkages rather than unique papers.

	\end{minipage}
\end{figure}


\begin{landscape}
\begin{figure}[!htbp] 
	\begin{minipage}{\linewidth}	
		\caption{Mean Daily Rainfall Across Remote Sensing Products} \label{fig:all_v01}
		{\centering
			\includegraphics[width=.95\linewidth,keepaspectratio]{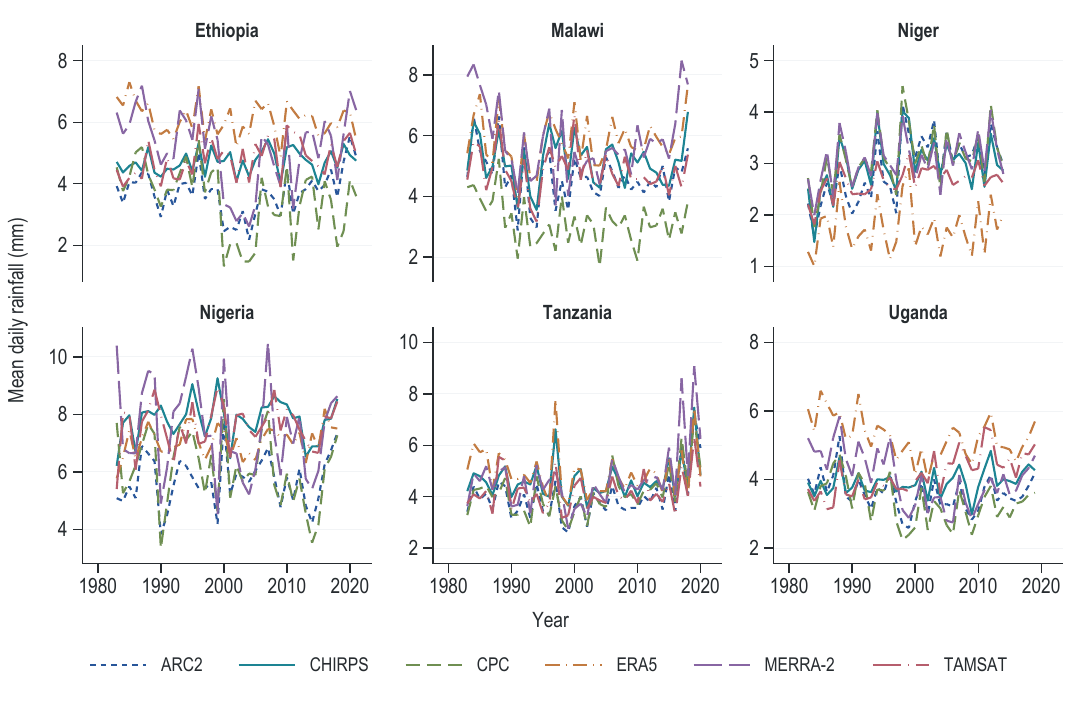}
        \par}   
        \footnotesize  \textit{Note}: The figure presents the time series of the average value of the mean daily rainfall for each year in each country, measured by different remote sensing products. The y-axis has the mean daily rainfall in mm, and the x-axis has the duration of the analysis from 1983 to 2020. 
	\end{minipage}
\end{figure}
\end{landscape}

\begin{landscape}
\begin{figure}[!htbp] 
	\begin{minipage}{\linewidth}	
		\caption{Share of Rainy Days Across Remote Sensing Products} \label{fig:all_v12}
		{\centering
			\includegraphics[width=.95\linewidth,keepaspectratio]{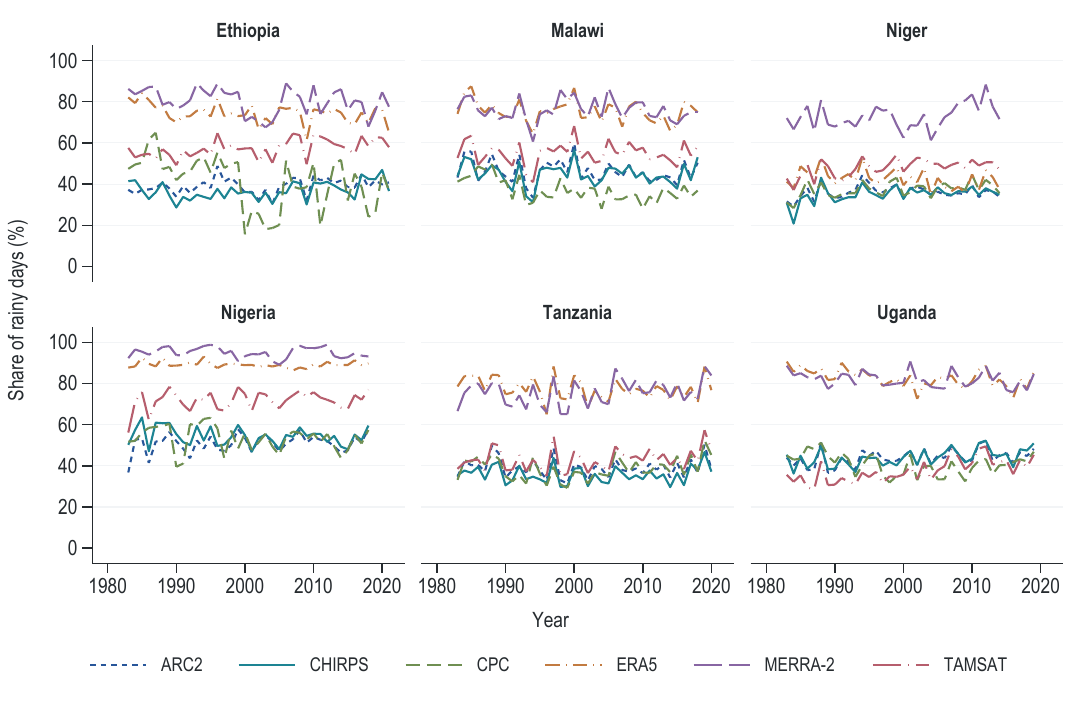}
		\par}
        \footnotesize  \textit{Note}: The figure presents the time series of the average value of the share of rainy days for each year in each country, measured by different remote sensing products. The y-axis has the share of rainy days in percentages, and the x-axis has the duration of the analysis from 1983 to 2020. 
	\end{minipage}
\end{figure}
\end{landscape}


\begin{landscape}
\begin{figure}[!htbp]
    \begin{minipage}{\linewidth}
        \caption{Instrument Strength With and Without Household Fixed Effects}
        \label{fig:strength}
        {\centering
            \includegraphics[width=\textheight,keepaspectratio]{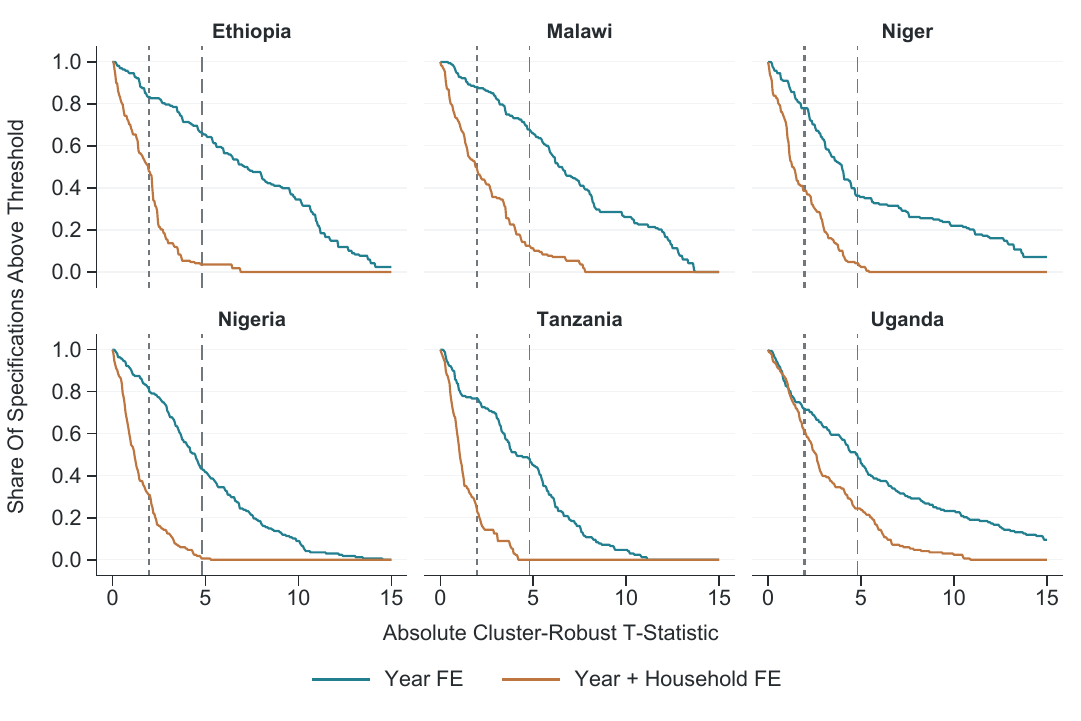}
        \par}
        \footnotesize \textit{Note}: Each panel shows the share of 168 first-stage specifications whose absolute cluster-robust $t$-statistic exceeds the threshold on the horizontal axis. Each country includes fourteen rainfall metrics, six remote sensing products, and two agricultural outcomes. The curves compare regressions with year fixed effects to regressions that additionally include household fixed effects, using identical estimation samples. Vertical reference lines mark $|t|=1.96$ and $|t|=4.81$.
    \end{minipage}
\end{figure}
\end{landscape}

\begin{landscape}
\begin{figure}[!htbp]
    \begin{minipage}{\linewidth}
        \caption{Changes in Rainfall Coefficient Magnitude and Precision}
        \label{fig:precision}
        {\centering
            \includegraphics[width=\textheight,keepaspectratio]{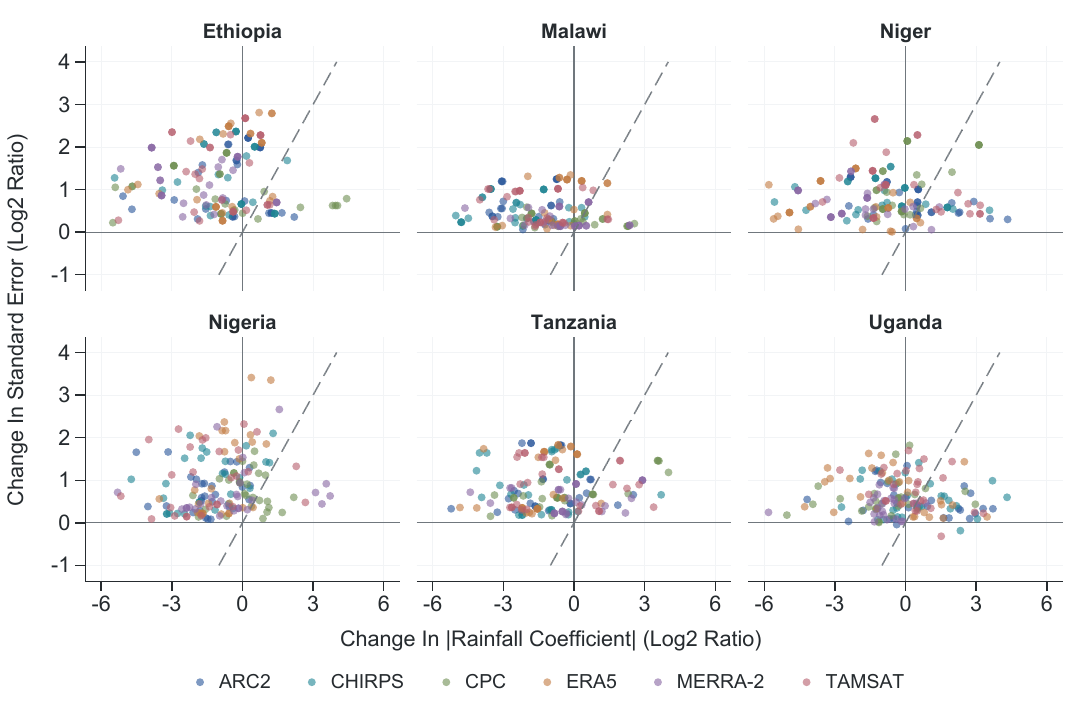}
        \par}
        \footnotesize \textit{Note}: Each point represents a matched rainfall regression, comparing a specification with year fixed effects to one that additionally includes household fixed effects. The horizontal axis reports the $\log_2$ ratio of absolute coefficient magnitudes, while the vertical axis reports the $\log_2$ ratio of standard errors. Negative horizontal values indicate coefficient attenuation, while positive vertical values indicate declining precision. The dashed diagonal identifies combinations that leave the absolute $t$-statistic unchanged. Colors distinguish remote sensing products.
    \end{minipage}
\end{figure}
\end{landscape}


\begin{landscape}
\begin{figure}[!htbp] 
	\begin{minipage}{\linewidth}	
		\caption{Variation in Rainfall First-Stage Relationships Across Specifications} \label{fig:all_pair}
		{\centering
			\includegraphics[width=.95\linewidth,keepaspectratio]{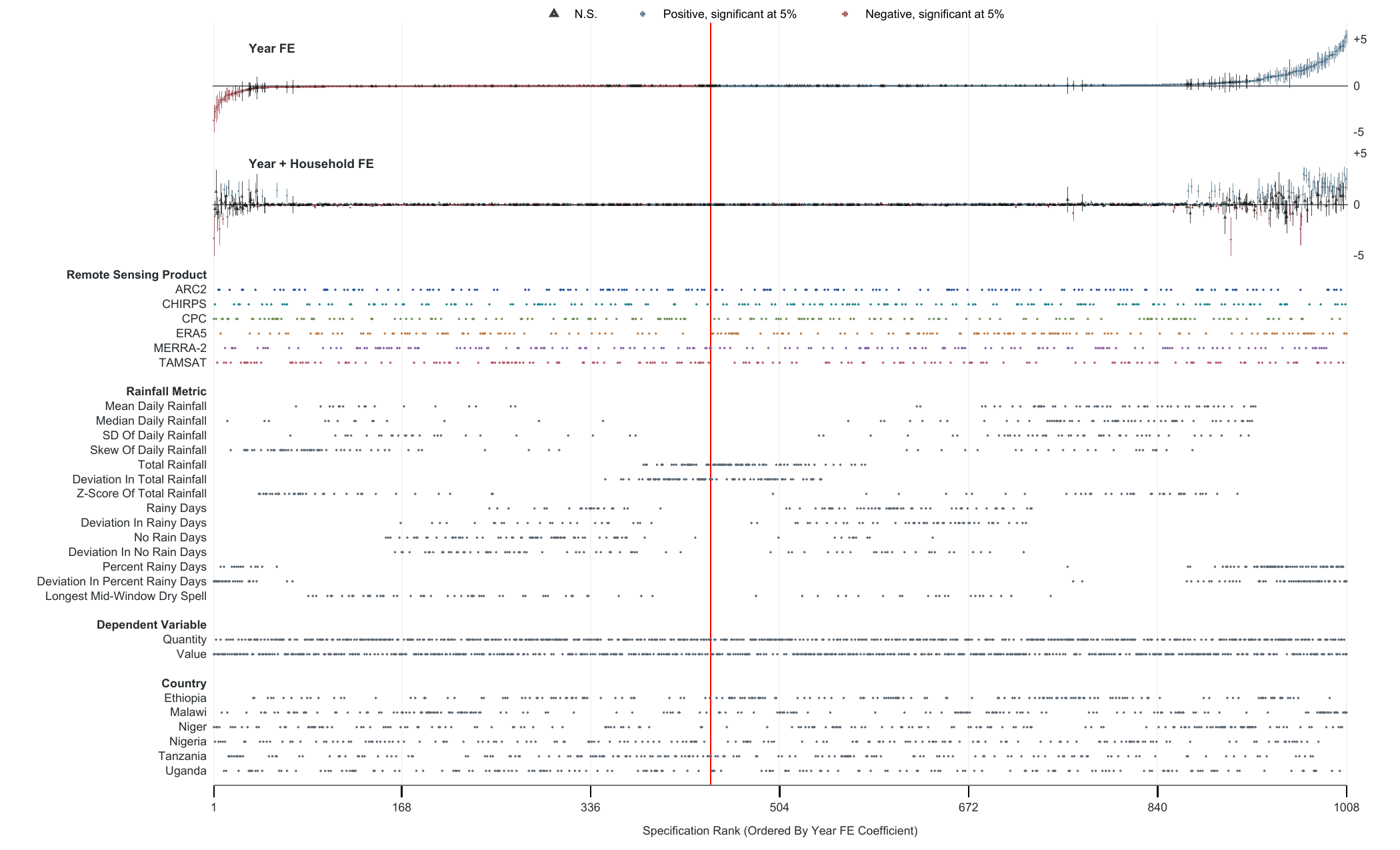}
		\par} 
        \smallskip
        \footnotesize  \textit{Note}: The figure presents $1,008$ matched pairs of first-stage regressions covering six countries, two agricultural production outcomes, fourteen rainfall metrics, and six remote sensing products. The upper panel includes year fixed effects, while the lower panel additionally includes household fixed effects. Specifications are ranked by the signed coefficient from the year fixed effects regression, with the ordering held constant across panels. Plus signs identify statistically significant coefficients $(p < 0.05)$, with colors distinguishing positive and negative relationships. Triangles identify insignificant coefficients. Vertical bars represent $95\%$ confidence intervals using household-clustered standard errors. Rows beneath the plots identify the agricultural outcome, remote sensing product, rainfall metric, and country. Because rainfall metrics have different units, coefficient magnitudes are not directly comparable across metrics.
	\end{minipage}
\end{figure}
\end{landscape}

\begin{figure}[!htbp] 
	\begin{minipage}{\linewidth}	
		\caption{First-Stage Sensitivity to Rainfall Metrics, Remote Sensing Products, and Fixed Effects} \label{fig:metric_comp}
		{\centering
			\includegraphics[width=\linewidth,keepaspectratio]{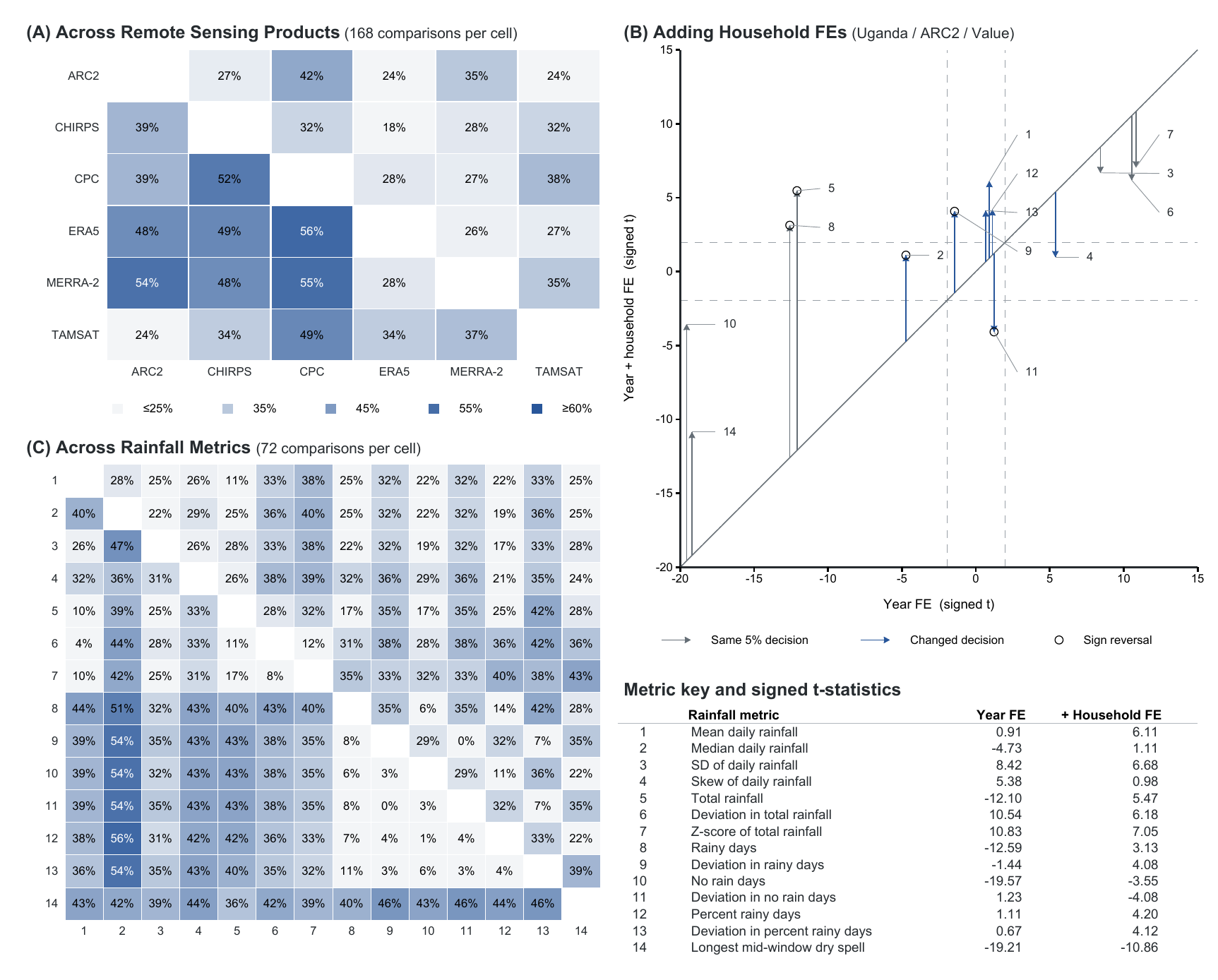}
		\par} 
        \smallskip
        \footnotesize  \textit{Note}: Panels A and C report the percentage of paired regressions with different significance conclusions $(p < 0.05)$ across remote sensing products and rainfall metrics, respectively. Upper triangles include year fixed effects; lower triangles additionally include household fixed effects. Darker shading indicates greater disagreement. Panel B illustrates changes in signed first-stage $t$-statistics for 14 rainfall metrics using ARC2 and farm production value in Uganda. Arrows indicate changes following the inclusion of household fixed effects, with blue arrows identifying changes in significance and circles indicating sign reversals.
	\end{minipage}
\end{figure}


\begin{landscape}
\begin{figure}[!htbp]
    \begin{minipage}{\linewidth}
        \caption{First-Stage Relevance and Instrument Search}
        \label{fig:front}
        {\centering
            \includegraphics[width=.97\linewidth,keepaspectratio]{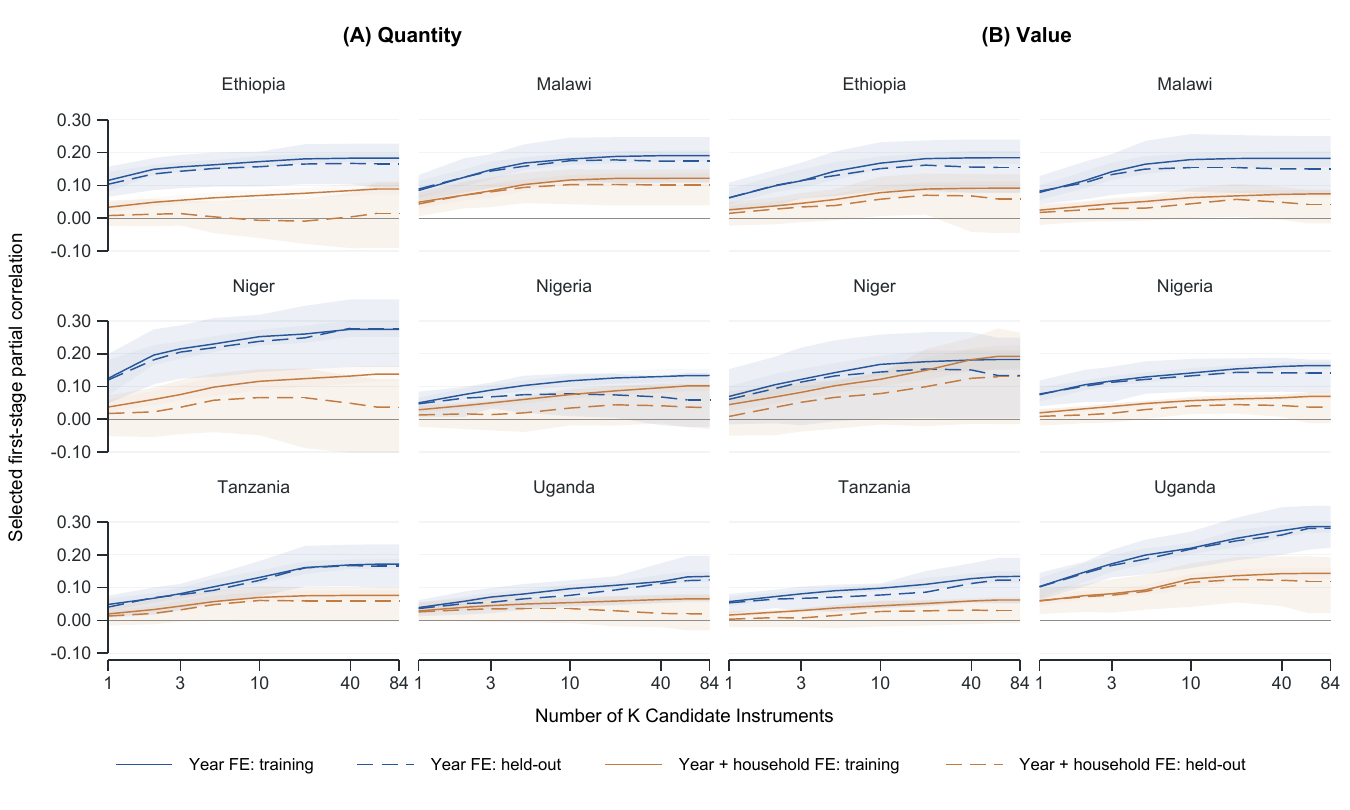}
        \par}
        \footnotesize \textit{Note:} The figure presents the first-stage partial correlation of the selected rainfall instrument as the number of candidate instruments ($K$) increases from one to 84. Panel A reports results for crop production quantity and Panel B for production value, separately by country. Blue lines represent specifications with year fixed effects, while orange lines additionally include household fixed effects. Solid lines report partial correlations in the training sample, and dashed lines report the corresponding correlations in the held-out sample. Shaded regions indicate the $10^{th}$ and $90^{th}$ percentiles across sample splits. Differences between training and held-out results illustrate the extent to which improvements from instrument selection persist out of sample.
    \end{minipage}
\end{figure}
\end{landscape}


\FloatBarrier
\clearpage
\appendix
\onehalfspacing

{\centering
	\section*{Online-Only Appendix to ``Cloudy With A Chance of Significance: Specification Search and the Illusion of Exogeneity in Remotely Sensed Weather Data''} \label{sec:app}
\par}



\section{Performance Validation Metrics} \label{app:ai_validation}

\setcounter{table}{0}
\renewcommand{\thetable}{A.\arabic{table}}
\setcounter{figure}{0}
\renewcommand{\thefigure}{A.\arabic{figure}}
\setcounter{equation}{0}
\renewcommand{\theequation}{A.\arabic{equation}}

Figure~\ref{fig:gpt_eval} reports confusion mosaics and classification metrics for four binary questions, along with semantic similarity between model-generated and human-labeled strings. Following \citet{MDJ26}, we measure semantic similarity using the cosine similarity between sentence embeddings generated by all-MiniLM-L6-v2.

The model performs particularly well on the central classification task, identifying whether a paper uses rainfall as an IV. It correctly classifies 85 of 88 papers, with 35 true positives, 50 true negatives, two false positives, and one false negative. This corresponds to 96.6\% accuracy, 97.2\% sensitivity, 96.2\% specificity, and a 95.9\% F1 score. Accuracy is also high for identifying empirical analysis and endogeneity problems (94.3\% each), while identifying whether a paper uses any IV is less accurate (90.9\%). An important exception to the otherwise strong classification results is the 64.3\% specificity for empirical analysis: five of the fourteen papers without empirical analysis are classified as empirical. Thus, high overall accuracy can conceal differences in performance between positive and negative cases.

The model is less consistent when asked to identify and describe specific variables. Mean semantic similarity to human labels is 0.97 for titles and 0.87 for DOIs, but falls to 0.73 for dependent variables, 0.75 for endogenous variables, 0.70 for instruments, and 0.67 for rainfall instruments. The scores also vary substantially across papers, particularly for economic variables and instruments. These lower scores may reflect errors in extraction, differences in wording, or differences in the level of detail provided by the model and human coders. Semantic similarity therefore measures agreement in descriptions rather than whether the identified economic concept is necessarily incorrect. The rainfall-instrument comparison is based on 34 eligible cases, and the other conditional extraction tasks likewise have smaller samples than the full evaluation set.

Taken together, the validation results indicate that the SFT model is well suited to identifying papers that use rainfall instruments, but less reliable at reproducing specific variable descriptions. The Sankey therefore provides evidence on broad patterns in the literature rather than an error-free census of individual instrument--endogenous-variable relationships. Importantly, Figure~A.1 evaluates the binary decisions and extracted strings, not the separate assignment of those strings to the categories used in the Sankey. These performance metrics do not establish the accuracy of the downstream taxonomy classification.


\begin{table}[htbp] \centering
    \caption{Categories of Endogenous Variables} \label{tab:jel_tax}
    \scalebox{.8}
    { \setlength{\linewidth}{.1cm}\newcommand{\contents}
        {\begin{tabular}{ll}
            \\[-1.8ex]\hline
            \hline \\[-1.8ex]
            \multicolumn{1}{l}{Variable} & \multicolumn{1}{l}{Definition} \\
            \midrule
            \multicolumn{1}{l}{Income \& income shocks} & \multicolumn{1}{p{11cm}}{Individual, household, or farm income levels, changes, and shocks.} \\
            \multicolumn{1}{l}{Consumption, expenditure \& demand} & \multicolumn{1}{p{11cm}}{Consumption, purchases, spending, and demand for goods or services.} \\
            \multicolumn{1}{l}{Poverty, inequality \& welfare} & \multicolumn{1}{p{11cm}}{Poverty, wealth, deprivation, inequality, and well-being.} \\
            \multicolumn{1}{l}{Agricultural production, inputs \& land} & \multicolumn{1}{p{11cm}}{Crop output and yields; farm inputs, practices, technology, and land.} \\
            \multicolumn{1}{l}{Health, nutrition \& food security} & \multicolumn{1}{p{11cm}}{Health, disease, mortality, healthcare, nutrition, and food security.} \\
            \multicolumn{1}{l}{Education \& human capital} & \multicolumn{1}{p{11cm}}{Schooling, educational attainment, skills, and cognitive development.} \\
            \multicolumn{1}{l}{Labor markets \& employment} & \multicolumn{1}{p{11cm}}{Employment, labor supply, wages, occupations, and working conditions.} \\
            \multicolumn{1}{l}{Population, fertility \& family} & \multicolumn{1}{p{11cm}}{Population size and composition, fertility, and family structure.} \\
            \multicolumn{1}{l}{Migration \& displacement} & \multicolumn{1}{p{11cm}}{Migration, geographic mobility, displacement, and migrant stocks.} \\
            \multicolumn{1}{l}{Social capital, networks, \& norms} & \multicolumn{1}{p{11cm}}{Trust, networks, peer effects, social norms, attitudes, and empowerment.} \\
            \multicolumn{1}{l}{Political participation \& elections} & \multicolumn{1}{p{11cm}}{Voting, turnout, electoral outcomes, and political representation.} \\
            \multicolumn{1}{l}{Institutions, governance \& public policy} & \multicolumn{1}{p{11cm}}{Institutional quality, regulation, property rights, governance, and policy.} \\
            \multicolumn{1}{l}{Conflict, crime \& social unrest} & \multicolumn{1}{p{11cm}}{Armed conflict, political violence, crime, riots, and protests.} \\
            \multicolumn{1}{l}{Macroeconomic growth, output \& volatility} & \multicolumn{1}{p{11cm}}{GDP, aggregate output, growth, output gaps, and macroeconomic volatility.} \\
            \multicolumn{1}{l}{Prices \& inflation} & \multicolumn{1}{p{11cm}}{Prices of goods, inputs, and commodities; price indices and inflation.} \\
            \multicolumn{1}{l}{Trade \& international integration} & \multicolumn{1}{p{11cm}}{Trade flows, openness, trade policy, and international investment.} \\
            \multicolumn{1}{l}{Finance, credit \& monetary conditions} & \multicolumn{1}{p{11cm}}{Credit, debt, savings, insurance, banking, and monetary conditions.} \\
            \multicolumn{1}{l}{Firms, investment \& productivity} & \multicolumn{1}{p{11cm}}{Nonfarm firm performance, capital, investment, productivity, and entry.} \\
            \multicolumn{1}{l}{Innovation, technology \& information} & \multicolumn{1}{p{11cm}}{Innovation, nonfarm technology adoption, digital use, media, and information.} \\
            \multicolumn{1}{l}{Environment, climate \& natural resources} & \multicolumn{1}{p{11cm}}{Pollution, conservation, climate, disasters, energy, and natural resources.} \\
            \multicolumn{1}{l}{Infrastructure, transport \& spatial development} & \multicolumn{1}{p{11cm}}{Infrastructure, transport, housing, access, and urban development.} \\
            \multicolumn{1}{l}{Public finance \& government activity} & \multicolumn{1}{p{11cm}}{Taxes, spending, public debt, procurement, subsidies, and investment.} \\
            \multicolumn{1}{l}{Transfers, remittances \& aid} & \multicolumn{1}{p{11cm}}{Private and public transfers, remittances, pensions, and foreign aid.} \\
            \multicolumn{1}{l}{Other (Endogenous Variables)} & \multicolumn{1}{p{11cm}}{Unmatched economic concepts or insufficiently described variables.} \\
            \\[-1.8ex]\hline
            \hline \\[-1.8ex]
            \multicolumn{2}{p{\linewidth}}{\footnotesize \textit{Note:} Categories classify the economic concept represented by the endogenous variable, rather than the broader topic of the paper. Each variable is assigned to one category. The residual category includes unmatched economic concepts and descriptions containing insufficient information for classification.} \\
        \end{tabular}}
    \setbox0=\hbox{\contents}
    \setlength{\linewidth}{\wd0-2\tabcolsep-.25em} \contents}
\end{table}

\begin{table}[htbp] \centering
    \caption{Categories of Rainfall Instruments} \label{tab:rain_tax}
    \scalebox{.8}
    { \setlength{\linewidth}{.1cm}\newcommand{\contents}
        {\begin{tabular}{ll}
            \\[-1.8ex]\hline
            \hline \\[-1.8ex]
            \multicolumn{1}{l}{Variable} & \multicolumn{1}{l}{Definition} \\
            \midrule
            \multicolumn{1}{l}{Total rainfall} & \multicolumn{1}{p{11cm}}{Accumulated precipitation over a specified period.} \\
            \multicolumn{1}{l}{Mean rainfall} & \multicolumn{1}{p{11cm}}{Average precipitation within a specified period.} \\
            \multicolumn{1}{l}{Rainfall change or growth} & \multicolumn{1}{p{11cm}}{Change or growth in rainfall between periods.} \\
            \multicolumn{1}{l}{Rainfall deviation from normal} & \multicolumn{1}{p{11cm}}{Signed difference from historical normal, in rainfall units.} \\
            \multicolumn{1}{l}{Relative rainfall deviation} & \multicolumn{1}{p{11cm}}{Percentage, proportional, or log difference from normal.} \\
            \multicolumn{1}{l}{Standardized rainfall anomaly} & \multicolumn{1}{p{11cm}}{Signed deviation from normal in standard-deviation units (\(z\)-score).} \\
            \multicolumn{1}{l}{Absolute rainfall anomaly} & \multicolumn{1}{p{11cm}}{Absolute or squared departure from normal, regardless of direction.} \\
            \multicolumn{1}{l}{Rainfall distribution or percentile position} & \multicolumn{1}{p{11cm}}{Position of rainfall in its historical distribution or quantile bins.} \\
            \multicolumn{1}{l}{Two-sided rainfall extremes} & \multicolumn{1}{p{11cm}}{Joint classification of unusually wet and unusually dry conditions.} \\
            \multicolumn{1}{l}{Drought or low-rainfall shock} & \multicolumn{1}{p{11cm}}{Indicators or severity of unusually low rainfall or deficits.} \\
            \multicolumn{1}{l}{Excess-rainfall or flood shock} & \multicolumn{1}{p{11cm}}{Indicators or severity of unusually high rainfall or surpluses.} \\
            \multicolumn{1}{l}{Rainfall frequency} & \multicolumn{1}{p{11cm}}{Number or share of rainy, dry, or drought days or months.} \\
            \multicolumn{1}{l}{Wet/dry spell duration} & \multicolumn{1}{p{11cm}}{Duration of consecutive wet or dry conditions.} \\
            \multicolumn{1}{l}{Rainfall timing or onset} & \multicolumn{1}{p{11cm}}{Timing of rainfall, rainy-season onset, or seasonal transitions.} \\
            \multicolumn{1}{l}{Rainfall intensity or short-duration extremes} & \multicolumn{1}{p{11cm}}{Peak or extreme precipitation over short intervals.} \\
            \multicolumn{1}{l}{Rainfall concentration or within-season distribution} & \multicolumn{1}{p{11cm}}{Uneven temporal distribution of rainfall within a season or year.} \\
            \multicolumn{1}{l}{Rainfall variability or volatility} & \multicolumn{1}{p{11cm}}{Rainfall dispersion, variance, standard deviation, or coefficient of variation.} \\
            \multicolumn{1}{l}{Rainfall index} & \multicolumn{1}{p{11cm}}{Named or composite indices, such as SPI, SPEI, PDSI, or WASP.} \\
            \multicolumn{1}{l}{Cumulative or recurrent rainfall-shock exposure} & \multicolumn{1}{p{11cm}}{Counts or shares of repeated rainfall shocks across multiple periods.} \\
            \multicolumn{1}{l}{Long-run rainfall climate} & \multicolumn{1}{p{11cm}}{Historical precipitation normals used directly as a measure.} \\
            \multicolumn{1}{l}{Rainfall trend or long-run change} & \multicolumn{1}{p{11cm}}{Secular rainfall trends or long-run shifts in climate.} \\
            \multicolumn{1}{l}{Other (Rainfall Metrics)} & \multicolumn{1}{p{11cm}}{Rainfall-based instruments with no matching or identifiable construction.} \\
            \\[-1.8ex]\hline
            \hline \\[-1.8ex]
            \multicolumn{2}{p{\linewidth}}{\footnotesize \textit{Note:} Categories distinguish the substantive construction of precipitation-based instruments rather than the data source or temporal aggregation window. Each rainfall variable is assigned to one category. The residual category includes unmatched or insufficiently described measures.} \\
        \end{tabular}}
    \setbox0=\hbox{\contents}
    \setlength{\linewidth}{\wd0-2\tabcolsep-.25em} \contents}
\end{table}

\FloatBarrier
\newpage

\begin{landscape}
\begin{figure}[!htbp] 
	\begin{minipage}{\linewidth}		
		\begin{center}
        \caption{Performance Evaluation and Semantic Stability  \label{fig:gpt_eval}}
			\includegraphics[width=\linewidth,keepaspectratio]{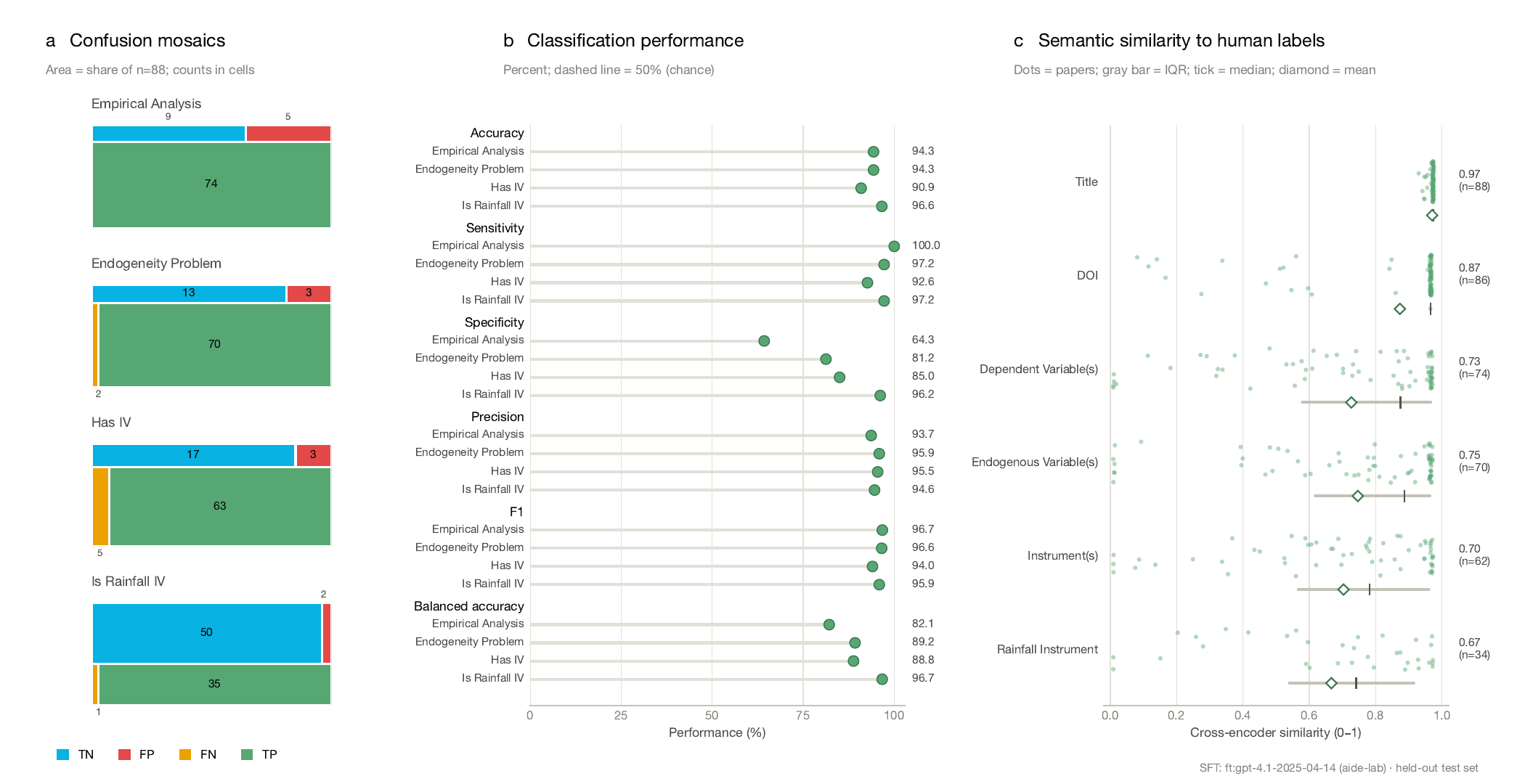}
		\end{center}
        \footnotesize  \textit{Note}: The figure evaluates the supervised fine-tuned (SFT) GPT-4.1 model against the common held-out set of n = 88 human-labeled papers. Panel (a) shows confusion mosaics for four binary classification tasks; area and cell labels represent the numbers of true negatives (TN), false positives (FP), false negatives (FN), and true positives (TP). Panel (b) reports accuracy, sensitivity, specificity, precision, F1-score, and balanced accuracy. Panel (c) reports cosine similarity between sentence embeddings of model-generated and human-labeled strings, with dots for individual papers, gray bars for interquartile ranges, ticks for medians, and diamonds for means.
	\end{minipage}
\end{figure}
\end{landscape}


\clearpage
\section{Data and Sources} \label{app:appRS_sat}

\setcounter{table}{0}
\renewcommand{\thetable}{B.\arabic{table}}
\setcounter{figure}{0}
\renewcommand{\thefigure}{B.\arabic{figure}}
\setcounter{equation}{0}
\renewcommand{\theequation}{B.\arabic{equation}}


\subsection{Weather Data Sources and Variables} \label{app:varweather}

In the main paper, we summarize the EO weather data sources by their respective data types—merged gauge and satellite products, assimilation models, and interpolated gauge data. The following section expands on these summaries, presenting detailed technical descriptions of each dataset.

The African Rainfall Climatology version 2 (ARC2) is a combined gauge and earth observation (EO) rainfall product that delivers daily precipitation estimates for the African continent. Developed by the National Oceanic and Atmospheric Administration’s Climate Prediction Center (NOAA CPC), ARC2 extends the temporal coverage and enhances the quality of its predecessor, ARC1, as well as the FEWS NET operational Rainfall Estimate (RFE) dataset. The product integrates data from the Global Telecommunications System (GTS) rain gauge network across Africa, geostationary Meteosat infrared (IR) imagery, and microwave observations from the Special Sensor Microwave Imager (SSM/I) and Advanced Microwave Sounding Unit (AMSU-B) instruments. Full documentation and data access are available through the NOAA CPC website (\url{https://www.cpc.ncep.noaa.gov/products/international/data.shtml}).

Similar to ARC2, the Climate Hazards Group InfraRed Precipitation with Station data (CHIRPS) product combines earth observation (EO) and rain gauge measurements using well-established merging techniques. Developed by the Climate Hazards Group at the University of California, Santa Barbara, CHIRPS is designed for global drought and environmental monitoring. To balance timeliness and accuracy, two product versions are produced: a preliminary dataset with a two-day latency and a final version released approximately three weeks later. Temporal resolutions range from six-hourly to three-month accumulations. Inputs include the monthly climatology CHPclim, the Tropical Rainfall Measuring Mission Multi-satellite Precipitation Analysis version 7 (TMPA 3B42 v7), and global Thermal Infrared Cold Cloud Duration (TIR CCD) data derived from NOAA archives. These EO data are merged with rain gauge observations drawn from five major public archives—such as the Global Historical Climatology Network (GHCN) and the Global Telecommunications System (GTS)—alongside additional private and national meteorological sources. While early efforts yielded relatively dense gauge coverage prior to 2010, more recent years feature fewer active stations, particularly within Sub-Saharan Africa. Country-level metadata are available to assess spatial data density for specific regions. The dataset and accompanying technical documentation can be accessed at \url{https://data.chc.ucsb.edu/products/CHIRPS-2.0/}.

The Tropical Applications of Meteorology using Satellite data and ground-based observations (TAMSAT) rainfall dataset offers the highest spatial resolution among the gridded products employed in this study. Like other merged gauge–satellite products, TAMSAT integrates Meteosat thermal infrared (TIR) imagery with archival rain gauge records (1983–2010) from meteorological agencies, additional local sources, and GTS data. Rainfall estimates are derived from cold cloud duration (CCD) inferred from TIR observations and are calibrated against gauge measurements within defined regional calibration zones. Data and detailed technical documentation are publicly accessible at \url{http://www.tamsat.org.uk/data/}.

The ERA5 dataset, developed by the European Centre for Medium-Range Weather Forecasts (ECMWF), represents one of two data assimilation products utilized in this study. It integrates an extensive range of inputs, including numerous satellite observations and surface gauge measurements. ERA5 provides a broad suite of variables—such as precipitation and 2-meter air temperature—at sub-daily temporal resolution and multiple vertical levels. While its spatial resolution is coarser than that of global and regional merged rainfall datasets, it offers finer detail compared to MERRA-2. Data access and technical documentation are available via the Copernicus Climate Data Store (\url{https://cds.climate.copernicus.eu}).

The second reanalysis product employed in this study is MERRA-2, derived from NASA’s Goddard Earth Observing System, version 5 (GEOS-5) data assimilation model. Specifically, we utilize the variables T2MMEAN from the statD daily statistics collection and PRECTOTLAND from the Land Surface Diagnostics collection. Comprehensive data access and technical documentation are provided through NASA’s Goddard Earth Sciences Data and Information Services Center (GES DISC) at \url{https://disc.gsfc.nasa.gov/}.

The Climate Prediction Center Unified Gauge-based (CPC-U) datasets, developed by NOAA’s Climate Prediction Center (CPC), provide daily global temperature and precipitation estimates based solely on gauge observations, without the incorporation of earth observation (EO) data. Precipitation is estimated using an optimal interpolation (OI) approach, while temperature is derived through Shepard’s interpolation algorithm. The CPC-U products serve as consistent global datasets for climate monitoring and validation purposes. Input data are drawn primarily from the Global Telecommunications System (GTS) network, supplemented by select national collections, though gauge coverage remains relatively sparse across Africa. Data access and documentation are available at \url{https://psl.noaa.gov/data/gridded/data.cpc.globalprecip.html}.


\subsection{Defining the Growing Season} \label{sec:appRS_gs}

The definition of the growing season in this analysis follows the Food and Agriculture Organization (FAO) \href{http://www.fao.org/agriculture/seed/cropcalendar/welcome.do}{crop calendar} for each country. Table~\ref{tab:growseason} summarizes the growing season parameters by country, indicating whether the season spans multiple calendar years and whether it is unimodal or bimodal. Earth observation data used in the analysis are aligned with each country’s defined growing season.

For countries such as Malawi and Tanzania, the growing season extends across calendar years—beginning in one year and concluding in the next. For example, in Malawi the season runs from 1 October to 30 April, meaning the 2024–2025 growing season would begin on 1 October 2024 and end on 30 April 2025.

In contrast, Nigeria and Uganda have bimodal rainfall regimes, meaning different regions within each country experience distinct growing periods. The northern and southern zones have separate seasons; Table~\ref{tab:growseason} identifies the corresponding dates for each. In countries with a single rainy season, we use rainfall during that season. For those with bimodal patterns, we focus on rainfall during the main/long season.


\subsection{Household Data} \label{app:HH}

The World Bank’s Living Standards Measurement Study – Integrated Surveys on Agriculture (LSMS-ISA) program provides financial and technical support to national statistical offices across Sub-Saharan Africa for the design and implementation of nationally representative, multi-topic longitudinal household surveys with a strong focus on agriculture. This analysis draws on multiple rounds of LSMS-ISA-supported panel data collected over the past decade in Ethiopia, Malawi, Niger, Nigeria, Uganda, and Tanzania, implemented by each country’s national statistical office with World Bank collaboration.\footnote{The LSMS-ISA program has also supported nationally representative surveys in Mali and Burkina Faso. Mali is excluded because it is a cross-section while Burkina Faso is excluded due to the lack of georeferenced household identifiers.} Table~\ref{tab:lsmscountry} summarizes the countries, survey years, and number of observations included in the analysis. Further details on sampling frameworks and data collection methods are provided in the Appendix.

For Ethiopia, we utilize data from the 2011/12, 2013/14, 2015/16, 2018/19, and 2021/22 rounds of the Ethiopia Socioeconomic Survey (ESS), implemented by the Central Statistical Agency of Ethiopia \citetext{CSA, \citeyear{ETH1}, \citeyear{ETH2}, \citeyear{ETH3}, \citeyear{ETH4}, \citeyear{ETH5}}. The first wave was regionally representative for the country’s most populous regions, while Waves 2 and 3 expanded coverage to include approximately 1,500 urban households. The 2018/19 round constituted a complete redesign of the panel, achieving national representativeness and regional representativeness across all eleven administrative regions. The 2021/22 wave re-interviewed households from 2018/19, establishing a new panel separate from the earlier three-wave series (2011–2016). Due to the COVID-19 pandemic and ongoing civil conflict, the 2021/22 survey excluded the Tigray region, rendering the dataset representative of ten regions but not nationally representative. Following data cleaning to exclude urban and non-agricultural rural households, the analytical sample comprises 10,674 observations from 5,333 unique households across five survey rounds.

In Malawi, the LSMS-ISA program supports two complementary survey instruments: the Integrated Household Survey (IHS), a nationally representative cross-sectional survey, and the Integrated Household Panel Survey (IHPS), which follows households longitudinally over time \citetext{NSO, \citeyear{MWI1}, \citeyear{MWI2}, \citeyear{MWI4}, \citeyear{MWI3}, \citeyear{MWI5}}. Together, these instruments produce three datasets: (i) three cross-sections (2010/11, 2016/17, 2019/20), (ii) a short-term panel linking the 2010 and 2013 waves, and (iii) a long-term panel spanning four waves (2010, 2013, 2016, and 2019). This analysis draws on both the short- and long-term IHPS panels, which are representative at the national, urban/rural, and regional levels. The long-term panel incorporates households that moved or split off, resulting in sample growth across waves. After cleaning to exclude non-agricultural and tracked households, the analytic sample consists of 8,897 observations from 3,833 distinct households across four survey rounds.

For Niger, we utilize data from two waves of the LSMS-ISA-supported Niger Living Standards Measurement Study – Integrated Survey on Agriculture, conducted in 2011 and 2014 \citetext{NIS, \citeyear{NGR1}, \citeyear{NGR2}}. Unlike other LSMS-ISA countries included in this analysis, no additional rounds of data collection have been carried out in Niger since 2014. The survey design is representative at both the national and urban/rural levels. After restricting the sample to agricultural households and performing standard data cleaning, the resulting analytical dataset contains 3,913 observations from 2,320 distinct households across the two survey rounds.

For Nigeria, we use data from the 2010/11, 2012/13, 2015/16, and 2018/19 rounds of the General Household Survey – Panel, which is nationally representative and stratified by urban and rural areas \citetext{NBS, \citeyear{NGA1}, \citeyear{NGA2}, \citeyear{NGA3}, \citeyear{NGA4}}. As in Ethiopia, the 2018/19 round introduced a panel refresh, establishing a new cohort of households. However, unlike Ethiopia, Nigeria’s refresh was partial, with the survey continuing to track 1,425 of the original households alongside newly sampled ones. Because subsequent rounds for the refreshed households are not yet available, these households are excluded from our analysis. After data cleaning and the exclusion of non-agricultural households, the final analytical sample includes 9,145 observations from 3,412 distinct households across four survey waves.

For Tanzania, we draw on data from the 2008/09, 2010/11, 2012/13, 2014/15, 2019/20, and 2020/21 rounds of the Tanzania National Panel Survey (TZNPS) \citetext{TNBS, \citeyear{TZA1}, \citeyear{TZA2}, \citeyear{TZA3}, \citeyear{TZA4}, \citeyear{TZA5}, \citeyear{TZA6}}. The survey is nationally representative and provides disaggregated estimates for mainland rural areas, Dar es Salaam, other mainland urban areas, and Zanzibar. Similar to Nigeria, the 2014/15 round involved a partial panel refresh, combining a subsample of the original households (the extended panel) with newly added households (the refresh panel). The extended panel was subsequently re-interviewed in 2019/20 as part of the Sex-Disaggregated Data survey, which introduced enhanced individual-level modules. The refresh panel was followed up in 2020/21, and that same round also incorporated a booster sample that will be tracked in future waves. Because only a single observation is currently available for the booster households, they are excluded from this analysis. Restricting the sample to rural, crop-producing households, the final analytic dataset includes 9,916 observations from 4,804 distinct households across six survey rounds.

For Uganda, we utilize data from the 2009/10, 2010/11, 2011/12, 2013/14, 2015/16, and 2019/20 rounds of the Uganda National Panel Survey (UNPS) \citetext{UBOS, \citeyear{UGA1}, \citeyear{UGA2}, \citeyear{UGA3}, \citeyear{UGA4}, \citeyear{UGA5}, \citeyear{UGA7}}. The initial panel of households was tracked across the first three waves, after which, beginning in 2013/14, a partial refresh process was introduced, with a subset of households being rotated out and replaced by new ones. This continuous rotation design results in varying panel durations across households, and by 2019/20, all original households had been replaced. Both the original and refreshed samples were constructed to be representative at the national, urban/rural, and regional levels. Restricting the data to rural, crop-producing households, the final analytic sample includes 11,692 observations from 4,003 distinct households across six survey waves.

For this study, we merge data from all six countries and survey waves to construct a unified cross-country panel comprising 54,237 household-level observations. Agricultural production is measured using two key outcomes: (i) yield (kg/ha) of the household’s primary cereal crop and (ii) the value of total seasonal crop production (2015 USD/ha). All data cleaning and harmonization code for the 27 underlying datasets is publicly available on \href{https://github.com/AIDELabAZ}{GitHub}.


\begin{table}[htbp]	\centering
	\caption{Growing Seasons} \label{tab:growseason}
	\scalebox{0.9}
	{ \setlength{\linewidth}{.1cm}\newcommand{\contents}
		{\begin{tabular}{llll}
			\\[-1.8ex]\hline 
			\hline \\[-1.8ex]
			& \multicolumn{1}{c}{Main Growing Season} & \multicolumn{1}{c}{Span Calendar Years} & \multicolumn{1}{c}{Season Modality}  \\
			\multicolumn{1}{l}{\href{http://www.fao.org/giews/countrybrief/country.jsp?code=ETH}{Ethiopia}} & \multicolumn{1}{l}{1 March - 30 November} & \multicolumn{1}{c}{no} & \multicolumn{1}{c}{bimodal}  \\
			\multicolumn{1}{l}{\href{http://www.fao.org/giews/countrybrief/country.jsp?code=MWI}{Malawi}} & \multicolumn{1}{l}{1 October - 30 April} & \multicolumn{1}{c}{yes} & \multicolumn{1}{c}{unimodal}  \\
			\multicolumn{1}{l}{\href{http://www.fao.org/giews/countrybrief/country.jsp?code=NER}{Niger}} & \multicolumn{1}{l}{1 June - 30 November} & \multicolumn{1}{c}{no} & \multicolumn{1}{c}{unimodal}  \\
			\multicolumn{1}{l}{\href{http://www.fao.org/giews/countrybrief/country.jsp?code=NGA}{Nigeria}} & \multicolumn{1}{l}{\emph{North}: 1 May - 30 September} & \multicolumn{1}{c}{no} & \multicolumn{1}{c}{bimodal}  \\
			 & \multicolumn{1}{l}{\emph{South}: 1 March - 31 August} & \multicolumn{1}{c}{no} & \multicolumn{1}{c}{bimodal} \\
			\multicolumn{1}{l}{\href{http://www.fao.org/giews/countrybrief/country.jsp?code=TZA}{Tanzania}} & \multicolumn{1}{l}{1 November - 30 April} & \multicolumn{1}{c}{yes} & \multicolumn{1}{c}{unimodal}  \\
			\multicolumn{1}{l}{\href{http://www.fao.org/giews/countrybrief/country.jsp?code=UGA}{Uganda}} & \multicolumn{1}{l}{\emph{North}: 1 April - 30 September}  & \multicolumn{1}{c}{no} & \multicolumn{1}{c}{unimodal} \\
	    	& \multicolumn{1}{l}{\emph{South}: 1 February - 31 July} & \multicolumn{1}{c}{no} & \multicolumn{1}{c}{bimodal}  \\
			\\[-1.8ex]\hline 
			\hline \\[-1.8ex]
			\multicolumn{4}{p{\linewidth}}{\footnotesize  \textit{Note}: \footnotesize The table presents the growing season ranges, as defined by the FAO \href{http://www.fao.org/agriculture/seed/cropcalendar/welcome.do}{crop calendar} for each country, respectively.} \\
		\end{tabular}}
	\setbox0=\hbox{\contents}
    \setlength{\linewidth}{\wd0-2\tabcolsep-.25em}
    \contents}
\end{table}


\begin{landscape}
\begin{figure}[!htbp] 
	\begin{minipage}{\linewidth}	
		\caption{Median Daily Rainfall} \label{fig:all_v02}
		{\centering
			\includegraphics[width=.9\linewidth,keepaspectratio]{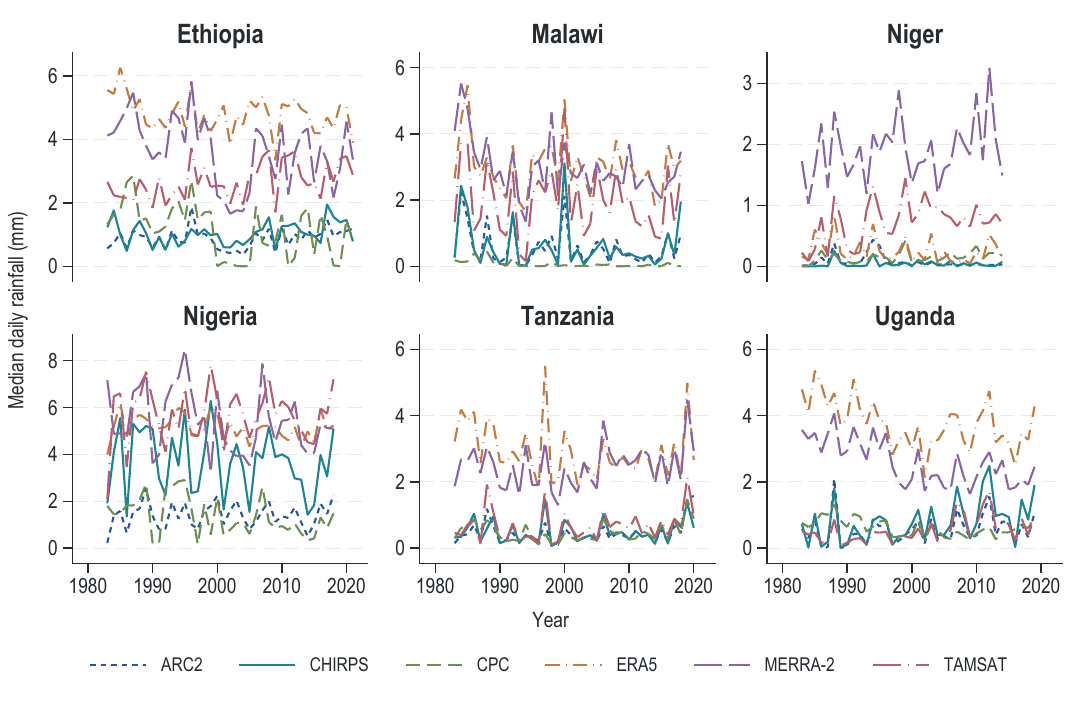}
		\par}
        \footnotesize  \textit{Note}: The figure presents the time series of the average value of the median daily rainfall for each year in each country, measured by different remote sensing products. The y-axis has the median daily rainfall in mm, and the x-axis has the duration of the analysis from 1983 to current. 
	\end{minipage}
\end{figure}
\end{landscape}

\begin{landscape}
\begin{figure}[!htbp] 
	\begin{minipage}{\linewidth}	
		\caption{Variance of Daily Rainfall} \label{fig:all_v03}
		{\centering
			\includegraphics[width=.9\linewidth,keepaspectratio]{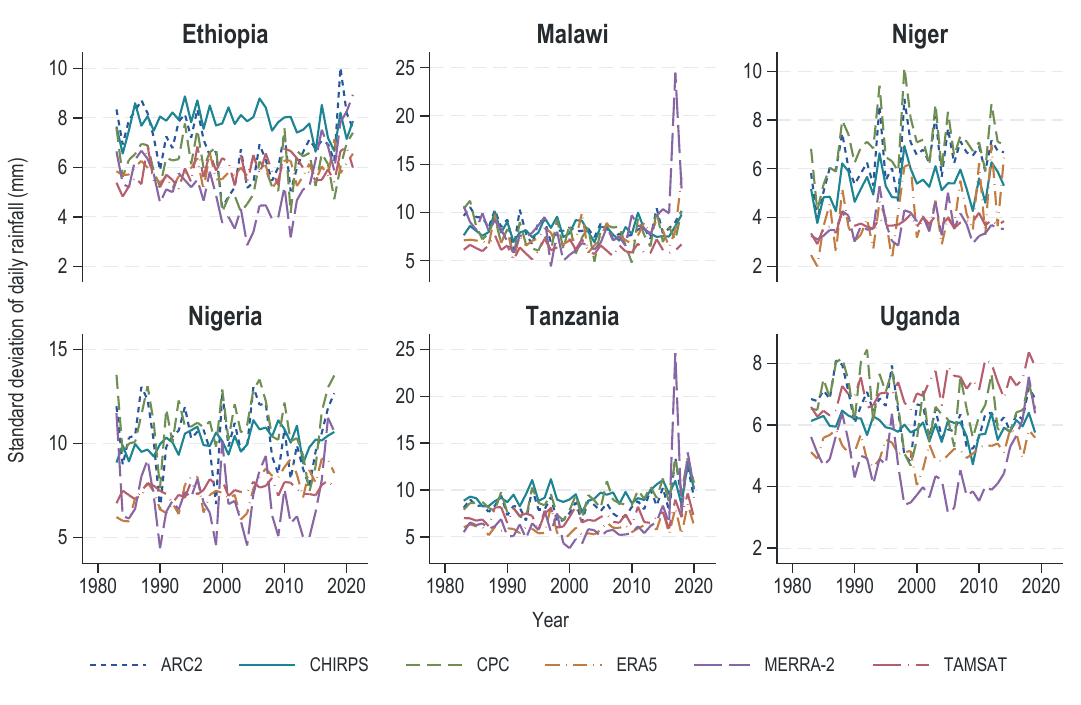}
		\par}
        \footnotesize  \textit{Note}: The figure presents the time series of the average value of the variance of daily rainfall for each year in each country, measured by different remote sensing products. The y-axis has the variance of daily rainfall in squared mm, and the x-axis has the duration of the analysis from 1983 to current. 
	\end{minipage}
\end{figure}
\end{landscape}

\begin{landscape}
\begin{figure}[!htbp] 
	\begin{minipage}{\linewidth}	
		\caption{Skew of Daily Rainfall} \label{fig:all_v04}
		{\centering
			\includegraphics[width=.9\linewidth,keepaspectratio]{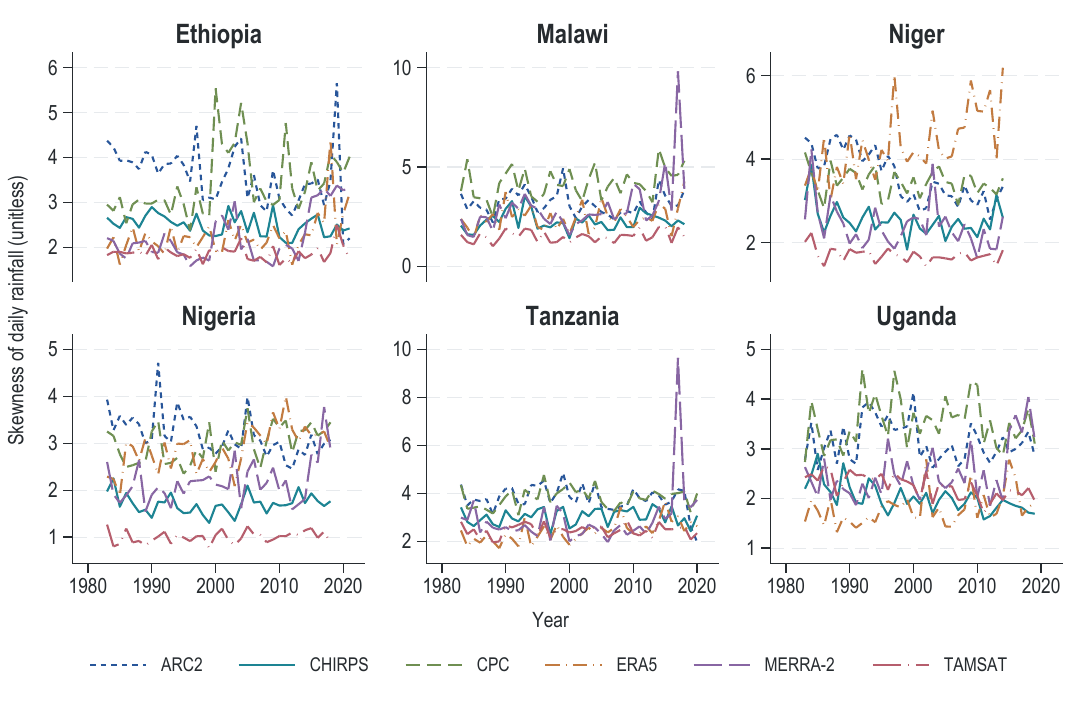}
		\par}
        \footnotesize  \textit{Note}: The figure presents the time series of the average value of the skew of the daily rainfall for each year in each country, measured by different remote sensing products. The y-axis has the skew of daily rainfall in mm, and the x-axis has the duration of the analysis from 1983 to current. 
	\end{minipage}
\end{figure}
\end{landscape}

\begin{landscape}
\begin{figure}[!htbp] 
	\begin{minipage}{\linewidth}	
		\caption{Total Daily Rainfall} \label{fig:all_v05}
		{\centering
			\includegraphics[width=.9\linewidth,keepaspectratio]{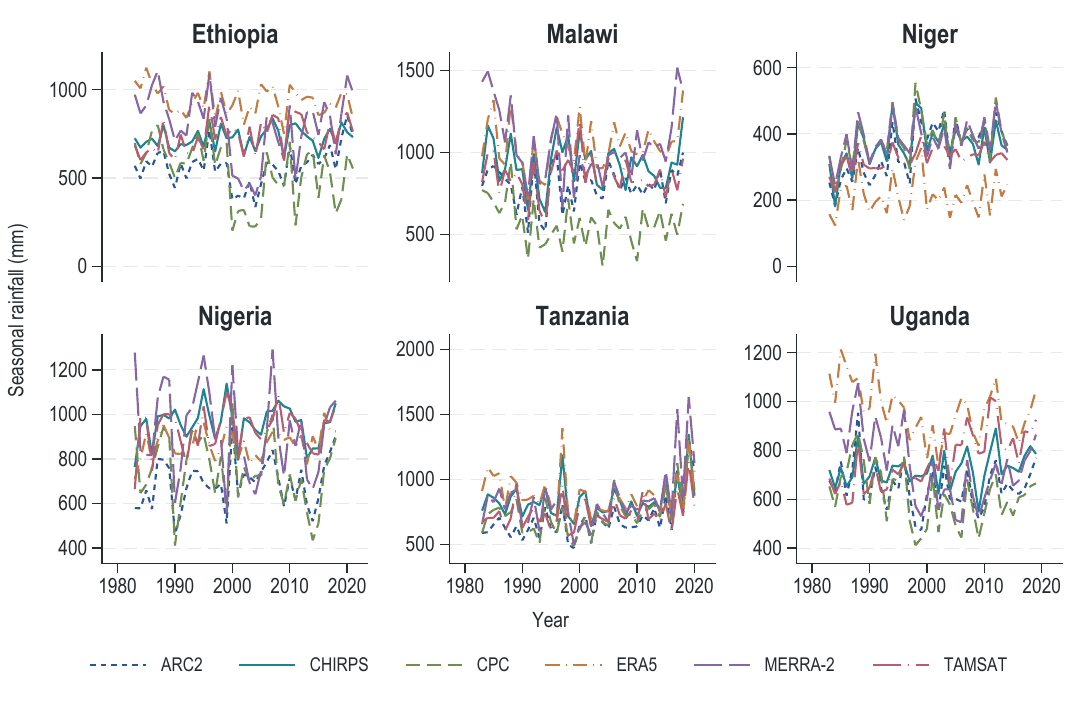}
		\par}
        \footnotesize  \textit{Note}: The figure presents the time series of the average value of the total rainfall for each year in each country, measured by different remote sensing products. The y-axis has the total daily rainfall in mm, and the x-axis has the duration of the analysis from 1983 to current. 
	\end{minipage}
\end{figure}
\end{landscape}

\begin{landscape}
\begin{figure}[!htbp] 
	\begin{minipage}{\linewidth}	
		\caption{Deviations in Total Daily Rainfall} \label{fig:all_v06}
		{\centering
			\includegraphics[width=.9\linewidth,keepaspectratio]{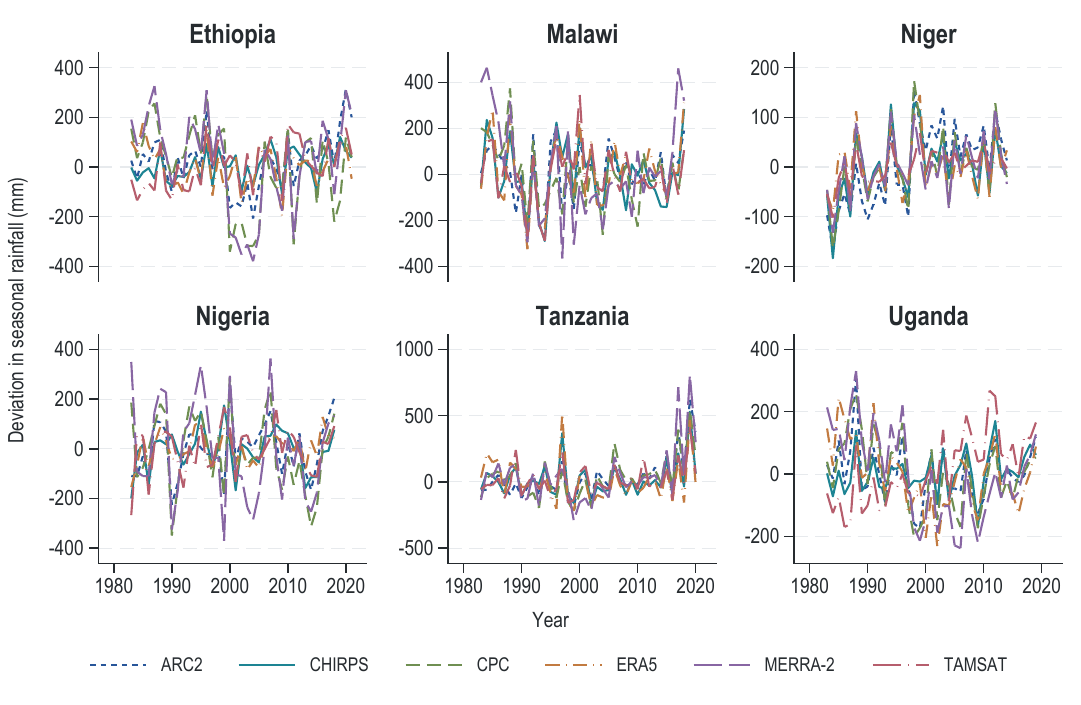}
		\par}
        \footnotesize  \textit{Note}: The figure presents the time series of the average value of the deviations in total rainfall for each year in each country, measured by different remote sensing products. The y-axis has the deviations in total daily rainfall in mm, and the x-axis has the duration of the analysis from 1983 to current. 
	\end{minipage}
\end{figure}
\end{landscape}

\begin{landscape}
\begin{figure}[!htbp] 
	\begin{minipage}{\linewidth}	
		\caption{Scaled Deviations in Total Daily Rainfall} \label{fig:all_v07}
		{\centering
			\includegraphics[width=.9\linewidth,keepaspectratio]{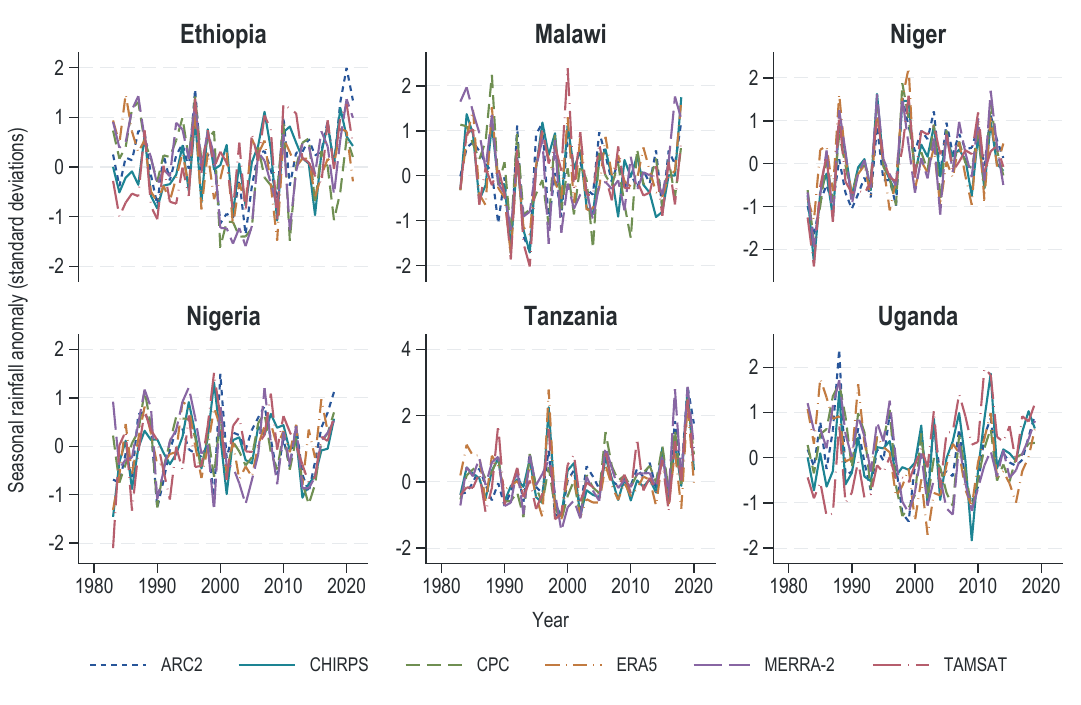}
		\par}
        \footnotesize  \textit{Note}: The figure presents the time series of the average value of the z-score of the total rainfall for each year in each country, measured by different remote sensing products. The y-axis has the z-score of the total daily rainfall in mm, and the x-axis has the duration of the analysis from 1983 to current. 
	\end{minipage}
\end{figure}
\end{landscape}

\begin{landscape}
\begin{figure}[!htbp] 
	\begin{minipage}{\linewidth}	
		\caption{Rainfall Days} \label{fig:all_v08}
		{\centering
			\includegraphics[width=.9\linewidth,keepaspectratio]{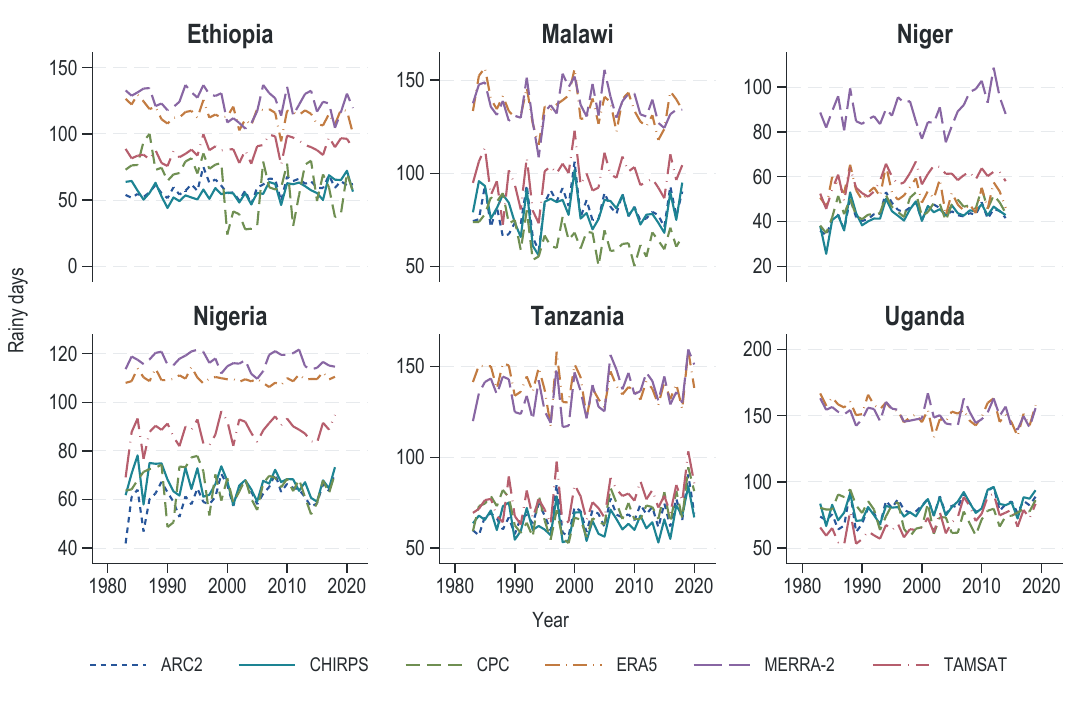}
		\par}
        \footnotesize  \textit{Note}: The figure presents the time series of the average value of rainfall days for each year in each country, measured by different remote sensing products. The y-axis has the number of days it rained at least 1 mm in a growing season, and the x-axis has the duration of the analysis from 1983 to current. 
	\end{minipage}
\end{figure}
\end{landscape}

\begin{landscape}
\begin{figure}[!htbp] 
	\begin{minipage}{\linewidth}	
		\caption{Deviations in Rainfall Days} \label{fig:all_v09}
		{\centering
			\includegraphics[width=.9\linewidth,keepaspectratio]{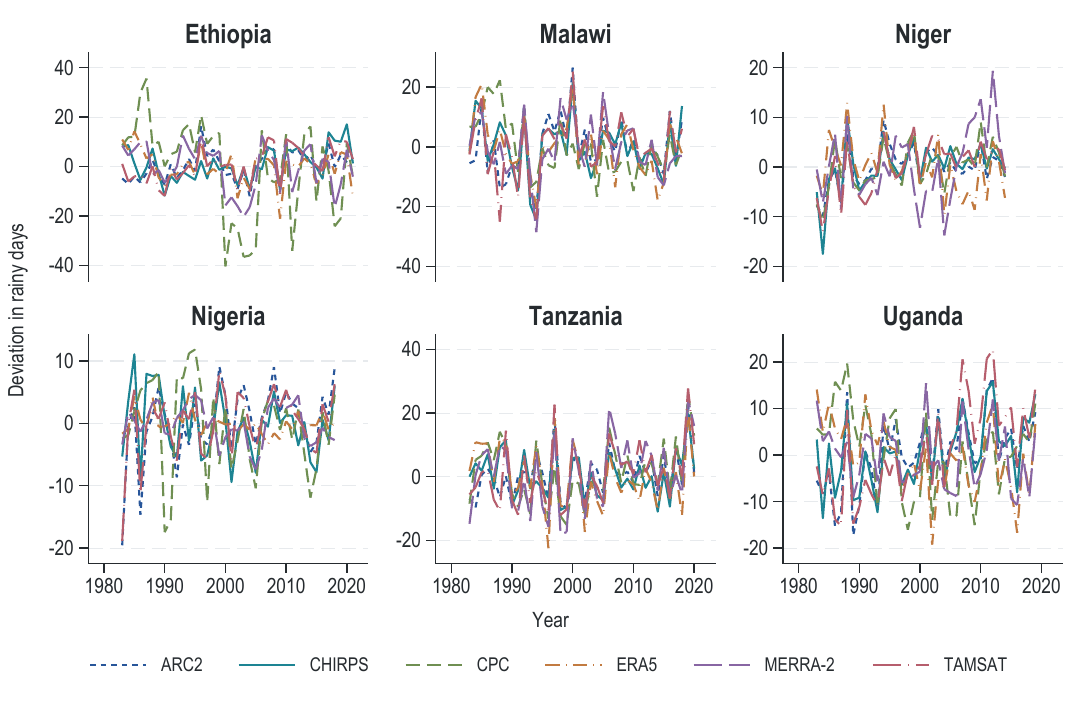}
		\par}
        \footnotesize  \textit{Note}: The figure presents the time series of the average value of the deviations in rainfall days for each year in each country, measured by different remote sensing products. The y-axis has the deviation in rainfall days from a long-run average in a growing season, and the x-axis has the duration of the analysis from 1983 to current. 
	\end{minipage}
\end{figure}
\end{landscape}

\begin{landscape}
\begin{figure}[!htbp] 
	\begin{minipage}{\linewidth}	
		\caption{No Rainfall Days} \label{fig:all_v10}
		{\centering
			\includegraphics[width=.9\linewidth,keepaspectratio]{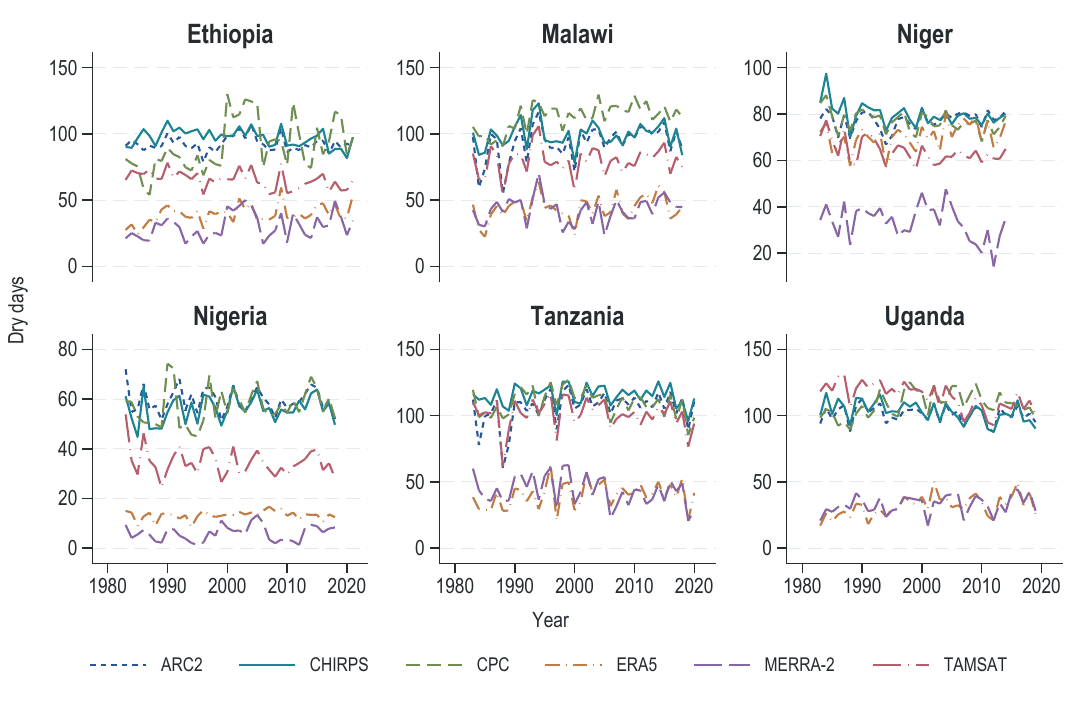}
		\par}
        \footnotesize  \textit{Note}: The figure presents the time series of the average value of no rain days for each year in each country, measured by different remote sensing products. The y-axis has the number of days it received less than 1 mm in a growing season, and the x-axis has the duration of the analysis from 1983 to current. 
	\end{minipage}
\end{figure}
\end{landscape}

\begin{landscape}
\begin{figure}[!htbp] 
	\begin{minipage}{\linewidth}	
		\caption{Deviations in No Rainfall Days} \label{fig:all_v11}
		{\centering
			\includegraphics[width=.9\linewidth,keepaspectratio]{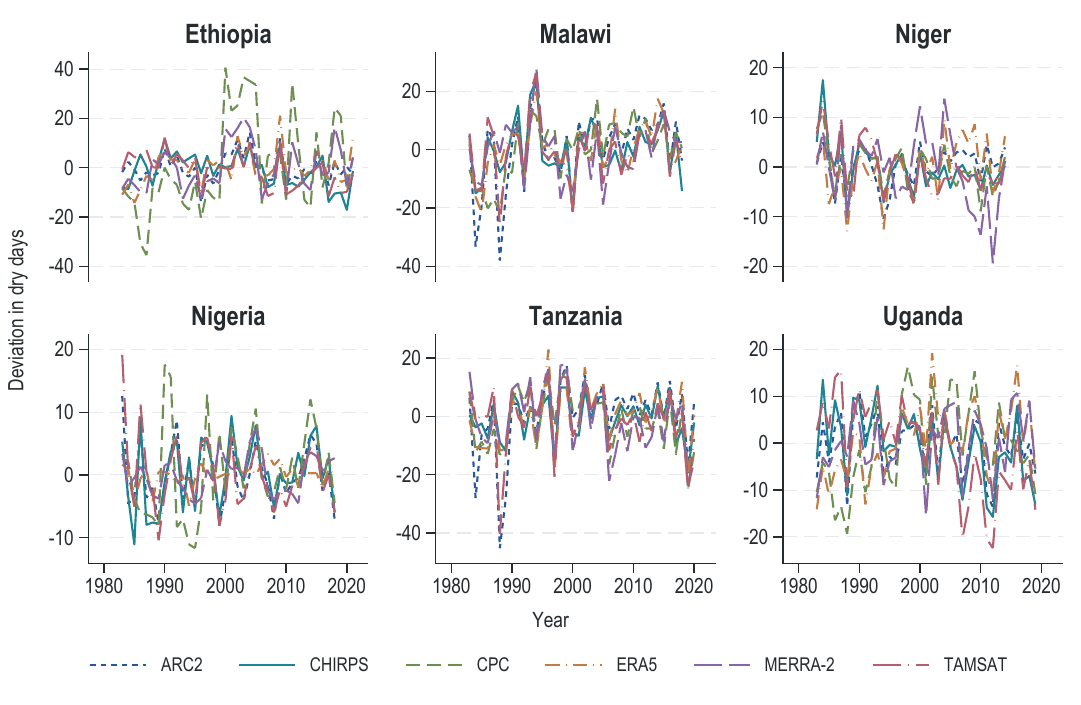}
		\par}
        \footnotesize  \textit{Note}: The figure presents the time series of the average value of the deviations in no rainfall days for each year in each country, measured by different remote sensing products. The y-axis has the deviations in no rain days from the long-run average in a growing season, and the x-axis has the duration of the analysis from 1983 to current. 
	\end{minipage}
\end{figure}
\end{landscape}

\begin{landscape}
\begin{figure}[!htbp] 
	\begin{minipage}{\linewidth}	
		\caption{Deviations in Share of Rainy Days} \label{fig:all_v13}
		{\centering
			\includegraphics[width=.9\linewidth,keepaspectratio]{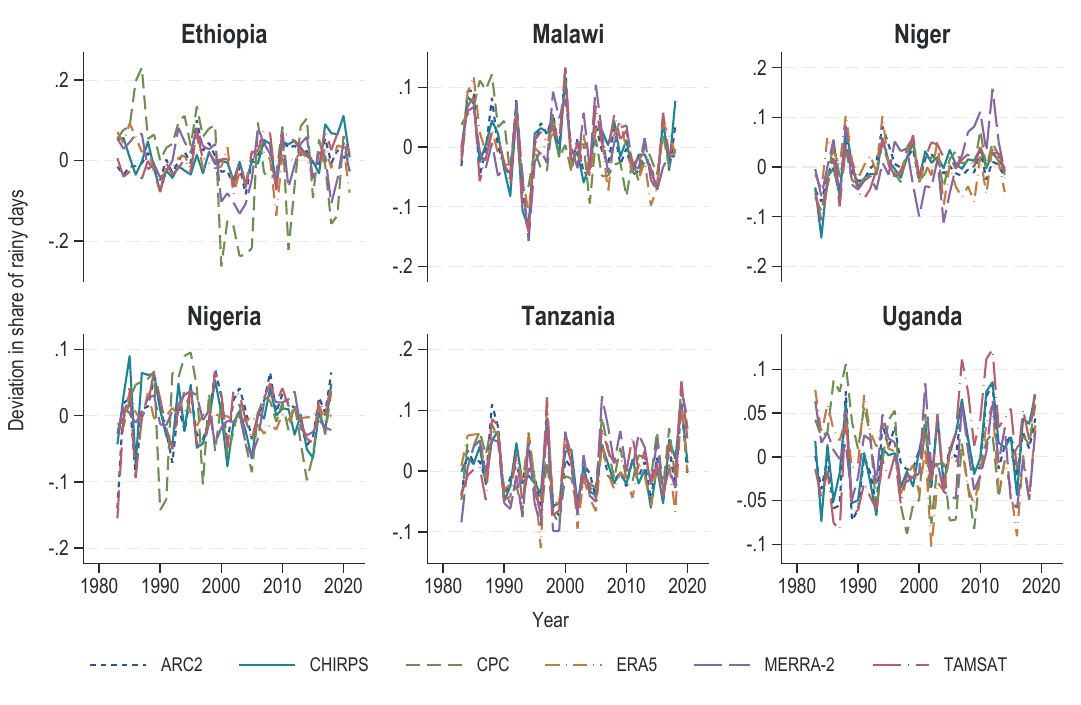}
		\par}
  \footnotesize  \textit{Note}: The figure presents the time series of the average value of the deviations in the share of rainy days for each year in each country, measured by different remote sensing products. The y-axis has the deviations in the share of rainy days, and the x-axis has the duration of the analysis from 1983 to current. 
	\end{minipage}
\end{figure}
\end{landscape}

\begin{landscape}
\begin{figure}[!htbp] 
	\begin{minipage}{\linewidth}	
		\caption{Intra-season Dry Spell} \label{fig:all_v14}
		{\centering
			\includegraphics[width=.9\linewidth,keepaspectratio]{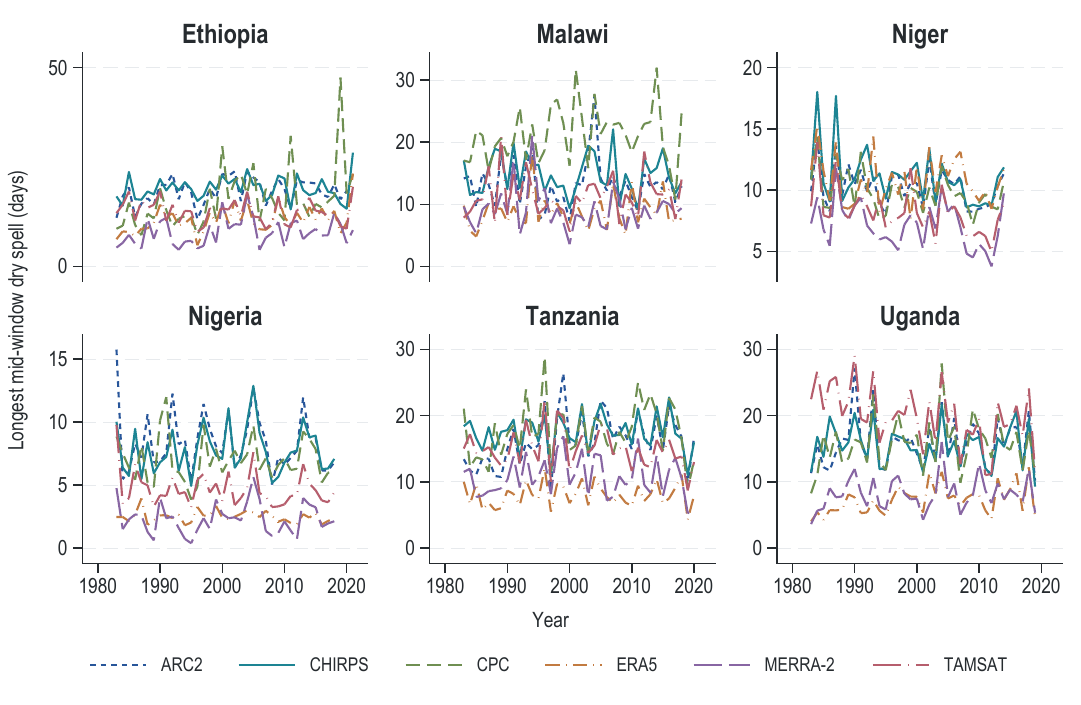}
		\par}
  \footnotesize  \textit{Note}: The figure presents the time series of the average value of the intra-season dry spell for each year in each country, measured by different remote sensing products. The y-axis has the longest dry spell, and the x-axis has the duration of the analysis from 1983 to current. 
	\end{minipage}
\end{figure}
\end{landscape}


\clearpage
\section{Additional Evidence}\label{sec:appextraction}

\setcounter{table}{0}
\renewcommand{\thetable}{C.\arabic{table}}
\setcounter{figure}{0}
\renewcommand{\thefigure}{C.\arabic{figure}}
\setcounter{equation}{0}
\renewcommand{\theequation}{C.\arabic{equation}}

\subsection{Additional Evidence on Instrument Relevance} \label{app:change}

\begin{landscape}
\begin{figure}[!htbp]
    \begin{minipage}{\linewidth}
        \caption{Changes in Rainfall Coefficients by Country and Remote Sensing Product}
        \label{fig:boot_heat}
        {\centering
            \includegraphics[width=.97\linewidth,keepaspectratio]{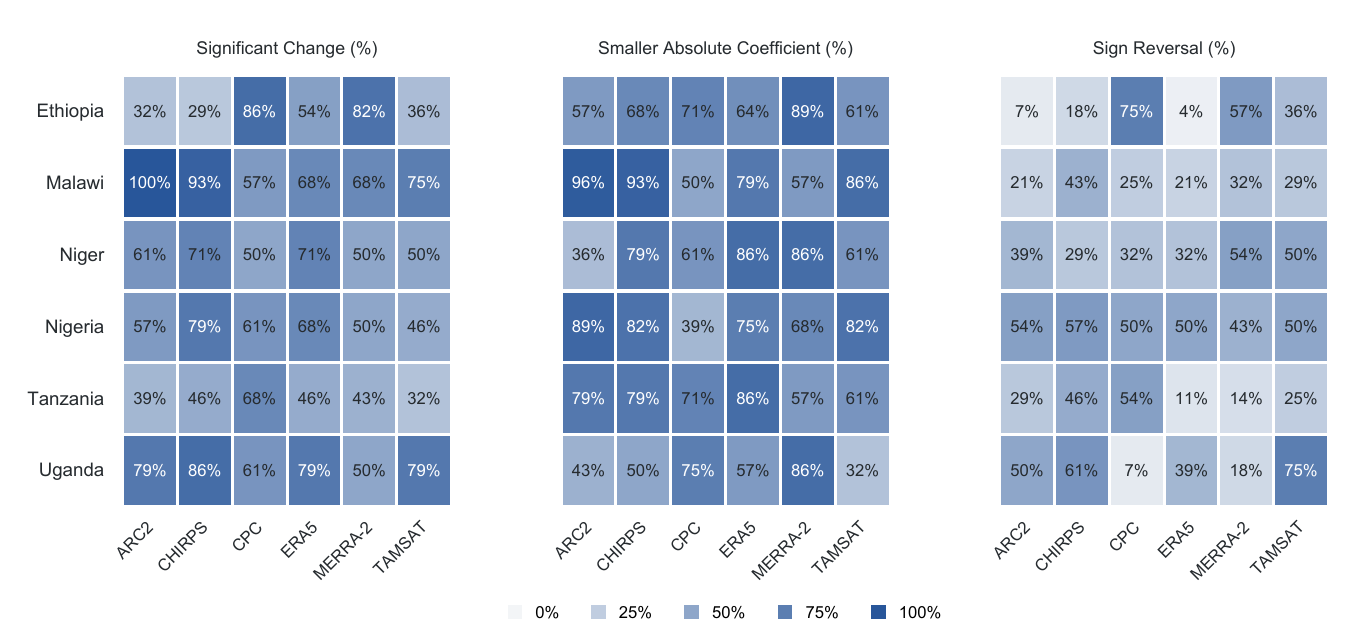}
        \par}
        \footnotesize \textit{Note}: Each cell summarizes 28 matched first-stage specifications, comprising fourteen rainfall metrics and two agricultural outcomes, for a country-product pair. All regressions include year fixed effects; the comparison additionally includes household fixed effects, using identical estimation samples. The left panel reports the share of specifications for which the 95\% bootstrap confidence interval for the coefficient difference excludes zero, based on 1,000 household-cluster bootstrap replications. The middle panel reports the share with a smaller absolute coefficient, and the right panel reports the share with a sign reversal. The color scale is common across panels.
    \end{minipage}
\end{figure}
\end{landscape}

\begin{landscape}
\begin{figure}[!htbp]
    \begin{minipage}{\linewidth}
        \caption{Spatial Dependence and First-Stage Inference}
        \label{fig:space}
        {\centering
            \includegraphics[width=.9\linewidth,keepaspectratio]{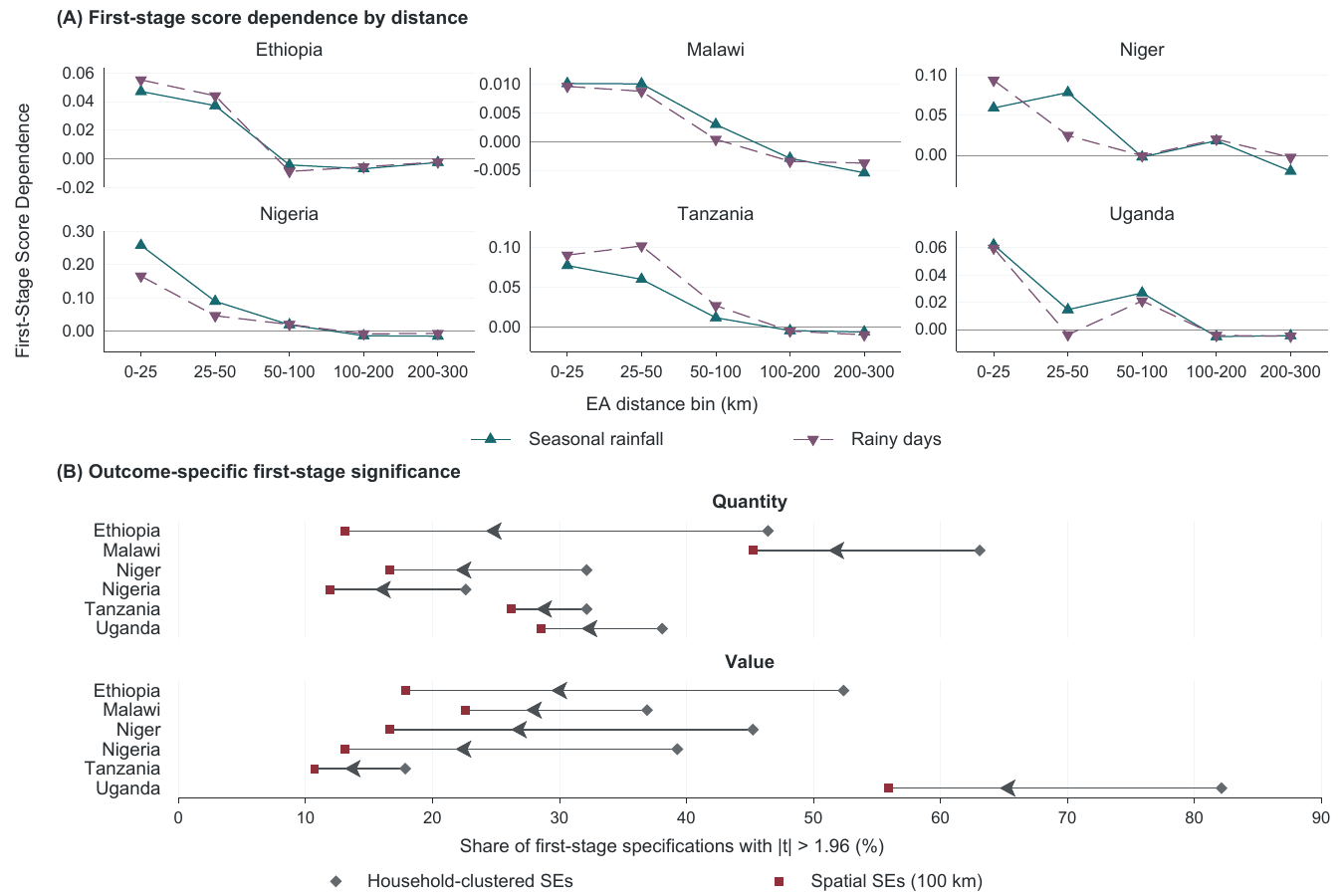}
        \par}
        \footnotesize \textit{Note:} Panel A presents spatial dependence in first-stage regression scores by distance between enumeration areas (EAs), separately for each country. Solid teal lines represent seasonal rainfall and dashed purple lines represent rainy days. Distance bins range from 0--25 km to 200--300 km. Panel B reports the share of first-stage specifications with absolute $t$-statistics exceeding 1.96, separately by country and agricultural outcome. Gray diamonds indicate significance calculated using household-clustered standard errors, while red squares indicate significance using spatial standard errors with a 100 km distance cutoff. Connecting arrows illustrate the change in the share of statistically significant specifications when accounting for spatial dependence.
    \end{minipage}
\end{figure}
\end{landscape}

\begin{landscape}
\begin{figure}[!htbp]
    \begin{minipage}{\linewidth}
        \caption{Instrument Strength by Country and Remote Sensing Product}
        \label{fig:strength_product}
        {\centering
            \includegraphics[width=.9\linewidth,keepaspectratio]{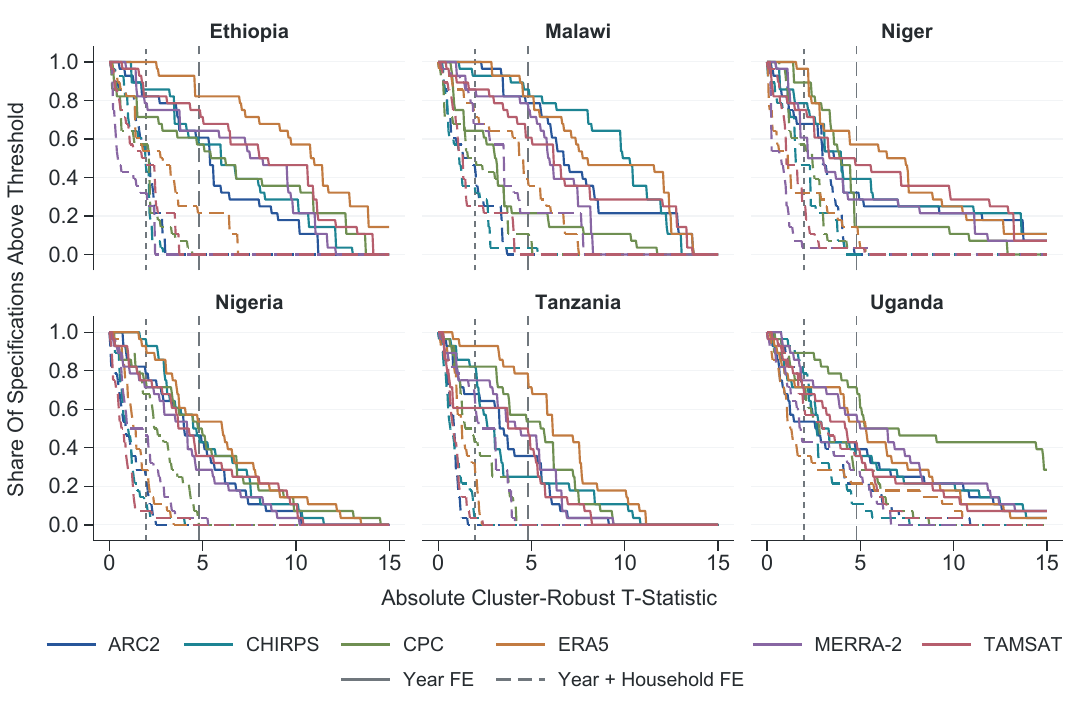}
        \par}
        \footnotesize \textit{Note}: Each panel shows the share of first-stage specifications whose absolute cluster-robust $t$-statistic exceeds the threshold on the horizontal axis. Each curve represents 28 specifications, comprising fourteen rainfall metrics and two agricultural outcomes for a given remote sensing product and country. Solid lines represent regressions with year fixed effects, while dashed lines additionally include household fixed effects. Both models use identical estimation samples. Vertical reference lines mark $|t|=1.96$ and $|t|=4.81$.
    \end{minipage}
\end{figure}
\end{landscape}

\begin{figure}[!htbp]
    \begin{minipage}{\linewidth}
        \caption{Significant Changes in Rainfall Coefficients by Metric and Country}
        \label{fig:boot_metric}
        {\centering
            \includegraphics[width=.97\linewidth,keepaspectratio]{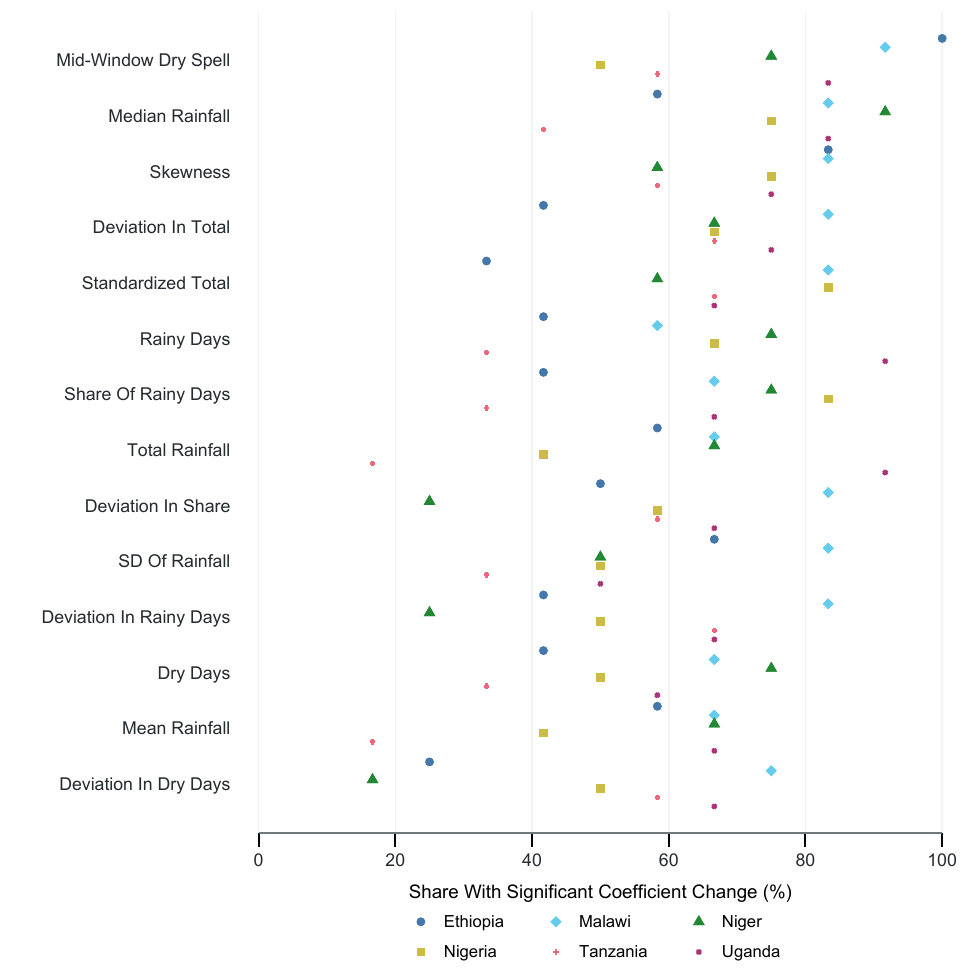}
        \par}
        \footnotesize \textit{Note}: Each point represents the share of twelve matched first-stage specifications, comprising six remote sensing products and two agricultural outcomes, for which adding household fixed effects produces a statistically significant change in the rainfall coefficient. All specifications include year fixed effects, and comparisons use identical estimation samples. Statistical significance is determined by whether the 95\% bootstrap confidence interval for the coefficient difference excludes zero, based on 1,000 household-cluster bootstrap replications. Colors and symbols distinguish countries. Rainfall metrics are ordered by their pooled share of statistically significant coefficient changes.
    \end{minipage}
\end{figure}

Figures~\ref{fig:boot_heat}, \ref{fig:space}, \ref{fig:strength_product}, and \ref{fig:boot_metric} extend the results in the main paper by examining the statistical significance of coefficient changes, spatial dependence in first-stage inference, and variation across remote sensing products and rainfall metrics. We begin by examining whether the changes in rainfall coefficients documented in Figure~\ref{fig:precision} are statistically significant. To test this, we return to the same $1,008$ pairs of first-stage regressions and calculate:

\begin{equation}
    \Delta \hat{\beta} = \hat{\beta}_{HHFE} - \hat{\beta}_{YearFE}.
\end{equation}

\noindent We then use $1,000$ household-cluster bootstrap replications to construct $95\%$ percentile confidence intervals for this difference.\footnote{With $1,008$ matched pairs, two regressions per pair, and $1,000$ bootstrap replications, we run a total of $2,016,000$ first-stage regressions.} Both specifications use the same households within each bootstrap replication, ensuring comparability of the coefficient estimates.

Figure~\ref{fig:boot_heat} summarizes the results in a heatmap. The left panel reports the percentage of regression pairs in which the coefficient change is statistically significant, based on whether the bootstrap confidence interval for $\Delta \hat{\beta}$ excludes zero. The middle panel reports the percentage of pairs in which the absolute rainfall coefficient decreases after adding household FEs, while the right panel reports the percentage in which the coefficient changes sign. Each panel disaggregates the results by country and remote sensing product.

The results show that coefficient changes are frequently statistically significant, though there is substantial variation across countries and products. In Malawi, $100\%$ of ARC2 coefficients and $93\%$ of CHIRPS coefficients change significantly after adding household FEs. By contrast, in Ethiopia, only $32\%$ of ARC2 coefficients and $29\%$ of CHIRPS coefficients change significantly. The three panels also demonstrate that statistically significant coefficient changes, coefficient attenuation, and sign reversals are distinct phenomena. In Uganda, $86\%$ of MERRA-2 coefficients attenuate, but only $50\%$ change significantly and just $18\%$ reverse sign. By contrast, only $32\%$ of TAMSAT coefficients attenuate, while $79\%$ change significantly and $75\%$ reverse sign. Adding household FEs does not simply shrink estimated rainfall relationships toward zero. Depending on the product, it can increase their absolute magnitude, reverse their sign, or both.

Our main analysis clusters standard errors at the household level, allowing for arbitrary correlation within households but not across households exposed to similar weather conditions. To examine whether spatial dependence affects conclusions about instrument relevance, we link the household panel to publicly released enumeration-area coordinates and calculate spatially adjusted standard errors. For each first-stage regression, we construct scores as the product of residualized rainfall and the regression residual. We then aggregate and standardize these scores at the enumeration-area level and examine their dependence across locations separated by different distances.

Panel A of Figure~\ref{fig:space} presents spatial score dependence for two rainfall metrics, total seasonal rainfall and rainy days, across five distance bins ranging from 0--25 km to 200--300 km. The results are summarized across remote sensing products and agricultural outcomes. We find positive dependence between nearby locations in several countries, particularly Nigeria, Niger, and Tanzania. This dependence generally declines with distance, although its magnitude and rate of decline differ across countries.

We assess the implications for inference using spatially adjusted standard errors with a Bartlett kernel and a 100 km distance cutoff. The estimator retains within-household dependence while allowing additional covariance between households in the same enumeration area and between households in neighboring enumeration areas. For each country and outcome, we compare the share of 84 first-stage specifications with absolute $t$-statistics exceeding 1.96 under household clustering and spatial adjustment. Both calculations use the same georeferenced estimation sample and coefficient estimates, isolating the consequences of changing the variance estimator.

Panel B of Figure~\ref{fig:space} shows that accounting for spatial dependence reduces the share of significant first-stage relationships across all six countries. The reductions are particularly pronounced in Ethiopia, Niger, and Nigeria. These results suggest that conventional household clustering can overstate the precision of rainfall coefficients, further weakening the apparent relevance of many candidate instruments. Together with the fixed-effects and instrument-selection results, the spatial analysis demonstrates that conclusions about first-stage relevance are sensitive to choices about both model specification and statistical inference.

Figure~\ref{fig:strength_product} disaggregates the survivor curves from Figure~\ref{fig:strength} by remote sensing product. For each country and product, we calculate the share of 28 first-stage regressions, comprising fourteen rainfall metrics and two agricultural outcomes, whose absolute $t$-statistic exceeds a given threshold. We repeat this calculation for regressions with year FEs and those additionally including household FEs. Although the relative strength of individual products varies across countries, adding household FEs substantially reduces instrument relevance across all products. Thus, the decline in instrument relevance is not driven by a particular remote sensing product.

Finally, Figure~\ref{fig:boot_metric} examines whether statistically significant coefficient changes are concentrated among particular rainfall metrics. For each country and metric, we calculate the share of twelve matched regressions, comprising six products and two outcomes, in which adding household FEs produces a statistically significant coefficient change. The results show substantial variation across both metrics and countries. Some metrics, particularly the longest dry spell and median rainfall, exhibit significant changes in a large share of specifications. However, no metric exhibits consistently similar behavior across all six countries. Thus, the sensitivity of rainfall coefficients to household heterogeneity is not confined to a particular rainfall metric, but depends on how rainfall is quantified and the setting in which it is used.


\subsection{Additional Specification Comparisons} \label{app:spec}

The combined specification figure in the main text illustrates variation in first-stage relationships across all six countries. Here, we examine the same relationships separately by country to better understand when rainfall metrics and remote sensing products appear to be reasonable substitutes. These comparisons also allow us to examine whether apparent substitutability persists after accounting for household heterogeneity.

\begin{landscape}
\begin{figure}[!htbp]
    \begin{minipage}{\linewidth}
        \caption{Ethiopia} \label{fig:eth_pair}
        {\centering
            \includegraphics[width=.95\linewidth,keepaspectratio]{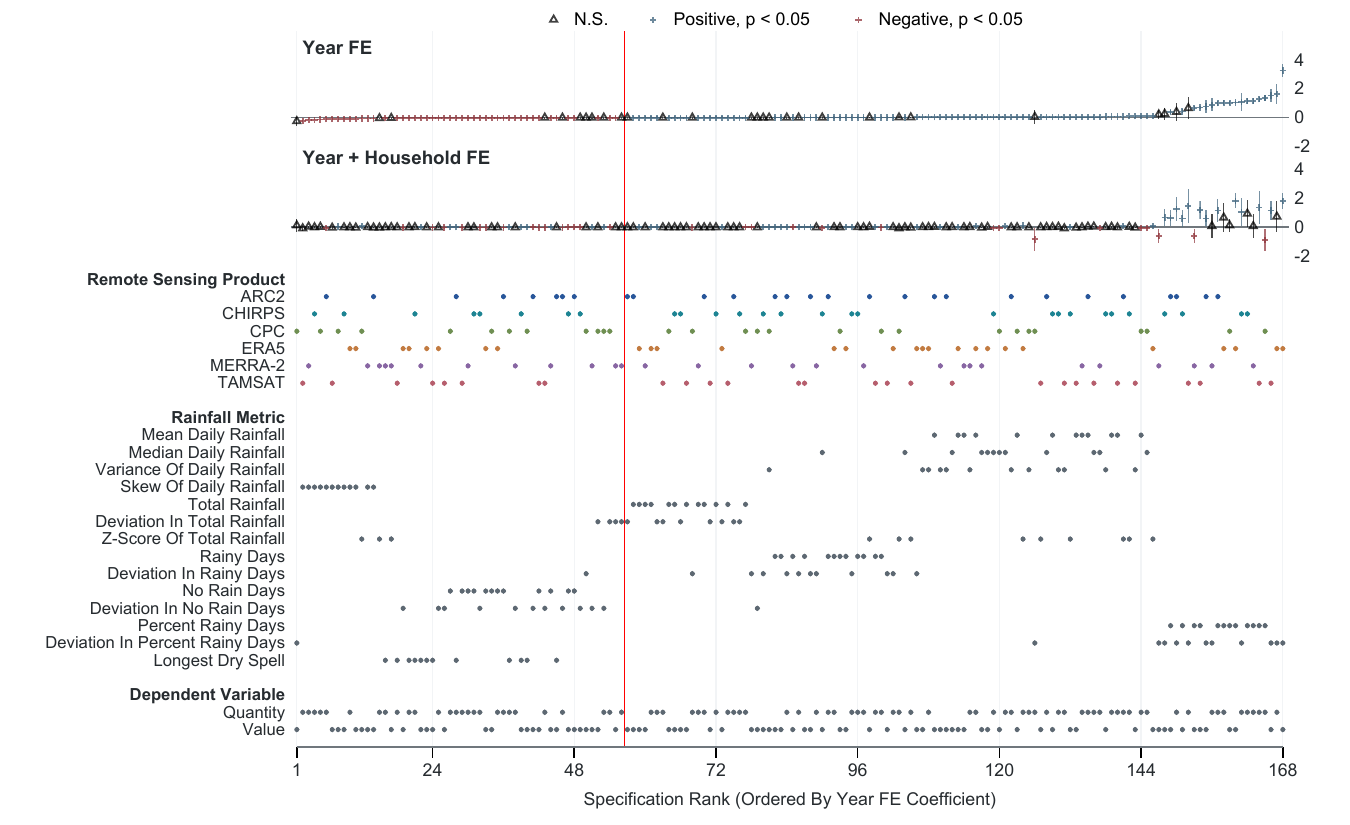}
        \par}
        \footnotesize \textit{Note}: The figure presents 168 matched first-stage specifications, comprising fourteen rainfall metrics, six remote sensing products, and two agricultural outcomes. The upper panel includes year fixed effects, while the lower panel additionally includes household fixed effects. Specifications are ordered by the signed coefficient in the upper panel and retain the same ordering in the lower panel. Blue and red plus signs indicate positive and negative coefficients significant at the 5\% level, respectively, while triangles indicate nonsignificant coefficients. The red vertical line separates negative and positive coefficients in the upper panel. The rows below identify the dependent variable, remote sensing product, and rainfall metric for each specification.
    \end{minipage}
\end{figure}
\end{landscape}

Ethiopia (Figure~\ref{fig:eth_pair}) provides perhaps the clearest illustration of what substitutability should look like in these charts. The groupings are hard to miss. Skewness of daily rainfall forms a tight cluster at the far left, while the percentage of rainy days and its deviation cluster at the far right. Rainy days and days without rain form almost mirror-image groups, with positive coefficients for the former and negative coefficients for the latter. This is hardly surprising, since the two metrics measure opposite sides of rainfall frequency. Turning to what happens when we add household FEs, almost all the skewness coefficients, which were significantly negative with year FEs, lose their significance. Many of the rainfall-frequency coefficients also become insignificant, and some reverse sign. Thus, even where rainfall metrics appear to be close substitutes, their relevance may depend on the inclusion of household FEs.

\begin{landscape}
\begin{figure}[!htbp]
	\begin{minipage}{\linewidth}
            \caption{Malawi} \label{fig:mwi_pair}
		{\centering
			\includegraphics[width=.95\linewidth,keepaspectratio]{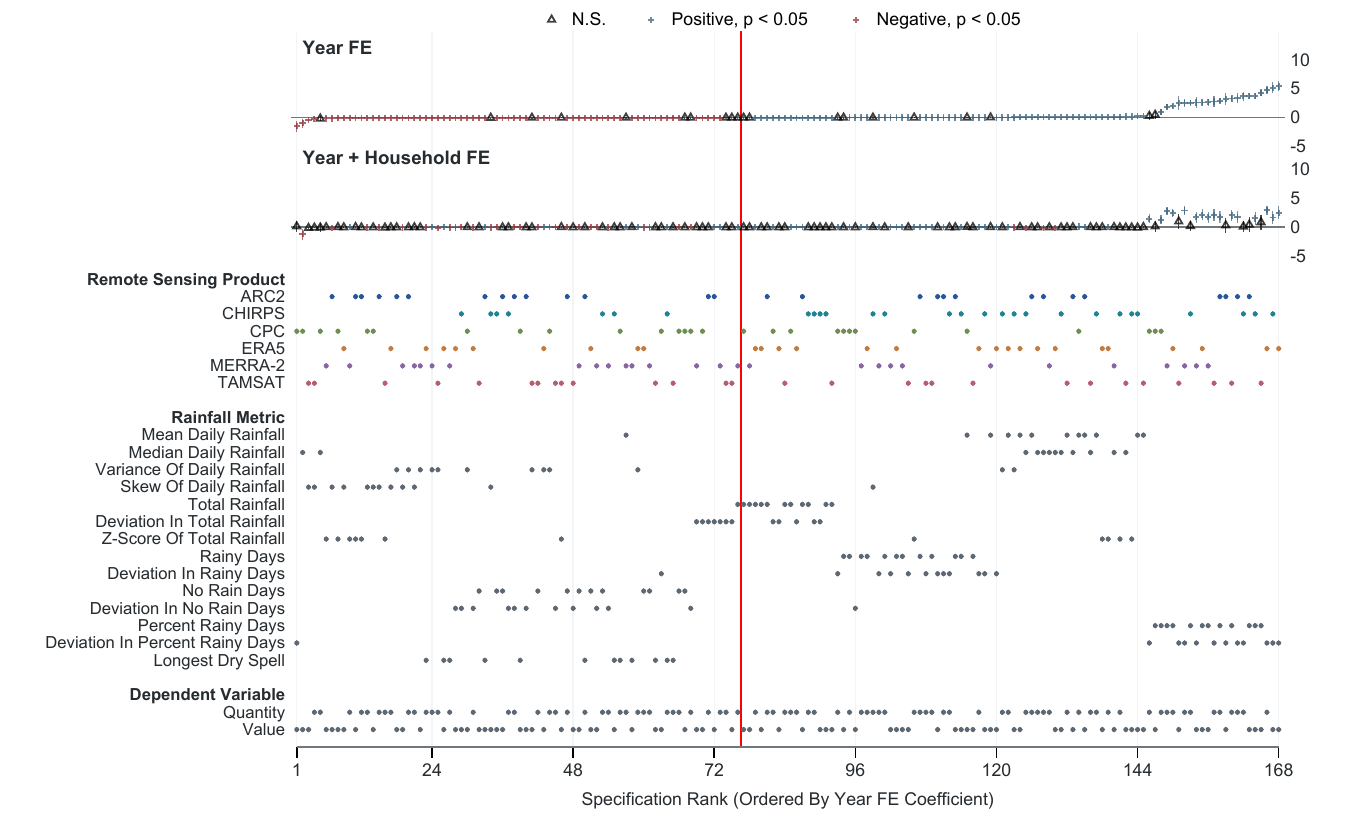}
		\par}
        \footnotesize  \textit{Note}: The figure presents 168 matched first-stage specifications, comprising fourteen rainfall metrics, six remote sensing products, and two agricultural outcomes. The upper panel includes year fixed effects, while the lower panel additionally includes household fixed effects. Specifications are ordered by the signed coefficient in the upper panel and retain the same ordering in the lower panel. Blue and red plus signs indicate positive and negative coefficients significant at the 5\% level, respectively, while triangles indicate nonsignificant coefficients. The red vertical line separates negative and positive coefficients in the upper panel. The rows below identify the dependent variable, remote sensing product, and rainfall metric for each specification.
	\end{minipage}
\end{figure}    
\end{landscape}

Malawi (Figure~\ref{fig:mwi_pair}) provides an interesting contrast. Here, some of the groupings remain remarkably consistent even after accounting for household heterogeneity. Rainy days and its deviation, along with the percentage of rainy days and its deviation, form groups of positive coefficients, many of which remain significant in the household FE panel. Days without rain and its deviation mirror these relationships, producing negative coefficients. Unlike Ethiopia, these rainfall-frequency metrics retain consistent signs across all six remote sensing products and both dependent variables. This suggests that some rainfall metrics really are reasonable substitutes, at least in particular settings. But this does not extend to every metric. Skewness, for example, forms a distinct group of negative coefficients under year FEs, yet most lose their significance after adding household FEs. Substitutability depends on which features of rainfall we choose to measure.

\begin{landscape}
\begin{figure}[!htbp]
	\begin{minipage}{\linewidth}		
		\caption{Niger} \label{fig:ngr_pair}
		{\centering
			\includegraphics[width=.95\linewidth,keepaspectratio]{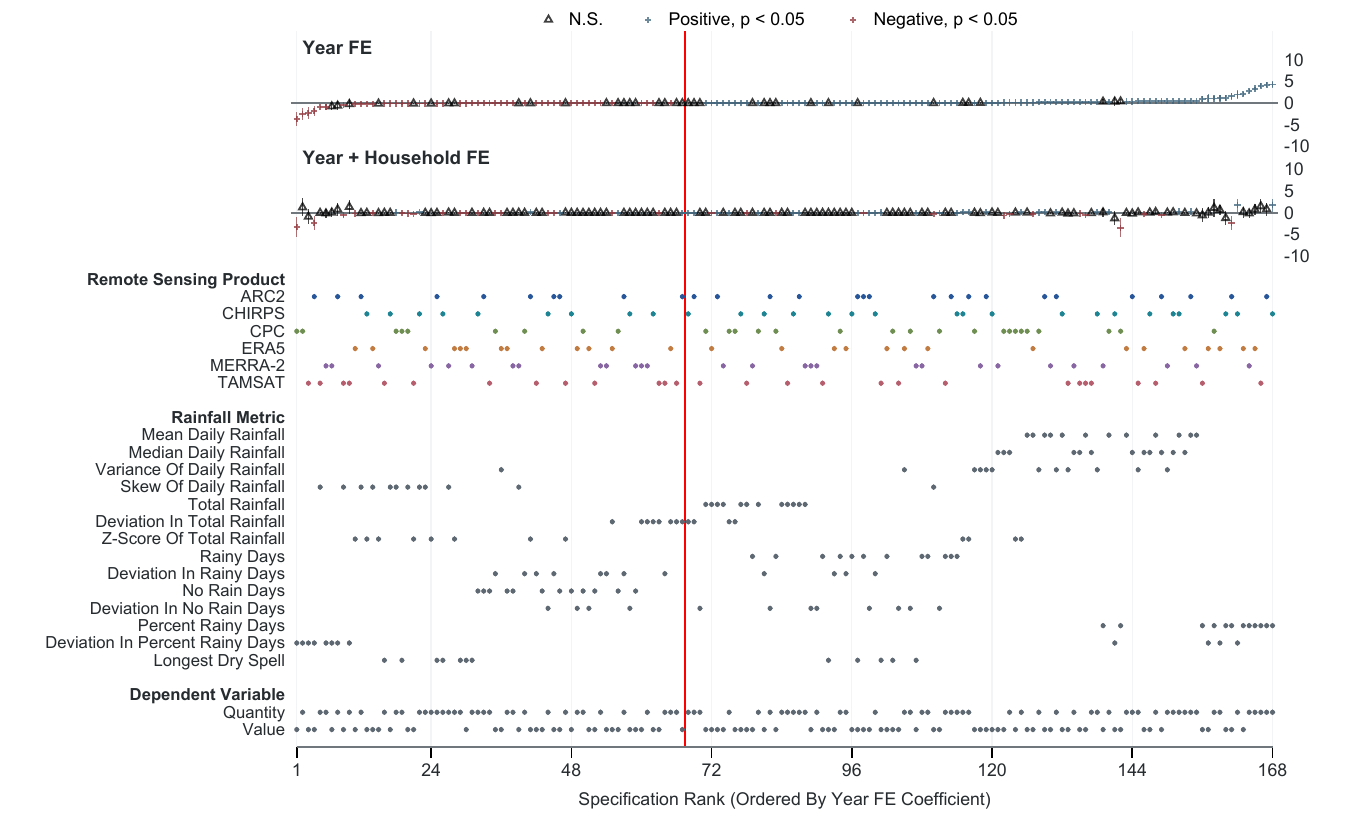} 
		\par}
        \footnotesize  \textit{Note}: The figure presents 168 matched first-stage specifications, comprising fourteen rainfall metrics, six remote sensing products, and two agricultural outcomes. The upper panel includes year fixed effects, while the lower panel additionally includes household fixed effects. Specifications are ordered by the signed coefficient in the upper panel and retain the same ordering in the lower panel. Blue and red plus signs indicate positive and negative coefficients significant at the 5\% level, respectively, while triangles indicate nonsignificant coefficients. The red vertical line separates negative and positive coefficients in the upper panel. The rows below identify the dependent variable, remote sensing product, and rainfall metric for each specification.
	\end{minipage}
\end{figure}
\end{landscape}

Niger (Figure~\ref{fig:ngr_pair}) tells a different story. As in Ethiopia and Malawi, the percentage of rainy days forms a recognizable group of positive coefficients at the far right of the chart. But its deviation from the long-run average does not join this group. Instead, it splits into two groups at opposite extremes, with most coefficients among the most negative in the figure. We see a similar pattern with rainy days and its deviation. Two closely related rainfall metrics that appear to be substitutes in Ethiopia and Malawi can therefore produce opposite relationships in Niger. Whether a rainfall metric and its deviation are reasonable substitutes clearly depends on the country.

\begin{landscape}
\begin{figure}[!htbp]
	\begin{minipage}{\linewidth}		
		\caption{Nigeria} \label{fig:nga_pair}
	{\centering
			\includegraphics[width=.95\linewidth,keepaspectratio]{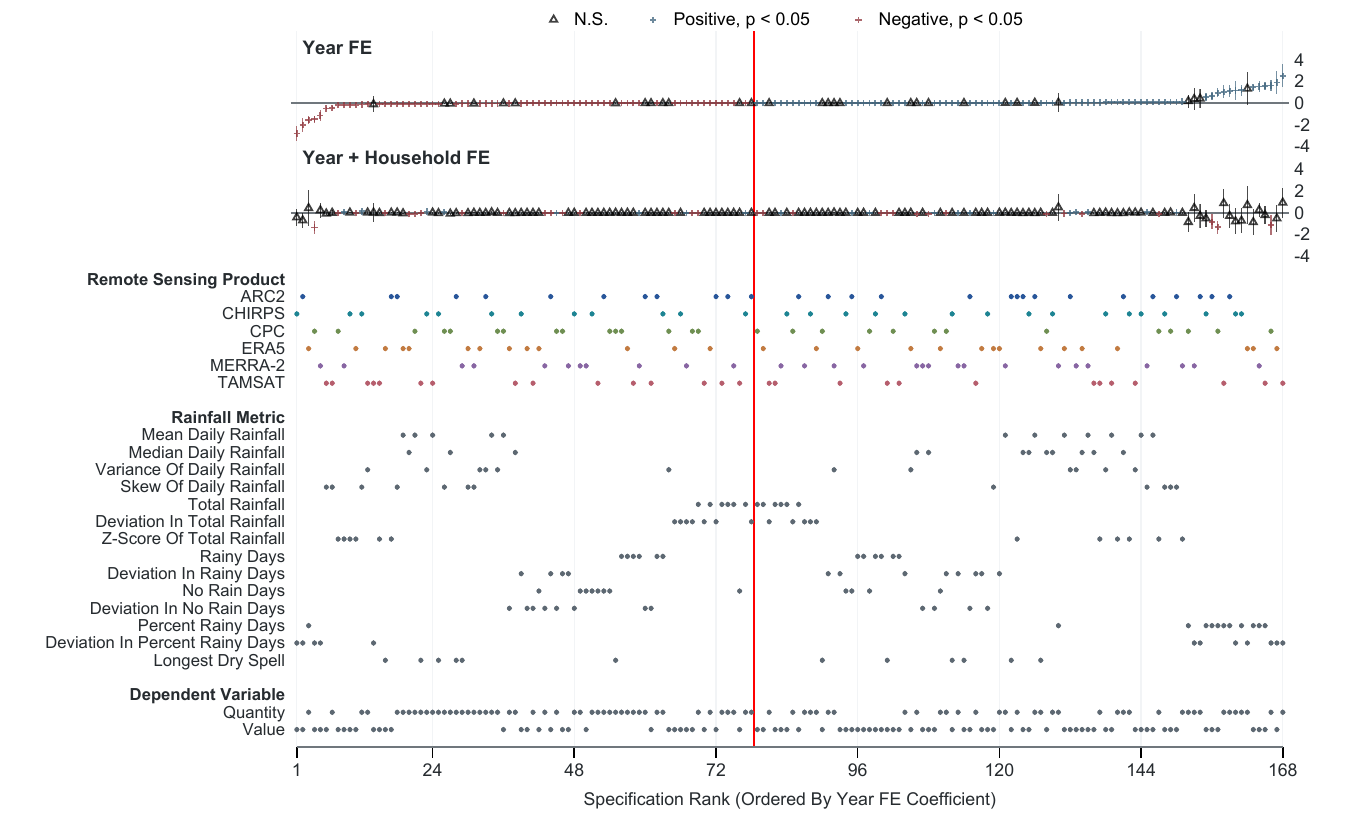}
		\par}
        \footnotesize  \textit{Note}: The figure presents 168 matched first-stage specifications, comprising fourteen rainfall metrics, six remote sensing products, and two agricultural outcomes. The upper panel includes year fixed effects, while the lower panel additionally includes household fixed effects. Specifications are ordered by the signed coefficient in the upper panel and retain the same ordering in the lower panel. Blue and red plus signs indicate positive and negative coefficients significant at the 5\% level, respectively, while triangles indicate nonsignificant coefficients. The red vertical line separates negative and positive coefficients in the upper panel. The rows below identify the dependent variable, remote sensing product, and rainfall metric for each specification.
	\end{minipage}
\end{figure}
\end{landscape}

Nigeria (Figure~\ref{fig:nga_pair}) breaks from the clearer groupings we see in Ethiopia and Malawi. Mean and variance of daily rainfall are scattered across both negative and positive coefficients rather than forming consistent clusters. But the more striking pattern emerges when we add household FEs. Many of the significant year FE coefficients disappear, while several of the largest positive coefficients become negative and significant. In Nigeria, changing the specification does not simply weaken the estimated relationship between rainfall and agricultural productivity. In some cases, it reverses that relationship while leaving the coefficient statistically significant.

\begin{landscape}
\begin{figure}[!htbp]
	\begin{minipage}{\linewidth}		
		\caption{Tanzania} \label{fig:tza_pair}
		{\centering
			\includegraphics[width=.95\linewidth,keepaspectratio]{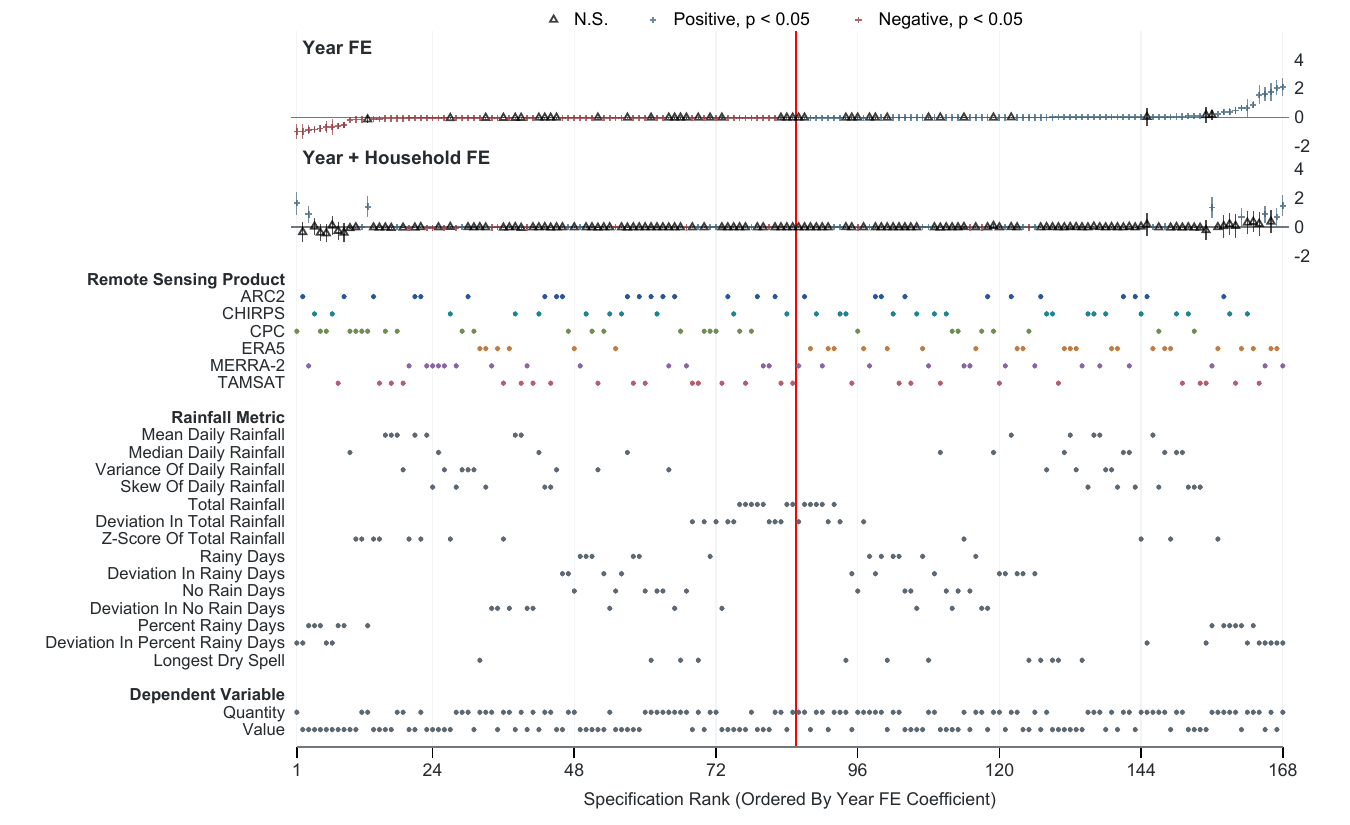}      
		\par}
        \footnotesize  \textit{Note}: The figure presents 168 matched first-stage specifications, comprising fourteen rainfall metrics, six remote sensing products, and two agricultural outcomes. The upper panel includes year fixed effects, while the lower panel additionally includes household fixed effects. Specifications are ordered by the signed coefficient in the upper panel and retain the same ordering in the lower panel. Blue and red plus signs indicate positive and negative coefficients significant at the 5\% level, respectively, while triangles indicate nonsignificant coefficients. The red vertical line separates negative and positive coefficients in the upper panel. The rows below identify the dependent variable, remote sensing product, and rainfall metric for each specification.
	\end{minipage}
\end{figure}    
\end{landscape}

Tanzania (Figure~\ref{fig:tza_pair}) tells a different story, this time about the choice of remote sensing product. Look at the product rows. ERA5 coefficients cluster toward the positive side of the year FE ranking, while CPC coefficients cluster toward the negative side. Both products measure the same fourteen rainfall metrics, yet they produce different patterns of coefficients. But the more striking change comes with household FEs. Only $35\%$ of coefficients remain significant, compared with $77\%$ under year FEs. Thus, a product that appears to provide relevant instruments under one specification may offer little first-stage relevance once we account for household heterogeneity.

\begin{landscape}
\begin{figure}[!htbp] 
	\begin{minipage}{\linewidth}	
		\caption{Uganda} \label{fig:uga_pair}
		{\centering
			\includegraphics[width=.95\linewidth,keepaspectratio]{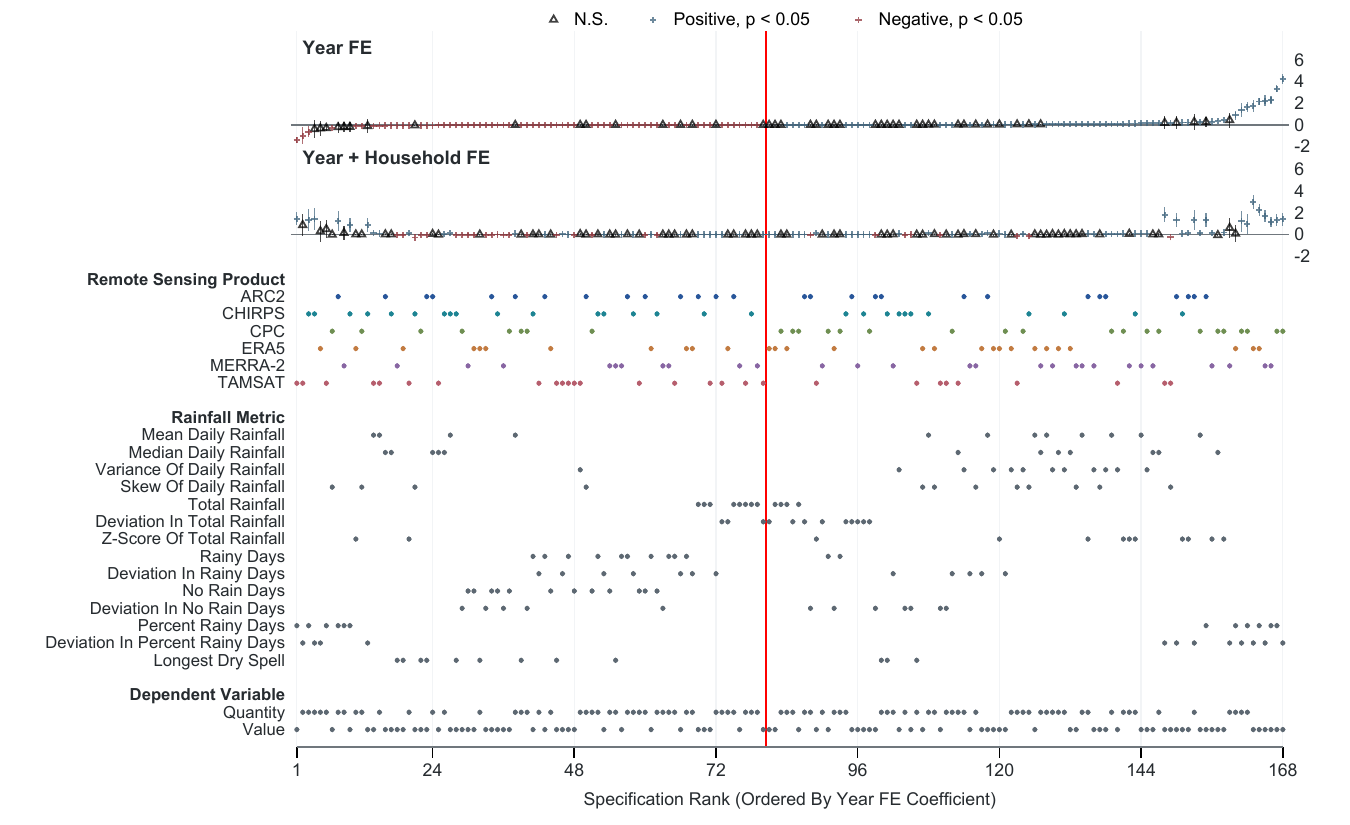}
		\par} 
        \smallskip
        \footnotesize  \textit{Note}: The figure presents 168 matched first-stage specifications, comprising fourteen rainfall metrics, six remote sensing products, and two agricultural outcomes. The upper panel includes year fixed effects, while the lower panel additionally includes household fixed effects. Specifications are ordered by the signed coefficient in the upper panel and retain the same ordering in the lower panel. Blue and red plus signs indicate positive and negative coefficients significant at the 5\% level, respectively, while triangles indicate nonsignificant coefficients. The red vertical line separates negative and positive coefficients in the upper panel. The rows below identify the dependent variable, remote sensing product, and rainfall metric for each specification.
	\end{minipage}
\end{figure}
\end{landscape}

Uganda (Figure~\ref{fig:uga_pair}) provides a striking contrast. Here, $73\%$ of coefficients are significant under year FEs, and $61\%$ remain significant even after adding household FEs. But look where they appear. The percentage of rainy days and its deviation form two groups at opposite extremes of the year FE ranking. In the lower panel, positive and significant coefficients appear at both extremes. Because the ranking is unchanged, coefficients at the far left reveal sign reversals: relationships that were negative under year FEs become positive after adding household FEs. Controlling for household heterogeneity can therefore reverse a relationship without eliminating its significance.

Taken together, these country-specific figures reinforce the finding that rainfall metrics and remote sensing products are not consistently substitutable. Some closely related metrics produce similar first-stage relationships, but these patterns do not necessarily hold across countries or specifications. Adding household FEs frequently weakens instrument relevance, though in some cases it reverses coefficient signs without eliminating significance. Thus, whether rainfall measures are reasonable substitutes depends on the country, the metric, the remote sensing product, and the specification. This variation gives researchers considerable discretion in choosing among plausible rainfall instruments.


\subsection{Instrument Search and Out-of-Sample Validation}

The main-text Figure~\ref{fig:front} examines how selecting the strongest rainfall instrument from an expanding set of candidates affects first-stage fit in training and held-out samples. Here, we summarize the gains from searching across all 84 candidate instruments relative to considering a single randomly selected instrument. For each country and agricultural outcome, we randomly assign households and connected enumeration-area groups to five folds, repeating the assignment twenty times. Within each training sample, we generate twenty random orderings of the 84 rainfall instruments. We then select the instrument with the largest absolute first-stage partial correlation and evaluate its performance in the held-out sample.

For each ordering and sample split, we calculate the change in first-stage partial correlation between $K=1$ and $K=84$, separately for training and held-out samples. Held-out correlations are multiplied by the sign of the corresponding training correlation, so sign reversals are not counted as improvements. We summarize the twenty candidate orderings within each split and then calculate medians and interquartile ranges across the 100 fold-allocation combinations.

\begin{landscape}
\begin{figure}[!htbp]
    \begin{minipage}{\linewidth}
        \caption{Gains in First-Stage Relevance from Instrument Search}
        \label{fig:gain}
        {\centering
            \includegraphics[width=.93\linewidth,keepaspectratio]{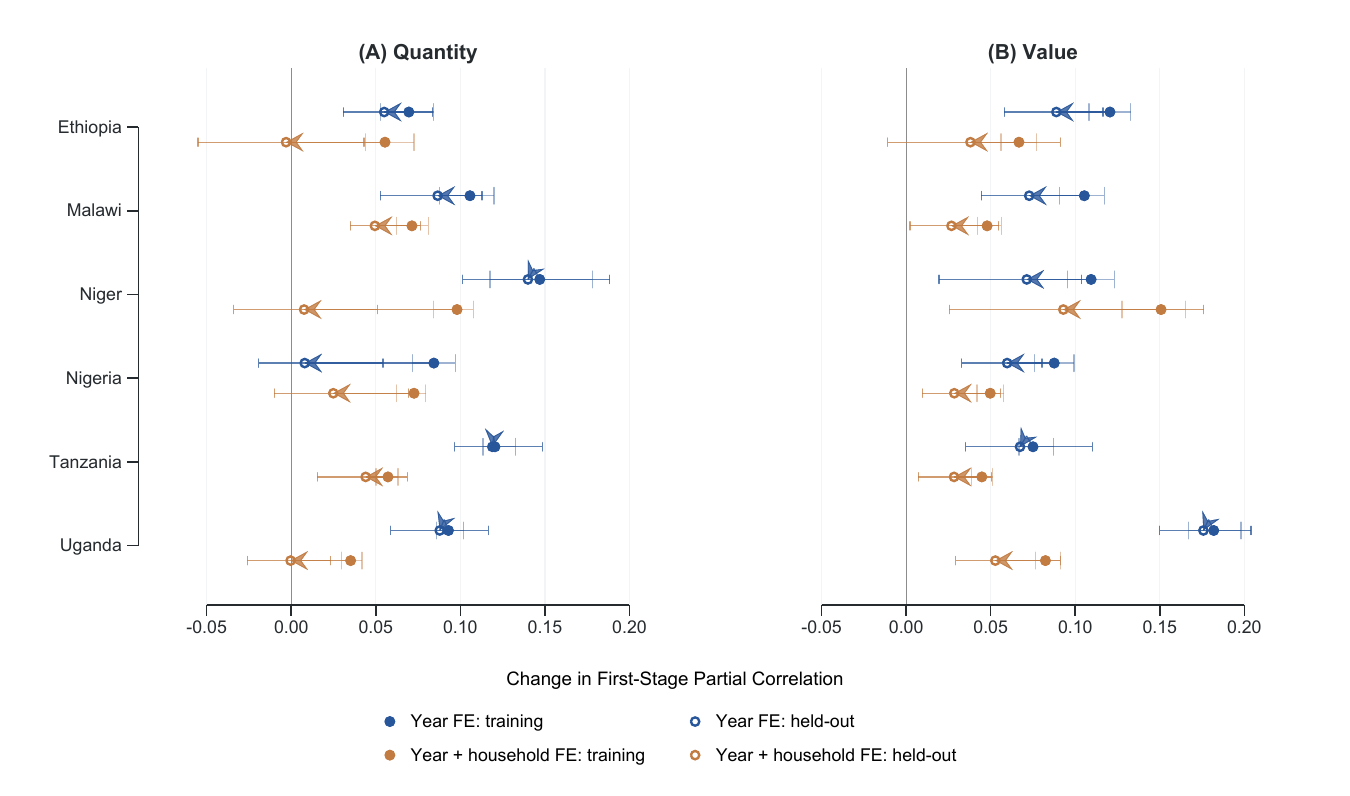}
        \par}
        \footnotesize \textit{Note:} The figure reports changes in first-stage partial correlations as the set of candidate rainfall instruments expands from one to 84. Panel A presents results for crop production quantity and Panel B for production value, separately by country. Blue markers represent specifications with year fixed effects, while orange markers additionally include household fixed effects. Filled circles indicate gains measured in the training sample, and open circles indicate gains in the held-out sample. Horizontal bars represent interquartile ranges across repeated geographically grouped sample splits, rather than confidence intervals, and arrows connect the corresponding training and held-out estimates. The vertical reference line at zero indicates no improvement in first-stage partial correlation. Differences between training and held-out gains illustrate the sensitivity of apparent improvements in instrument relevance to out-of-sample evaluation.
    \end{minipage}
\end{figure}
\end{landscape}

Figure~\ref{fig:gain} presents these results separately for regressions with year fixed effects and those additionally including household fixed effects. Searching generally produces positive gains in training fit, but the corresponding gains in held-out data are often smaller. This difference is particularly apparent when household fixed effects are included, although the magnitude varies across countries and outcomes. The results show that selecting a rainfall instrument based on its apparent first-stage strength does not necessarily produce an equally strong relationship in a different sample. The gains from instrument search therefore depend not only on the number of candidate instruments considered but also on the identifying variation used to evaluate them.


\newpage
\FloatBarrier

\end{document}